%% file: main.tex
\documentclass{SciPost}

\hypersetup{
    colorlinks,
    linkcolor={red!50!black},
    citecolor={blue!50!black},
    urlcolor={blue!80!black}
}

\usepackage[bitstream-charter]{mathdesign}
\DeclareSymbolFont{usualmathcal}{OMS}{cmsy}{m}{n}
\DeclareSymbolFontAlphabet{\mathcal}{usualmathcal}

\usepackage{mathtools}
\usepackage{slashed}
\usepackage{array}
\usepackage{makecell}
\usepackage{hyperref}
\usepackage{cite}
\usepackage{multirow}
\usepackage{mathrsfs}
\usepackage{titlesec}
\titleformat{\section}{\Huge}{\thesection}{1em}{}
\usepackage{slashed}
\usepackage{caption}
\usepackage{comment}
\usepackage{placeins}
\usepackage{tikz-feynman,contour}
\usepackage{float}
\usepackage{mathtools}
\usepackage{subcaption}

\usepackage{float}
\usepackage[utf8]{inputenc} 
\usepackage[T1]{fontenc}    
\usepackage{hyperref}       
\usepackage{url}            
\usepackage{booktabs}       
\usepackage{amsfonts}       
\usepackage{nicefrac}       
\usepackage{microtype}      
\usepackage{xcolor}         
\usepackage{graphicx}

\newcommand{\KL}{D_{\mathrm{KL}}}
\newcommand{\E}{\mathbb{E}}

\DeclareMathAlphabet{\pazocal}{OMS}{zplm}{m}{n}
\definecolor{darkgreen}{RGB}{0,100,0}
\definecolor{darkpurple}{RGB}{102,0,153}

\fancypagestyle{SPstyle}{
\fancyhf{}
\lhead{\colorbox{scipostblue}{\bf \color{white} ~SciPost Physics }}
\rhead{{\bf \color{scipostdeepblue} ~Submission }}

\fancyfoot[C]{\textbf{\thepage}}
}

\begin{document}

\pagestyle{SPstyle}

\begin{center}{\Large \textbf{\color{scipostdeepblue}{
Multitask, Every Region, All at Once:\\
Region-Conditioned Simulation-Based Inference with \\ 
Signal Detection and Region Evaluation at Colliders
}}}\end{center}

\begin{center}\textbf{
Yong Sheng Koay\textsuperscript{1$\star$},
Thorsten Gl\"usenkamp\textsuperscript{2},
Stefano Moretti\textsuperscript{1,3} and
Prashant Singh\textsuperscript{4,5}
}\end{center}

\begin{center}
{\bf 1} Department of Physics \& Astronomy, Uppsala University, Box 516, 75120 Uppsala, Sweden
\\
{\bf 2} Department of Physics, Stockholm University, AlbaNova University Centre, 10691 Stockholm, Sweden
\\
{\bf 3} School of Physics \& Astronomy, University of Southampton, Southampton SO17 1BJ, UK
\\
{\bf 4} Department of Information Technology, Uppsala University, Box 524, 75120 Uppsala, Sweden
\\
{\bf 5} Science for Life Laboratory, Uppsala University, Box 3037, 75003 Uppsala, Sweden
\\[\baselineskip]
$\star$ {\small yongsheng.koay@physics.uu.se }
\end{center}

\section*{\color{scipostdeepblue}{Abstract}}
\textbf{\boldmath{%
Collider simulations jointly encode whether an event is signal or background, the physics parameters governing signal events, and the kinematics used to define the signal regions. Standard pipelines with machine learning treat these as separate problems: training a classifier for signal detection, performing simulation-based inference for parameter estimation within a fixed region, and separately optimizing the region itself, despite all three coming from the same simulation and statistics. We introduce a region-aware framework that conditions a shared backbone on the signal region definition, so that signal detection, parameter inference, and region ranking come from a single model. This is amortized over both candidate regions and candidate parameters, so a single trained model serves any in-distribution candidate region without retraining. Its backbone also provides a starting point that can be adapted to a chosen region by fine-tuning with far less data than training from scratch. We test the approach on an idealized Gaussian bump-hunt, and on a more realistic non-resonant mono-jet dark matter search at the Large Hadron Collider. These results thus motivate a unified learning approach with collider simulations as we head towards building a foundation model for collider analysis in the near future.
}}

\vspace{\baselineskip}

\noindent\textcolor{white!90!black}{%
\fbox{\parbox{0.975\linewidth}{%
\textcolor{white!40!black}{\begin{tabular}{lr}%
  \begin{minipage}{0.6\textwidth}%
    {\small Copyright attribution to authors. \newline
    This work is a submission to SciPost Physics. \newline
    License information to appear upon publication. \newline
    Publication information to appear upon publication.}
  \end{minipage} & \begin{minipage}{0.4\textwidth}
    {\small Received Date \newline Accepted Date \newline Published Date}%
  \end{minipage}
\end{tabular}}
}}
}
\newpage


\vspace{10pt}
\noindent\rule{\textwidth}{1pt}
\tableofcontents
\noindent\rule{\textwidth}{1pt}
\vspace{10pt}

\newpage
\section{Introduction}
In the presence of anomalous real data, the task of discovering and characterizing new physics at a hadron collider is, operationally, a sequence of statistical decisions made on simulated events. A typical analysis begins from a single simulation campaign and uses it for three different tasks: to choose the signal region (SR), to decide whether a signal is present at all, and to infer the physics parameters of that signal once the region is fixed. These three tasks, region selection, signal detection, and parameter inference, are driven by the same simulated events, the same generator, and ultimately the same underlying statistics.

Each task has lately been reshaped by machine learning (ML)\cite{Guest:2018yhq,belis2024anomalyreview,cranmer2020sbi}. Region selection has moved from hand-tuned cuts toward network-optimized approaches \cite{decastro2019inferno,simpson2022neos,erdmann2026learningtobin}, though the objective is usually defined for a fixed hypothesis, returning a selection tuned to one point in parameter space. Detection, traditionally a supervised classification against a specified signal model~\cite{baldi2014exotic,baldi2015higgstautau,khosa2021disentangle,arganda2022anticipate,Arganda:2025dmml,Arganda:2022mll, Rasineni:2026monoz, Costa:2026ucl}, has increasingly been complemented by anomaly detection \cite{belis2024anomalyreview,kasieczka2021lhco}, which frees the search from any fixed signal model. However, the data-driven background estimates in anomaly detection are built on a fixed signal region and sidebands or control regions \cite{hallin2021cathode,raine2022curtains,bai2023nonresonant}, so the region is not a preprocessing choice but part of the background model itself. Inference has been reshaped by simulation-based inference (SBI) and amortization, which replaces intractable event-level likelihoods with neural surrogates trained directly on simulator output \cite{cranmer2020sbi,papamakarios2016snpe,papamakarios2018snl,hermans2019lfimcmc,Chatterjee:2025sbi,ATLAS:2025clx}, so that, once trained, one network serves any observed dataset without rerunning the simulator. For neural posterior estimation (NPE), in particular, amortization typically extends over data and parameters only and any change in region requires retraining. Hence, each task is performed with limited connection to the other two: detection and inference take the region as given, while region optimization takes the parameters as given.

As the computational cost of collider simulations scales poorly, one should maximize their reuse by extracting as much information from these as possible. Since the same simulated events can be evaluated under many different SRs, a single dataset can support a broad range of analysis choices. Training across these multiple SRs and tasks may also encourage the model to learn a richer representation of the underlying physics, allowing it to adapt to downstream tasks with far less data than training from scratch, as seen in foundation models. In collider physics, such models already exist at the jet level~\cite{hallin2025fm, omnijetalpha2024, omnilearn2024, maskedparticlemodeling2024} and increasingly so also at the event level~\cite{ho2024pretrained,evenet2026,nexus2026}, where pretraining has also been connected to the joint optimization of reconstruction and analysis \cite{vigl2024finetuning}. Here, we focus on tasks relevant to the analysis level, primarily operating on reconstructed objects. 

Several lines of work approach parts of this. Recent anomaly detection methods reuse a single background model across all windows of a sliding-window search \cite{das2024sigma,sengupta2023curtainsf4f}, but what they amortize is the background template, not the inference that follows it. Outside collider physics, conditioning an estimator on the experimental setup is established in Bayesian experimental design \cite{kennamer2022designamortization}, but we are not aware of it being applied to the choice of analysis region. Closest to this work, conditioning on design parameters has been used to estimate Bayes factors across a continuous design space \cite{cnbre2026design}. We differ in what is conditioned on, the SR on a fixed experimental setup rather than design choices, in addition to extra tasks.

We note that specialized approaches will remain necessary to reach the final precision, but a fast, general model is nonetheless valuable, both for exploring many analysis choices in parallel and as a starting point for those specialized approaches, be it via fine-tuning or via insights from model usage. Recent advances in agentic systems have shown that agents can already carry out large parts of an analysis~\cite{Diefenbacher:2025zzn}, and in some cases full analyses~\cite{Moreno:2026mqk}, including the tasks addressed in this work : building signal regions, detecting a signal and inferring the underlying parameters. However, a large language model (LLM) learns the distribution of text, images and code rather than the distribution of the collider data itself. A data-driven, non-LLM approach can therefore capture statistical structure that may not be conveyed via text or code, and is thus complementary to the agentic approach~\cite{golkar2026mindmeld}.

\begin{figure}
    \centering
    \includegraphics[width=\linewidth]{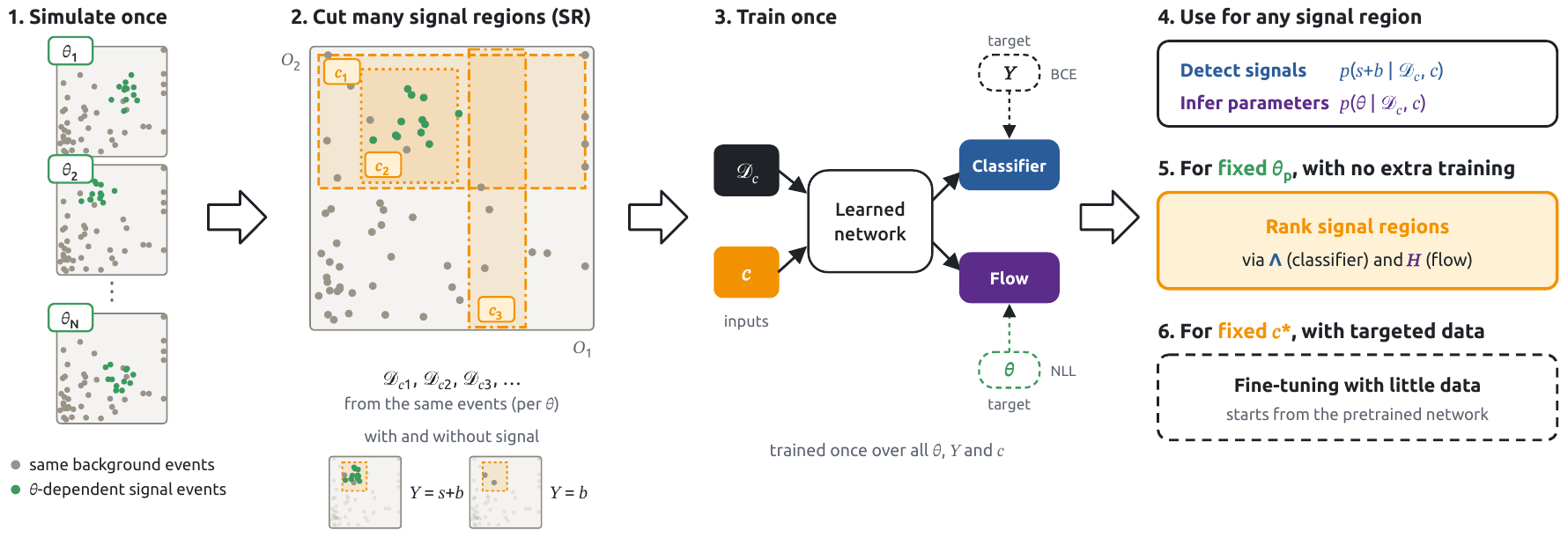}
    \caption{Overview of our region-aware framework.}
    \label{fig:overview}
\end{figure}

In this work, we introduce signal region event selection criteria or \emph{cuts} $c$ as an explicit conditioning variable of the model. Signal detection, parameter inference, and region ranking come from a shared network whose two heads approximate marginals of $p(\theta, Y \mid \mathcal{D}_c, c)$, where $\theta$ are the physics parameters, $Y$ is the hypothesis label (background-only or signal-plus-background), and $\mathcal{D}_c$ is the event ensemble accepted by region $c$. A single amortized network, trained once over a family of regions, serves all three tasks for any candidate region in a single forward pass, with no retraining required. We realize this with an example model, {RACNN-ClassiFlow}, a region-aware architecture with a shared backbone and two heads: a classifier head for signal detection and a normalizing-flow head for posterior inference. Region ranking requires no third head, emerging instead from quantities the other two already produce. Because the backbone is not tied to any single region, it also provides a pretrained starting point that can be fine-tuned to a chosen region with less targeted simulation than training from scratch requires. In short, we train on two tasks and obtain the third at no extra training cost, and fine-tuning specializes the model to one region while keeping its tasks. Figure~\ref{fig:overview} summarizes the workflow, from a single simulation campaign to region ranking and fine-tuning.

We study the framework on two benchmarks of varying difficulty: a simple one-dimensional Gaussian bump-hunt (Section~\ref{sec:bump}), which validates our approach across all three tasks, and a simplified mono-jet dark matter (DM) search (Section~\ref{sec:monoj}), which tests it in a harder, non-resonant regime with lower simulation budget and discrete trigger-like cuts. We stress that this work is a proof-of-concept with an example model architecture rather than the optimal one. Performance will also be compared with variations of the model architecture, rather than the best in the literature. Proper benchmarking against the state-of-the-art is left for future work. We return to what it would take to reach a true foundation model for collider analysis at the end of our work.
 
{The rest of the paper is organized as follows.}
Section~\ref{sec:theory} introduces the setup and the theory behind SBI and region-aware classiflows.
Section~\ref{sec:implemenation} describes the implementation of the framework.
Section~\ref{sec:bump} presents a toy model as an example of usage in bump-hunt scenarios and showcases its basic concepts.
Section~\ref{sec:monoj} shows a more realistic Beyond the Standard Model (BSM) scenario as a use case for non-resonant searches as we deviate from the ideal large-data limit.
Section~\ref{sec:conclusion} summarizes the results and outlines directions for future work.
Appendices~\ref{app:ranking}, \ref{app:bump}, and \ref{app:dm} provide more details on the region ranking, bump-hunt and mono-jet benchmarks, respectively. Appendix~\ref{app:necnn} separates the effect of the event counts from that of the region definition.
The code, models and datasets used in this work are available via our GitHub repository : \url{https://github.com/kys-sheng/racnn-meraao}

\input{theory}
\input{implemenation}

\input{bumphunt}

\input{dm}
\section{Conclusions}\label{sec:conclusion}
Signal detection, parameter inference and region selection draw on the same costly simulations, yet are usually treated separately. We have shown, as a proof-of-concept, that a region-conditioned network can perform all three tasks simultaneously, within the limits of architectural and data constraints. We have introduced RACNN-ClassiFlow, an example model with two heads on a shared backbone, which amortizes inference and detection over candidate regions, and region ranking follows through conditional dependency on the region at no extra training cost. Reusing the same simulated events across many different data cuts $\mathcal{D}_c$ also increases the utilization of the simulation campaign.

We tested the model in two scenarios.
In a toy scenario bump hunt, the model behaves as the framework intended: posterior entropy tracks the achievable precision, can be used to detect signal in addition to the classifier, and both logits and entropy order regions globally and at the per-hypothesis level that is required for region optimization. Gain over region-agnostic baselines from the region definition itself has also been observed. 

The more realistic mono-jet test splits this picture into different regimes by expected event yield. At high yield, posterior and detection quality largely survive. At low yield, the model cannot differentiate between data with signal and those without. Per-hypothesis ranking is considerably weaker, likely due to limited diversity in discrete hard-cut levels of our implementation. However, ranking with the hard cut fixed remains possible, albeit with some $\theta$-dependence. In both benchmarks, the pretrained backbone outperforms from-scratch models at small simulation budgets.

In the short term, one can explore a few extensions of this current work. Fine-tuning the classifier against a fixed reference signal hypothesis would complete the move to neural ratio estimation~\cite{baldi2016parameterized,hermans2019lfimcmc}. Extending our classifier head to be parameterized~\cite{baldi2016parameterized} could connect our approach to prior-assisted weakly-supervised anomaly detection~\cite{cheng2025paws} and its use case for SBI~\cite{Cheng:2025ewj}. Another possibility is that the model can be fine-tuned to a different BSM model in the same final state, where the backbone should already encode enough of the shared physics so that the change is small.

The broader question is what it would take for a single model to serve multiple tasks in an analysis pipeline after object reconstruction, that is, a foundation model for collider analysis~\cite{hallin2025fm}. However, such a model is only useful if it applies across many analyses. In this work, it is fixed to a single BSM model in a single final state. Going beyond these restrictions is non-trivial. Although detecting a BSM signal does not necessarily require a predefined signal model, as anomaly detection shows~\cite{belis2024anomalyreview}, inferring BSM parameters does, since one \emph{must} specify which parameters are inferred and simulate their effect. The space of possible BSM models is also vast, if not infinite.

Two directions could close that gap. Replacing the simplified model with an effective parameterization such as the SM Effective Field Theory (SMEFT)~\cite{brivio2019smeft} or the Light Exotics Effective Field Theory (LEX-EFT)~\cite{Carpenter:2023giu} (such that it allows final states such as missing transverse energy of BSM origin) would make $\theta$ a vector of Wilson coefficients instead of a mass and a coupling. Recent work already treats such theory representations as reusable~\cite{dasbakshi2025smeftfoundation}. In the SMEFT limit, supervised detection is closer to a fully parameterized anomaly detection, where every possible signal detected is already parameterized by Wilson coefficients. A space of that size cannot be simulated densely, but it need not be. Gaussian smoothing of $\theta$'s can be treated as a resolution knob, blurring the target in $\theta$ to the scale the simulation resolves, so that pretraining covers a wide parameter space coarsely and defers sharpening to fine-tuning once the model provides insight into the subset of coefficients relevant to the observed data. The second requirement is that the model architecture needs to be able to handle variable final states instead of one fixed channel. One possibility is through the transformer architectures on variable-length inputs already used in jet- and event-level foundation models~\cite{omnijetalpha2024,omnilearn2024,maskedparticlemodeling2024,evenet2026}. A complementary route would be to find a minimal set of final state signatures covering all available BSM models in the literature. A more limited example has already been done for the R-Parity Violating Minimal Supersymmetric SM (RPV-MSSM) at small couplings~\cite{dreiner2023abcrpv,dreiner2025abcrpv2,dreiner2026abcrpv3}.

All the tasks discussed in this work have been advanced separately within the LHC community over the past few years for a variety of analyses. Based on the proof-of-concept in this paper, one can now imagine merging many tasks into one model for more and more complicated analysis scenarios. All the information needed already coexists in the data. What remains to be done for LHC analyses is to train one statistically coherent model to expose it: indeed, multiple tasks, every analysis, all at once!

\section*{Acknowledgements}
YSK thanks Lukas Heinrich for helpful discussions on SBI and SR optimization, Marie Hein, Luigi Favaro and Dennis Noll for discussions on connections to anomaly detection as well as Anna Hallin and Martina Mozzanica for discussions on foundation models. 
YSK, SM and PS thank Harri Waltari for actual collaboration in the initial stages of this research as  well as for innumerable helpful discussions throughout.

\paragraph{Funding information}
SM is supported in part through the NExT Institute and STFC Consolidated Grant ST/C004240/1. Computational resources were provided by the National Academic Infrastructure for Supercomputing in Sweden (NAISS), funded by the Swedish Research Council. 

\paragraph*{Declaration of Language Model usage}
Large Language Models (Claude and ChatGPT) were used for code assistance, manuscript editing, and figure preparation. All outputs were reviewed, edited and revised by the authors, who take full responsibility for this paper's content and conclusions.
\clearpage
\addtocontents{toc}{\protect\setcounter{tocdepth}{1}}
\begin{appendix}
\numberwithin{equation}{section}
\input{appendix_ranking} \clearpage
\input{appendix_bh} \clearpage
\input{appendix_dm} \clearpage
\input{appendix_necnn} \clearpage
\end{appendix}

\bibliography{references}

\end{document}

%% file: theory.tex
\section{Statistical Framework}\label{sec:theory}

\subsection{Region as a Conditioning Variable}\label{subsec:setup}
Standard SBI treats the SR as a preprocessing step: cut the data, then train on the result. Here the cut is itself part of the inference problem. 

Let $\mathcal{D}=\{\mathbf{x}_i\}_{i=1}^{N}$ be an ensemble of high-dimensional events $\mathbf{x}_i\in\mathcal{X}$ generated by a mixture of independent Poisson signal and background processes. The signal depends on the physics parameters $\boldsymbol{\theta}\in\Theta$ while the background does not.\footnote{A full experimental analysis would include nuisance parameters $\nu$ for systematic uncertainties. Formally, the extension is straightforward: the simulator samples $(\theta,\nu,c)$ and the model learns either the joint or the $\nu$-marginalized posterior. In practice, the extra computational cost makes it non-trivial and it is also a separate problem the community is actively working on \cite{cranmer2020sbi,nuisance2026calibration,butter2026knowwhat}. Here, we focus on sensitivity to $\theta$ and leave systematics to future work.}

Collider analyses rarely use the full ensemble directly, instead the common practice is to isolate events in a SR parameterized by cut thresholds $\mathbf{c}$ via a binary per-event selection $S(\mathbf{x};\mathbf{c} )\in\{0,1\}$,
\begin{equation}
R(\mathbf{c} ) = \{\mathbf{x} \in \mathcal{X} : S(\mathbf{x};\mathbf{c} )=1\},
\label{eq:signal_region}
\end{equation}
yielding the post-selection dataset $\mathcal{D}_c=\{\mathbf{x}_i\in\mathcal{D}:S(\mathbf{x}_i;\mathbf{c} )=1\}$ of $N_c$ events. Selection modifies both rates and shapes. With event-level densities $p_s(\mathbf{x}\mid\boldsymbol{\theta})$ and $p_b(\mathbf{x})$, the accepted densities are
\begin{equation}
p_s^{(R)}(\mathbf{x}\mid\boldsymbol{\theta},\mathbf{c} ) = \frac{S(\mathbf{x};\mathbf{c} )\,p_s(\mathbf{x}\mid\boldsymbol{\theta})}{a_s(\boldsymbol{\theta},\mathbf{c} )},
\qquad
p_b^{(R)}(\mathbf{x}\mid \mathbf{c} ) = \frac{S(\mathbf{x};\mathbf{c} )\,p_b(\mathbf{x})}{a_b(\mathbf{c} )},
\label{eq:selected_densities}
\end{equation}
with acceptances $a_s(\boldsymbol{\theta},\mathbf{c} )=\int S(\mathbf{x};\mathbf{c} )\,p_s(\mathbf{x}\mid\boldsymbol{\theta})\,\mathrm{d}\mathbf{x}$ and $a_b(\mathbf{c} )=\int S(\mathbf{x};\mathbf{c} )\,p_b(\mathbf{x})\,\mathrm{d}\mathbf{x}$, and the post-selection expected yields are
\begin{equation}
\lambda_s(\boldsymbol{\theta},\mathbf{c} ) = \mu_s(\boldsymbol{\theta})\,a_s(\boldsymbol{\theta},\mathbf{c} ),
\qquad
\lambda_b(\mathbf{c} ) = \mu_b\,a_b(\mathbf{c} ),
\label{eq:postselection_yields}
\end{equation}
with pre-selection yields $\mu_s(\boldsymbol{\theta})$ and $\mu_b$. The ensemble likelihood restricted to $R(\mathbf{c} )$ preserves a mixture form,
\begin{equation}
\begin{aligned}
p(\mathcal{D}_c \mid \boldsymbol{\theta},\mathbf{c} )
&=
\mathrm{Pois}\!\left(N_c \mid \lambda_s(\boldsymbol{\theta},\mathbf{c} )+\lambda_b(\mathbf{c} )\right) \\
&\quad\times
\prod_{i=1}^{N_c}
\left[
\frac{\lambda_s(\boldsymbol{\theta},\mathbf{c} )}{\lambda_s(\boldsymbol{\theta},\mathbf{c} )+\lambda_b(\mathbf{c} )}\, p_s^{(R)}(\mathbf{x}_i\mid\boldsymbol{\theta},\mathbf{c} )
+
\frac{\lambda_b(\mathbf{c} )}{\lambda_s(\boldsymbol{\theta},\mathbf{c} )+\lambda_b(\mathbf{c} )}\, p_b^{(R)}(\mathbf{x}_i\mid \mathbf{c})
\right].
\end{aligned}
\label{eq:likelihood_sr}
\end{equation}
Here, we label each ensemble by whether it contains signal, based on its post-selection expected signal yield, with the \emph{hypothesis label}:
\[
Y =
\begin{cases}
b, & \text{background-only } (\lambda_s \equiv 0), \\
s{+}b, & \text{signal-plus-background } (\lambda_s > 0).
\end{cases}
\]
For $Y=s{+}b$, Eq.~\ref{eq:likelihood_sr} is $p(\mathcal{D}_c\mid\boldsymbol{\theta},s{+}b,\mathbf{c})$; for $Y=b$, it reduces to $p(\mathcal{D}_c\mid b,\mathbf{c})$, and $\boldsymbol{\theta}$ plays no role. Changing the SR changes the accepted shapes, the yields, and hence the information available for inference.  

For the remainder of the paper, we suppress boldface notation for vectors and use it only when necessary for clarity.

\subsection{Obtaining Three Tasks from a Single Model}\label{subsec:joint}
For each $\theta_0\sim\pi(\theta)$, signal events are generated from forward runs of the simulator, while background events are generated independently of $\theta$. Upon merging these into a fixed pool $\mathcal{D}$, we apply a cut definition $c$ that constrains through the kinematic observables of $x$, so as to select an ensemble $\mathcal{D}_c$. Varying $c$ over different definitions $c_1,c_2,\ldots$ on this same fixed pool produces different selected ensembles $\mathcal{D}_{c_i}$. As each event carries a signal or background label, the assembled ensemble $\mathcal{D}_c$ inherits the hypothesis label $Y$. 
 
Since $\theta$, $Y$, and $c$ are all known by construction during simulation, each tuple $(\theta,Y,\mathcal{D}_c,c)$ can be used as a training example. Thus a single event in the pool can be reused many times over to contribute to multiple selected ensembles $\mathcal{D}_{c_i}$. One simulation campaign thus supplies training data for every candidate region for a wide range of $\theta$ and $Y$ all at once.\footnote{Results are bounded by the simulator fidelity, and mismodeling of signal or background will bias inference. Nonetheless, this is a known limitation of SBI \cite{trustcrisis2021sbi,Cannon:2022misspec, Ward:2022rnpe, Schmitt:2023misspec} as well as any Monte Carlo (MC) based analysis, not specific to this framework. Solving this problem is beyond the scope of this work.} We can therefore estimate their joint posterior as
\begin{equation}
    p(\theta,Y\mid\mathcal{D}_c,c) 
    = \frac{p(\theta,Y,c,\mathcal{D}_c)}{p(\mathcal{D}_c,c)} 
    = \frac{p(\mathcal{D}_c\mid\theta,Y,c)\,\pi(c)\,\pi(\theta)\,\pi(Y)}{p(\mathcal{D}_c,c)}
    = \frac{p(\mathcal{D}_c\mid\theta,Y,c)\,\pi(\theta)\,\pi(Y)}{p(\mathcal{D}_c\mid c)}
    \label{eq:joint_posterior}
\end{equation}
and different parts of the analysis tasks can be extracted from the joint posterior:
\begin{enumerate}
    \item \textbf{Signal detection}: hypothesis posterior  $p(Y\mid \mathcal{D}_c,c) = \int p(\theta,Y\mid \mathcal{D}_c,c)\,\mathrm{d}\theta$;
    \item \textbf{Parameter inference}: the marginal posterior of $\theta$, $p(\theta\mid \mathcal{D}_c,c) = \sum_{Y} p(\theta,Y\mid \mathcal{D}_c,c)$;
    \item \textbf{Region ranking}: how both vary with $c$ before any data is observed.
\end{enumerate}
A single network can realize this with a shared backbone with parameters $\psi$ to learn a representation of $(\mathcal{D}_c,c)$ and two heads to project,
\begin{align}
    \text{classifier head}&: q_{\psi,\phi_\mathrm{cls}}(Y\mid \mathcal{D}_c,c)\approx p(Y\mid \mathcal{D}_c,c),
    \notag\\
    \text{posterior head}&: q_{\psi,\phi_\mathrm{post}}(\theta\mid \mathcal{D}_c,c)\approx p(\theta\mid \mathcal{D}_c,c).
    \label{eq:two_heads}
\end{align}
Both heads are marginals of Eq.~\ref{eq:joint_posterior} onto complementary subspaces for separate tasks and hence can carry out corresponding task without needing the other.\footnote{We write $\phi=(\psi,\phi_\mathrm{cls},\phi_\mathrm{post})$ and abbreviate the head outputs as $q_\phi(Y\mid\mathcal{D}_c,c)$ and $q_\phi(\theta\mid\mathcal{D}_c,c)$.} Thus, we estimate the two marginals instead of the joint explicitly. 

\subsection{Classifier Head: Neural Likelihood-ratio Estimation}
The classifier head targets $p(Y\mid\mathcal{D}_c,c)$, which by Bayes' theorem is
\begin{equation}
    p(Y=s{+}b\mid \mathcal{D}_c,c)
    = \frac{\pi(s{+}b,c)\,p(\mathcal{D}_c\mid s{+}b,c)}{\pi(b,c)\,p(\mathcal{D}_c\mid b,c)+\pi(s{+}b,c)\,p(\mathcal{D}_c\mid s{+}b,c)},
    \label{eq:classifier_task}
\end{equation}
with prior-averaged signal likelihood
\[
p(\mathcal{D}_c\mid s{+}b,c)=\int p(\mathcal{D}_c\mid\theta,s{+}b,c)\pi(\theta)\mathrm{d}\theta.
\]
 
It is trained with the Binary Cross-Entropy  (BCE) loss on the hypothesis label,
\begin{equation}
\mathcal{L}_{\mathrm{BCE}}(\phi)
= \E_{p(Y,\mathcal{D}_c,c)}\left[-\log q_{\phi}(Y\mid \mathcal{D}_c,c)\right],
\label{eq:bce}
\end{equation}
where $-\log q_{\phi}(Y \mid \mathcal{D}_c,c) = -\left[ \mathbb{1}[Y{=}s{+}b] \log \hat{y}_\phi + \mathbb{1}[Y{=}b]\log(1-\hat{y}_\phi) \right]$ and $\hat{y}_\phi=q_{\phi}(s{+}b\mid \mathcal{D}_c,c)$ is the classifier output.

For a calibrated classifier, the likelihood-ratio trick \cite{Cranmer:2015bka} gives the logit
\begin{equation}
    \Lambda(\mathcal{D}_c,c) \equiv \mathrm{logit}\;q_\phi(s{+}b\mid \mathcal{D}_c,c)
    = \log\frac{p(\mathcal{D}_c\mid s{+}b,c)}{p(\mathcal{D}_c\mid b,c)}
    + \log\frac{\pi(s{+}b\mid c)}{\pi(b\mid c)}.
    \label{eq:logit_decomp}
\end{equation}
With balanced training classes, $\pi(s{+}b\mid c)=\pi(b\mid c)$, the second term vanishes and $\Lambda$ is the log-likelihood ratio. By the Neyman--Pearson lemma \cite{neyman1933mostefficient}, this ratio is the most powerful test of $Y=b$ against the prior-averaged signal hypothesis.

\subsection{Posterior Head: Neural Posterior Estimation}
The posterior head targets the marginal posterior, which decomposes over the two values of $Y$,
\begin{equation}
    p(\theta\mid \mathcal{D}_c,c)
    = p(\theta\mid \mathcal{D}_c,c,b)\,p(b\mid \mathcal{D}_c,c)
    + p(\theta\mid \mathcal{D}_c,c,s{+}b)\,p(s{+}b\mid \mathcal{D}_c,c),
    \label{eq:posterior_decomp}
\end{equation}
We can simplify due to two conditions: (i) the background process does not depend on $\theta$, so $p(\mathcal{D}_c\mid\theta,c,b)=p(\mathcal{D}_c\mid c,b)$; (ii)  $\pi(\theta\mid b,c)=\pi(\theta)$ since $\theta$, $Y$ and $c$ are independently sampled. Applying Bayes' theorem then gives:
\begin{equation}
  p(\theta\mid \mathcal{D}_c,c,b) 
   = \frac{p(\mathcal{D}_c\mid\theta,c,b)\,p(\theta\mid c, b)}{p(\mathcal{D}_c\mid c,b)}
   = \frac{p(\mathcal{D}_c\mid c,b)\,\pi(\theta)}{p(\mathcal{D}_c\mid c,b)}
   = \pi(\theta).
    \label{eq:bkg_prior_reversion}
\end{equation}
This results in: 
\begin{equation}
p(\theta\mid \mathcal{D}_c,c)= \pi(\theta)\,p(b\mid \mathcal{D}_c,c)+ p(\theta\mid \mathcal{D}_c,c,s{+}b)\,p(s{+}b\mid \mathcal{D}_c,c).
    \label{eq:posterior_decomp_simplified}
\end{equation}

The head is trained by minimizing the expected Kullback–Leibler (KL)  divergence from the true posterior to the learned one. Expanding the divergence and dropping the $\phi$-independent term, this is equivalent to minimizing the Negative Log-Likelihood (NLL) of the conditional density model on simulator-generated triples,
\begin{equation}
\mathcal{L}_{\mathrm{NLL}}(\phi)
= \E_{p(\theta,\mathcal{D}_c,c)}\left[-\log q_{\phi}(\theta\mid \mathcal{D}_c,c)\right],
\label{eq:nll}
\end{equation}
i.e.\ standard neural posterior estimation with region conditioning. For the minimizer to be the marginal posterior, the training joint must match Eq.~\ref{eq:posterior_decomp_simplified}. As such, background-only ensembles are paired with independent labels $\theta\sim\pi(\theta)$ as derived in Eq.~\ref{eq:bkg_prior_reversion}, so that the head learns the prior on such examples rather than a signal-conditioned posterior. 

Writing the differential entropy of the true posterior as 
\begin{equation}
H[p(\theta\mid\mathcal{D}_c,c)] =-\int p(\theta\mid\mathcal{D}_c,c)\log p(\theta\mid\mathcal{D}_c,c)\,d\theta,
\label{eq:entropy}
\end{equation}
the objective decomposes as
\begin{equation}
\mathcal{L}_{\mathrm{NLL}}(\phi)
= \E_{p(\mathcal{D}_c,c)}\big[H[p(\theta\mid \mathcal{D}_c,c)]\big] +
\E_{p(\mathcal{D}_c,c)}\left[\KL\!\left(p(\theta\mid \mathcal{D}_c,c)\,\|\,q_\phi(\theta\mid \mathcal{D}_c,c)\right)\right].
\label{eq:nll_decomp}
\end{equation}
The entropy term is the residual, irreducible uncertainty under the data-generating distribution and chosen summaries while the KL term is the approximation error. A lower test NLL therefore reflects either more informative summaries or a more accurate density estimator, and in the well-trained limit $q_\phi\to p(\theta\mid\mathcal{D}_c,c)$,
\begin{equation}
\mathcal{L}_{\mathrm{NLL}}(\phi)
\to
\E_{p(\mathcal{D}_c,c)}
\big[H[p(\theta\mid \mathcal{D}_c,c)]\big],
\label{eq:nll_entropy_limit}
\end{equation}
the theoretical floor for a given simulator, prior, and summary representation. 

\paragraph{Marginal posterior entropy for signal detection}
Through Eq.~\ref{eq:posterior_decomp_simplified}, the posterior is a mixture of the prior and the  signal-conditioned  posterior, weighted by $p(b\mid\mathcal{D}_c,c)$ and $p(s{+}b\mid\mathcal{D}_c,c)$. Its entropy $H$ therefore lies close to the same weighted average of $H[\pi(\theta)]$ and the entropy of the signal-conditioned posterior. On background-like data, $H$ stays near $H[\pi(\theta)]$. With a detected and informative signal, $H$ drops well below it. The entropy can thus serve as a test statistic for signal detection, with ensembles below a threshold classified as containing signal. We compare the entropy-based and classifier-head detectors by the Receiver Operating Characteristic (ROC) curve and its Area Under the Curve (AUC). As the entropy is not a calibrated probability, log-loss is not a meaningful metric for it.

\subsection{Region Ranking}\label{subsec:ranking}
Both heads supply a metric to rank candidate regions by their ability to detect signals and infer $\theta$ for a given $\theta_p$. The logit of the classifier head, $\Lambda$, ranks regions by how clearly they separate signal-like data from background while the posterior entropy, $H$, ranks regions by how much they narrow down the parameter $\theta$. A more detailed discussion on the statistical interpretation of these criteria is given in Appendix~\ref{app:ranking}.

Each dataset $\mathcal{D}$ has a corresponding underlying fixed $\theta_p$. For analysis planning, $\theta_p$ is the benchmark hypothesis for the simulated $\mathcal{D}$. If applied directly to observed $\mathcal{D}$, $\theta_p$ is not known a priori and is the target of inference. Splitting $\mathcal{D}$ by signal regions provides multiple $\mathcal{D}_c$. Because the network is amortized over $c$, a single forward pass gives $H$ and $\Lambda$ for any candidate region, with no retraining. Varying $c$ with a fixed $\theta_p$ lets us ask which region detects $\theta_p$ best or constrains it most tightly.

An $H$ or $\Lambda$ threshold can be set to filter out all background-like signal regions. Regions can also be ranked based on $H$ or $\Lambda$. When the metrics are reliable, ranking amounts to region optimization over the candidate pool. These selected regions can then be refined by fine-tuning on targeted simulations with higher quality data, akin to sequential NPE~\cite{papamakarios2016snpe}, but over signal regions instead of $\theta$.

On simulation, we can use the Asimov significance~\cite{cowan2011asymptotics} as a reference~\footnote{In this work, $Z$ is computed for each observable from yields summed over all bins, since individual bins may have signal but no background, for which the binned $Z$ diverges.} to compare with our criteria:
\begin{equation}
    Z = \sqrt{2\left[(\lambda_s(\theta,c)+\lambda_b(c))\ln\!\left(1+\tfrac{\lambda_s(\theta,c)}{\lambda_b(c)}\right)-\lambda_s(\theta,c)\right]}.
    \label{eq:asimov}
\end{equation}
Agreement between each criterion and $Z$, and between the two criteria themselves, is quantified by the Spearman rank correlation $\rho_s(u,v)$, the Pearson correlation $\rho_p(u,v)$ of the ranks. At the per-$\theta_p$ level, we expect $\rho_s(\Lambda, Z) > 0$  and $\rho_s(H, Z) < 0$. A region can suit detection but not measurement, so a weak $|\rho_s(H, Z)|$ does not by itself indicate a failure of $H$.

\subsection{Combined Objective}\label{subsec:combined}
The posterior head retains $\theta$ and also carries detection information while the classifier head discards $\theta$, forming the $p(Y\mid\mathcal{D}_c,c)$ by integrating it out irreversibly. Trained jointly, the network minimizes
\begin{equation}
\mathcal{L}(\phi) = \mathcal{L}_{\mathrm{NLL}}(\phi) + \mathcal{L}_{\mathrm{BCE}}(\phi)
\label{eq:combined_loss}
\end{equation}
over the shared and head-specific parameters. The losses live on different ranges, a differential log-density is unbounded from below while the cross-entropy is non-negative, so early epochs warm up only on the classifier alone. Preliminary tests show that introducing an explicit weighting between the two terms has little effect on training behavior.  The classifier term may also act as an auxiliary objective for the posterior: the posterior loss is informative about $\theta$ mainly on signal-containing examples (on background its target is just the prior), whereas the classifier supplies the probability of $Y$ required in Eq.~\ref{eq:posterior_decomp} indirectly.  

\subsection{Region-Specific Fine-Tuning}
A practical consequence of amortization via region-conditioning is cheap specialization. Once ranking identifies an optimal region $c^\star$, the model can be fine-tuned on a smaller dataset generated for $c^\star$, either on the flow head only or in full. The specialized model thus starts from the amortized solution rather than a random initialization. 

Since the marginalisation over Y is not ideal for inference once a signal is assumed present, one may instead fine-tune only on signal-present examples alone.

Instead of simple-versus-prior-averaged ratio, the classifier can analogously be fine-tuned against a fixed reference point $\theta_r$, targeting the simple-versus-simple ratio $\log[p(\mathcal{D}_c\mid\theta_r,s{+}b,c)/$\allowbreak$p(\mathcal{D}_c\mid b,c)]$, the Neyman--Pearson optimal statistic for $\theta_r$ versus $b$ \cite{neyman1933mostefficient}. Here, we focus on fine-tuning the posterior head and leave a $\theta$-parameterized classifier to future work. 

%% file: implemenation.tex
\section{Implementation}\label{sec:implemenation}
Here, we show a simple implementation of the region-aware framework used in this work. We leave optimal architecture choices to future studies.

\paragraph{Summary Statistics}
Inference is performed on a low-dimensional summary of the selected events that retains as much information about $\theta$ as possible. A region-conditioned summary must encode both the selected events and the region definition,
\begin{equation}
T_c = f(\mathcal{D},c) = \eta\!\left(S_c(\mathcal{D}),c\right) = \eta(\mathcal{D}_c,c),
\label{eq:summary}
\end{equation}
where $S_c(\mathcal{D})=\mathcal{D}_c$ is the event-wise selection of Eq.~\ref{eq:signal_region}, $\eta$ is the representation map applied after selection, and $f=\eta\circ S_c$ is the resulting full map from the raw ensemble to the summary. A single simulated ensemble $\mathcal{D}$ is paired with many candidate regions $c$, yielding many summaries $T_c$. Conditioning on $c$ explicitly matters because two regions can produce similar-looking $\mathcal{D}_c$ while corresponding to different thresholds and acceptances. The resulting network therefore estimates a summary-based posterior, exact only insofar as the summaries are sufficient for $\theta$, a limitation of the present implementation.

We use a 1D-histogram representation: for fixed observables $\{{O}_j\}_{j=1}^{d}$, the selected events are binned into per-observable histograms ${h}_c=(h_{O_1}(\mathcal{D}_c),\ldots,h_{O_d}(\mathcal{D}_c))$, then these are combined with their corresponding per-observable selected event counts ${N_c}=(N_{O_1}(\mathcal{D}_c),\ldots,N_{O_d}(\mathcal{D}_c))$ and region definitions ${c}=(c_{O_1},\ldots,c_{O_d})$ ,
\begin{equation}
T_c = \eta_{\mathrm{hist}}(\mathcal{D}_c,c) = f_{\mathrm{hist}}\!\left({h_c},{N_c}, {c}\right).
\label{eq:hist_summary}
\end{equation}
Because the histograms are normalized before being processed by the network, $N_c$ is explicitly retained as a separate input. Here, we fixed the number of bins for all histograms for simplicity. Narrow windows thus hold fewer events per bin and larger fluctuations. Other summary nets that act on unbinned event sets~\cite{Heinrich:2023hier}, such as Deep Sets~\cite{Zaheer:2017deepsets,komiske2019efn} or Set Transformers~\cite{Lee:2019settransformer}, could overcome the limitations of histograms without changing the region-conditioning principle.

\begin{figure}[h]
    \centering
    \includegraphics[width=0.8\textwidth, trim={0 2cm 0 1.5cm}, clip]{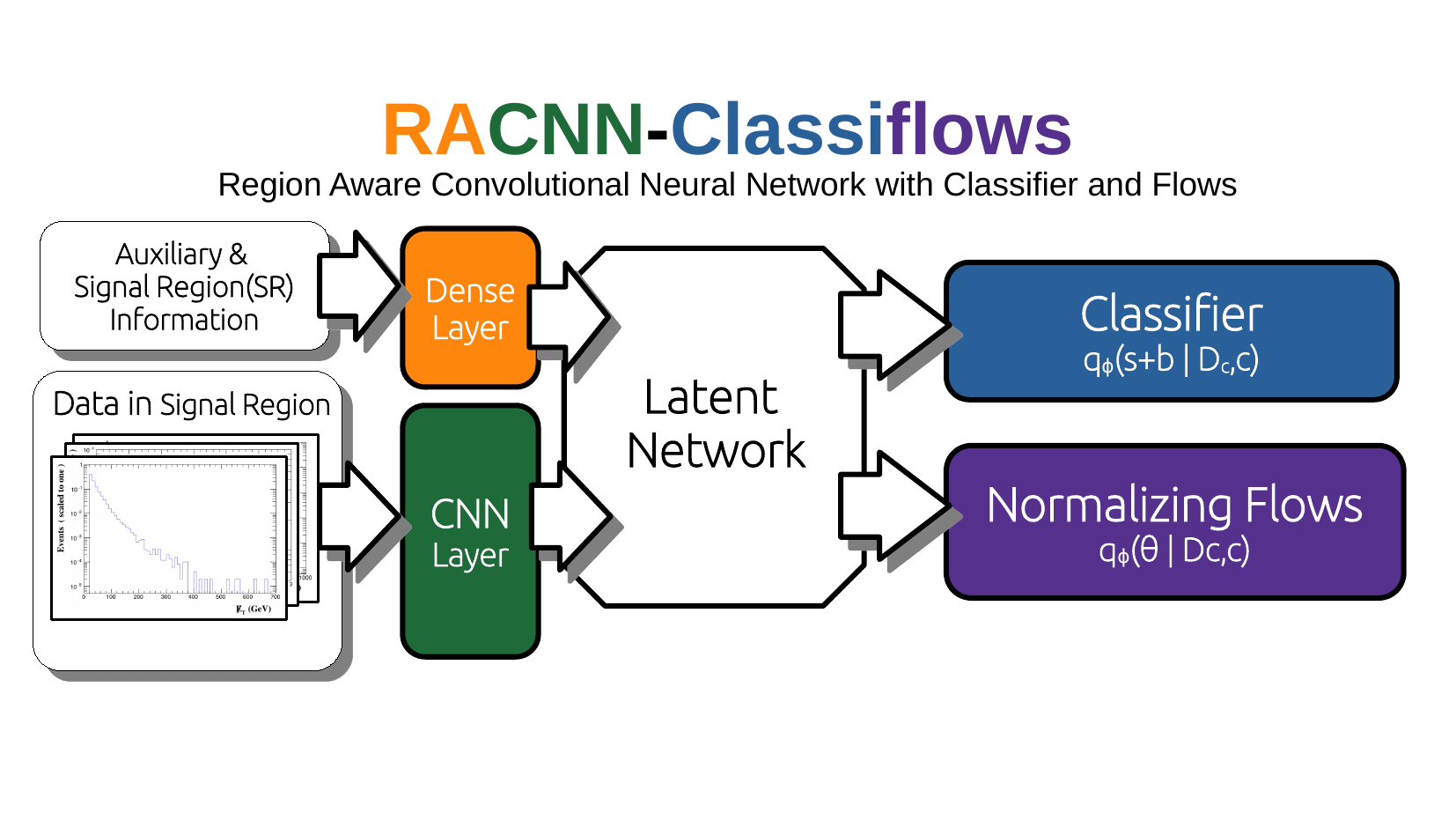}
    \caption{Schematic of {RACNN-ClassiFlow}; the other model variants are obtained by removing components as listed in Table~\ref{tab:models}.}
    \label{fig:rcf_model}
\end{figure}

\paragraph{Region Aware CNN Models}
All models in this work are variations of a single architecture, {RACNN-ClassiFlow} (\textit{Region Aware CNN Classifier and Flows}), shown schematically in Figure~\ref{fig:rcf_model}. Ablated variants are obtained by removing individual components: dropping the classifier output gives {RACNN-Flow}, dropping the flow output gives {RACNN-Classifier} while  dropping the dense layer gives the region-agnostic \texttt{CNN-*} baselines. The full component breakdown is given in Table~\ref{tab:models} and the hyperparameters used for both case studies are shown in their respective appendix. Here, we note that taking away the dense layer would also take away the event counts $N_c$ from the input, which might be a confounding factor when comparing region awareness and region-agnostic approaches. We use \texttt{CNN-*} models as the region-agnostic baselines for comparison here since they are commonly used in the literature, but we also provide results of \texttt{NECNN-*} models whose dense layers take only $N_c$, in Appendix~\ref{app:necnn}.

\begin{table}[h]
\centering
\begin{tabular}{lcccc}
\toprule
                    & \textcolor{darkgreen}{CNN Layer}   & \textcolor{brown}{Dense Layer}  & \textcolor{darkpurple}{Flow} & \textcolor{blue}{Classifier}   \\ \midrule
\texttt{\textcolor{brown}{RA}\textcolor{darkgreen}{CNN}-\textcolor{blue}{Classi}\textcolor{darkpurple}{Flow} } & \checkmark & \checkmark  & \checkmark & \checkmark   \\
\texttt{\textcolor{brown}{RA}\textcolor{darkgreen}{CNN}-\textcolor{darkpurple}{Flow}       } & \checkmark & \checkmark  & \checkmark & -     \\
\texttt{\textcolor{brown}{RA}\textcolor{darkgreen}{CNN}-\textcolor{blue}{Classifier} } & \checkmark & \checkmark  & -   & \checkmark   \\
\texttt{\textcolor{darkgreen}{CNN}-\textcolor{blue}{Classi}\textcolor{darkpurple}{Flow}   } & \checkmark & -    & \checkmark & \checkmark   \\
\texttt{\textcolor{darkgreen}{CNN}-\textcolor{darkpurple}{Flow}         } & \checkmark & -    & \checkmark & -     \\
\texttt{\textcolor{darkgreen}{CNN}-\textcolor{blue}{Classifier}   } & \checkmark & -    & -   & \checkmark   \\ \bottomrule
\end{tabular}
\caption{Components of each model variant (cf.\ Figure~\ref{fig:rcf_model}). Colors identify the four components.}
\label{tab:models}
\end{table}

Normalizing flows are implemented using \texttt{jammy\_flows}\cite{Glusenkamp:2020gtr,jammyflows} with three stacked Gaussianization flow layers followed by one generic affine (multivariate-normal) layer.\footnote{This would correspond to \texttt{e2} and \texttt{gggt} configurations in \texttt{jammy\_flows}.} Unless stated otherwise, the inputs are 1D histograms with linear-scale bin counts\footnote{This was found to be more stable than log scale during training}, with separate observables treated as different channels to the 1D-CNN layer. They are min-max normalized per bin over the training set. The parameters $\theta$ are min-max normalized before entering the flow, thus the prior entropy $H[\pi(\theta)]$ tends towards zero. Five independent models are trained for each configuration. Ensemble results are reported as the ensemble of the three models with the lowest loss with equal-weight unless stated otherwise, and single-model results use the single best model by the same criterion. The training-validation split is performed by $\theta$ configuration rather than by a random split of examples, so that validation always probes unseen parameter points.

%% file: bumphunt.tex
\section{Toy Model: Bump Hunt}\label{sec:bump}
\subsection{Setup and Data Generation}
We begin with a one-dimensional bump-hunt benchmark to validate the framework under controlled conditions. The signal is a Gaussian,
\begin{equation}
p_s(x\mid\theta_m,\theta_s) = \mathcal{N}(x\mid\theta_m,\theta_s),
\label{eq:bump_signal}
\end{equation}
with mean $\theta_m\in[2,28]$ and standard deviation $\theta_s\in[1,5]$, over an exponential background,
\begin{equation}
p_b(x) = \frac{1}{\beta}\exp(-x/\beta), \qquad \beta=4,
\label{eq:bump_background}
\end{equation}
with preselection yields $\mu_s=10^4$ and $\mu_b=5\times10^4$, respectively. The region $c=(x_\mathrm{lo},x_\mathrm{hi})$ defines a window on observable $x$. Both priors are uniform: $\pi(\theta)$ over [2,28] for $\theta_m$ and [1,5] for $\theta_s$ as well as $\pi(Y)$ balanced before preprocessing. For each sampled $\theta$, 156 candidate windows are evaluated, yielding training and test sets of $\mathcal{O}(10^5)$ region summaries each. All histograms used a fixed binning of 100 bins. Further implementation details are given in Appendix~\ref{app:bump}.\footnote{An interactive demonstration of the trained model for this scenario is available at
\url{https://kys-sheng-racnn-bumphunt-demo.hf.space/}.}

\subsection{Example Inference}
\begin{figure}[h!]
    \centering
    \begin{subfigure}{\textwidth}
        \centering
        \includegraphics[width=\textwidth]{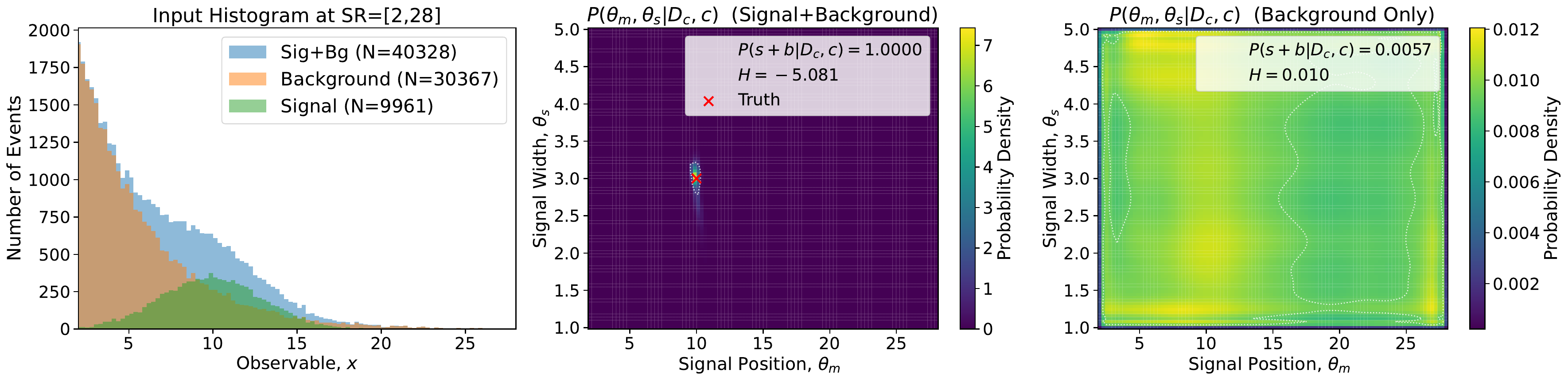}
        \caption{Signal Region A: Wide window, $c=[2,28]$.}
        \label{fig:bh_wide}
    \end{subfigure}

    \vspace{0.5em}
    \begin{subfigure}{\textwidth}
        \centering
        \includegraphics[width=\textwidth]{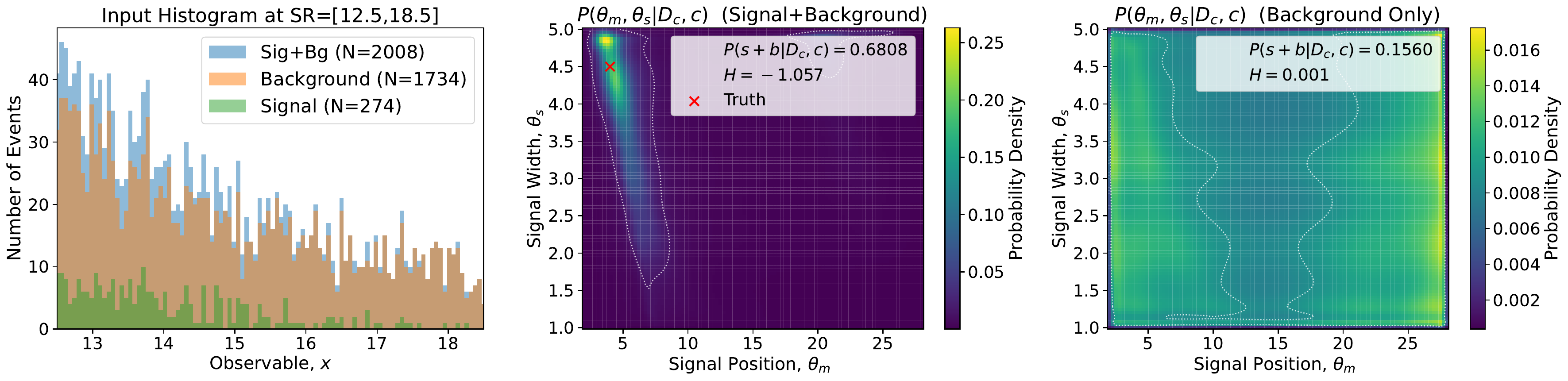}
        \caption{Signal Region B: Narrow window, $c=[12.5,18.5]$.}
        \label{fig:bh_narrow}
    \end{subfigure}
    \caption{Two examples of RACNN-ClassiFlow inference in the bump-hunt study. Each row shows, left to right: the event histogram in the selected window, the posterior $p(\theta_m,\theta_s\mid\mathcal{D}_c,c)$ evaluated on a signal-plus-background ensemble, and the same posterior on a background-only ensemble. The legend reports the classifier output $P(s{+}b\mid\mathcal{D}_c,c)$ and differential entropy $H$.}
    \label{fig:pdfcompare_bh}
\end{figure}
Figure~\ref{fig:pdfcompare_bh} shows the two heads across two signal regions. When the wide window $c=[2,28]$ captures the full signal bump, the posterior is a sharp spike at truth ($P(s{+}b)=1.00$, $H=-5.08$). When the narrow window $c=[12.5,18.5]$ lies to the right of the peak at $\theta_m=4$, only ${\sim}274$ tail events enter: the posterior broadens and shifts toward large $\theta_s$ and small $\theta_m$, and the classifier falls to $P(s{+}b)=0.68$ with $H=-1.06$. 

In both examples, the background-only posteriors are relatively flat, with faint residual structure. The residual structure follows from Eq.~\ref{eq:posterior_decomp}. A non-zero $p(s{+}b\mid\mathcal{D}_c,c)$ keeps weight on $p(\theta\mid\mathcal{D}_c,c,s{+}b)$, which disfavors $\theta$ values with non-negligible acceptance. The effect is clearest in the narrow window, where $p(s{+}b\mid\mathcal{D}_c,c)=0.16$ and the density drops for $\theta_m$ near the window. The large separation between signal-containing and background-only entropies means a threshold on $H$ alone already discriminates the two hypotheses.
   
\subsection{Posterior Estimation}\label{subsec:bump_nll}
Table~\ref{tab:NLL table} compares mean test NLL across model variants. The columns show  which $\mathrm{SR}$s are considered, from the full test set to entropy-filtered subsets. RACNN-ClassiFlow ensemble achieves the best mean NLL and leads in every entropy-filtered column, with CNN-based models worse but narrowing the gap under tight thresholds. Across all models, mean NLL improves as the threshold is tightened, and the Pearson correlation $\rho_p(\mathrm{NLL},H)$ reaches $0.975$ for RACNN-ClassiFlow ensemble---both being consistent with Eq.~\ref{eq:nll_entropy_limit}. Ensembling generally improves the NLL and $\rho_p$. Coverage plots can be found in Appendix~\ref{app:bump}.
 
\begin{table}[h!]
\centering
\begin{tabular}{l| cccc |c}
\toprule
& \multicolumn{4}{c|}{Mean NLL} & \\
\cmidrule(lr){2-5}
Model                & All              & $H\le{-1}$& $H\le{-4}$& $H=H^{\theta}_{\min}$                          & $\rho_p(\mathrm{NLL},H)$ \\ 
\midrule
RACNN-ClassiFlow ens. & \textbf{-4.60} & \textbf{-5.40} & \textbf{-6.03} & \textbf{-6.46} & \textbf{0.975} \\         
RACNN-ClassiFlow      & -4.53          & -5.33          & -5.92          & -6.07          & 0.933 \\ 
RACNN-Flow ens.       & -4.49          & -5.34          & -6.00          & -6.43          & 0.971 \\       
RACNN-Flow            & -4.41          & -5.16          & -5.66          & -5.80          & 0.914 \\        
\midrule
CNN-ClassiFlow ens.   & -3.00          & -4.07          & -5.29          & -5.67          & 0.960 \\       
CNN-ClassiFlow        & -2.74          & -3.73          & -4.93          & -4.90          & 0.893 \\       
CNN-Flow ens.         & -2.99          & -4.09          & -5.31          & -5.60          & 0.954 \\        
CNN-Flow              & -2.99          & -4.11          & -5.23          & -5.54          & 0.919 \\      
\bottomrule
\end{tabular}
\vspace*{0.25truecm}
\caption{Mean test NLL in the bump-hunt study. \textit{All}: unconditional mean over full dataset with all $(\theta,\mathrm{SR})$ pairs. $H\le{H_{threshold}}$: mean over pairs satisfying the entropy threshold. $H=H^{\theta}_{\min}$: for each $\theta$, pick the SR with lowest $H$, then average over $\theta$. Bold marks the best per column. $\rho_p$: Pearson correlation between per-example NLL and $H$; ``ens.'': ensemble.}\label{tab:NLL table}
\end{table}

\subsection{Signal Detection}
 
\begin{figure}
    \centering
    \includegraphics[width=\textwidth]{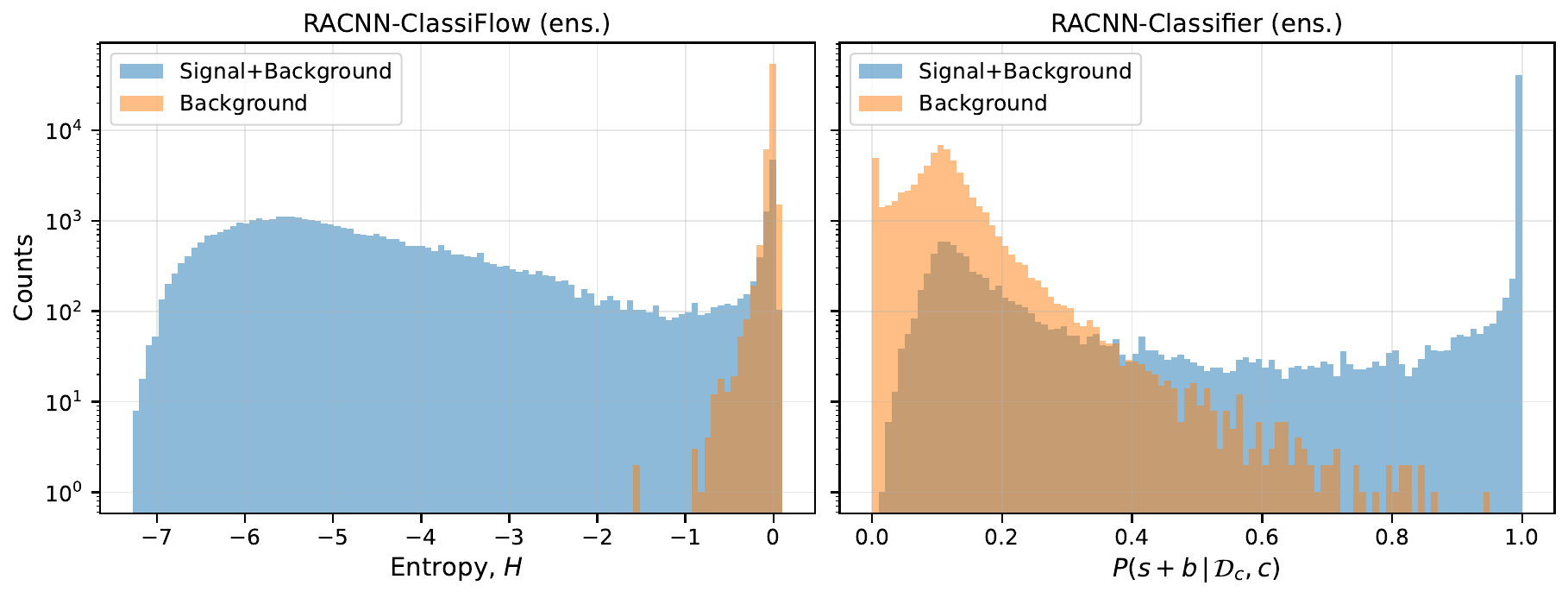}
    \caption{Distributions of the entropy $H$ (left, RACNN-ClassiFlow ensemble) and predicted signal probability $P(s{+}b\mid\mathcal{D}_c,c)$ (right, RACNN-class ensemble) over all test $(\theta,\mathrm{SR})$ pairs, split by hypothesis.}\label{fig:class_hist}
\end{figure}
Figure~\ref{fig:class_hist} illustrates the discriminating power of the two statistics. The entropy distribution (left) shows background confined to a tight spike at $H\approx0$, while signal-containing examples spread broadly to large negative values. No background-only example falls below an entropy threshold of $\approx-1.6$. The classifier output (right) shows a qualitatively similar pattern as expected (background concentrated at low predicted probability and signal at high) but with more overlap across intermediate values. Table~\ref{tab:auc_table} summarizes the AUC for each model, where $AUC_H$ uses $H$ as the test statistic and $AUC_C$ uses the classifier output. Region-conditioned models consistently outperform their CNN counterparts, and for ClassiFlow models $AUC_H$ is within $0.03$ of $AUC_C$, confirming that the posterior entropy can be used as a detection statistic even without a dedicated classifier head. ROC curves are given in Appendix~\ref{app:bump}.

\begin{table}
\centering
\begin{tabular}{lcc|lcc}
\toprule
Model & AUC$_H$ & AUC$_C$ & Model & AUC$_H$ & AUC$_C$ \\
\midrule
RACNN-ClassiFlow ens. & \textbf{0.949}  & 0.964          & CNN-ClassiFlow ens.  & 0.908    & 0.932 \\
RACNN-ClassiFlow      & 0.939           & 0.956          & CNN-ClassiFlow       & 0.903    & 0.932 \\
RACNN-Flow ens.       & 0.943           & ---            & CNN-Flow ens.        & 0.902    & ---   \\
RACNN-Flow            & 0.940           & ---            & CNN-Flow             & 0.896    & ---   \\
RACNN-Classifier ens. & ---             & \textbf{0.966} & CNN-Classifier ens.  & ---      & 0.935 \\
RACNN-Classifier      & ---             & 0.964          & CNN-Classifier       & ---      & 0.935 \\
\bottomrule
\end{tabular}
\caption{AUC for signal detection in the bump-hunt study. $AUC_H$: entropy used as test statistic. $AUC_C$: classifier output used as test statistic. ``---'': model does not have the corresponding head. ``ens.'': ensemble.}\label{tab:auc_table}
\end{table}

\subsection{Signal Region Evaluation}
\begin{figure}[H]
    \centering
    \includegraphics[width=\textwidth]{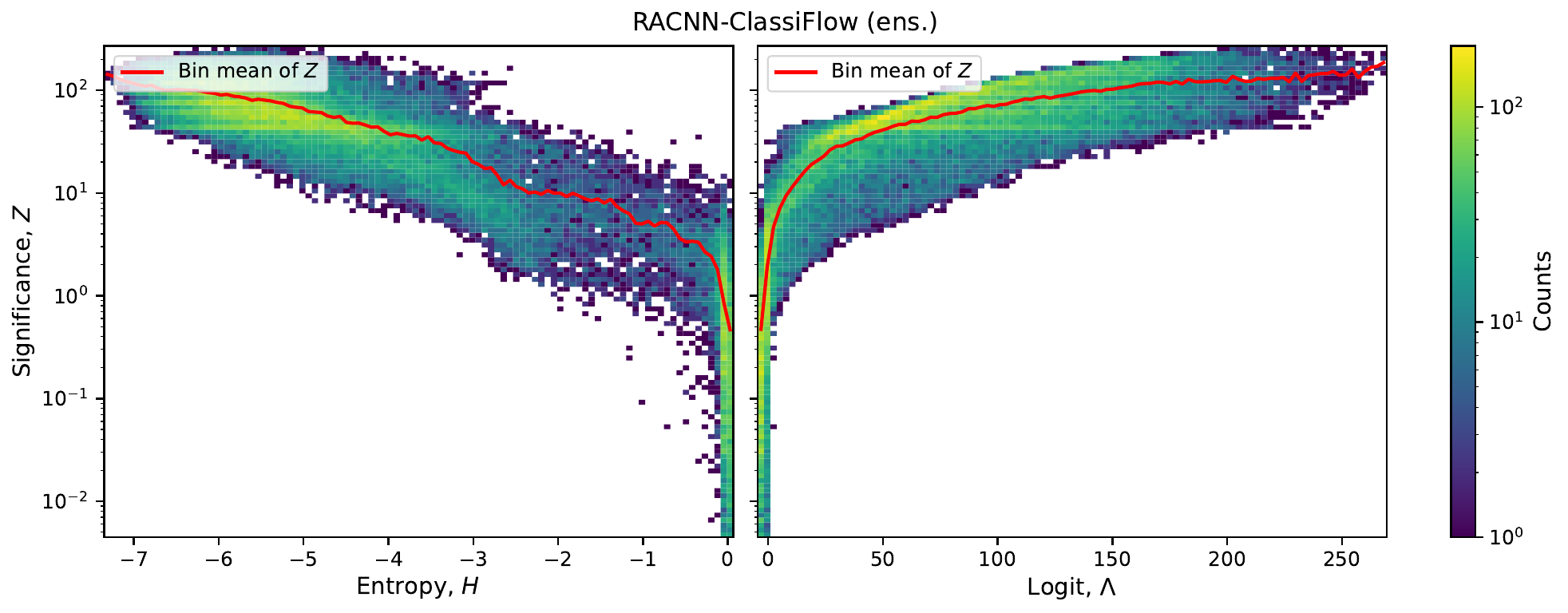}
    \caption{Significance $Z$ against entropy $H$ (left) and classifier logit $\Lambda$ (right) over all test $(\theta,\mathrm{SR})$ pairs for RACNN-ClassiFlow ensemble. The red line is the conditional mean of $Z$.}\label{fig:significance}
\end{figure}

Figure~\ref{fig:significance} shows that both $H$ and $\Lambda$ have the intended correlation with significance across the full dataset (with signal presence), $Z$ increases steadily as $H$ decreases and as $\Lambda$ increases. As the global trend does not guarantee a consistent ranking for each $\theta_p$, we also compute the Spearman correlation between $Z$ and each statistic per $\theta_p$.

\begin{figure}[H]
    \centering
    \includegraphics[width=\textwidth]{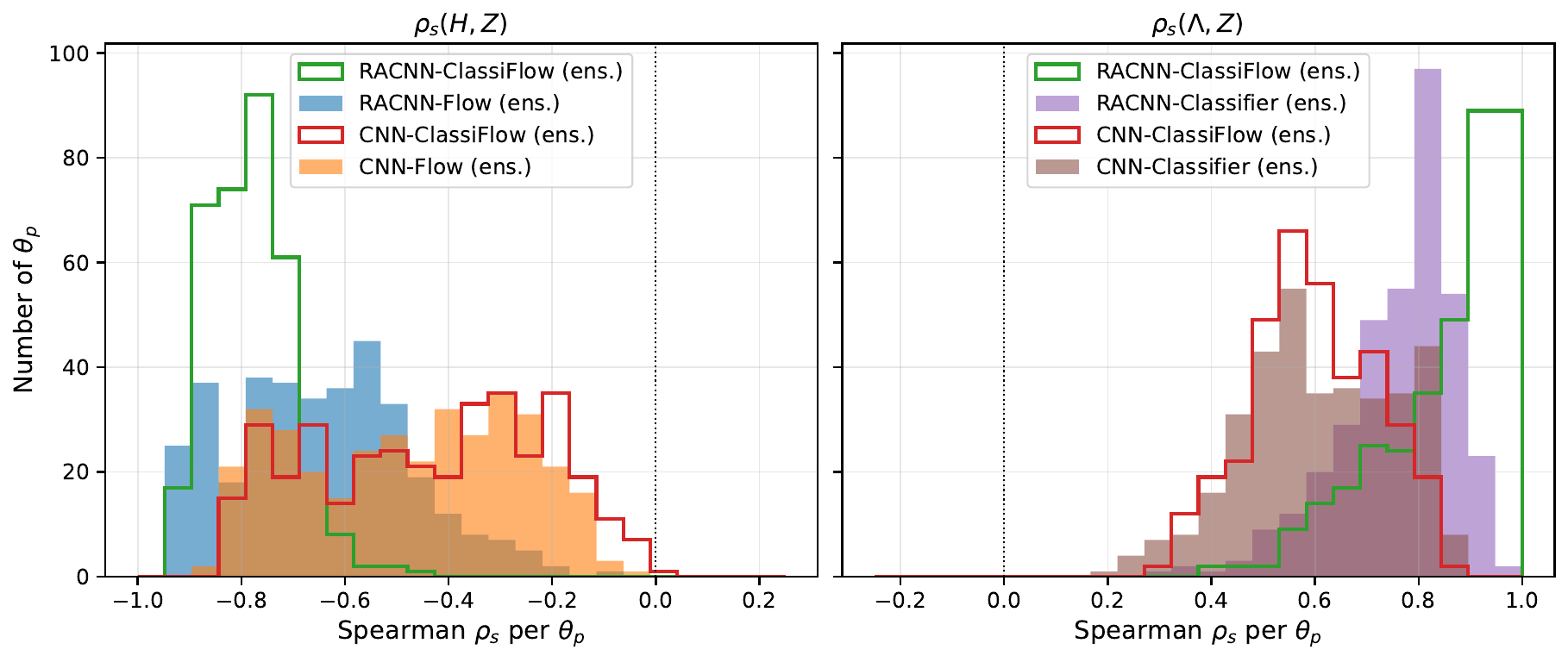}
    \caption{Distribution of Spearman correlations between significance $Z$ and each test statistic $H$ or $\Lambda$, computed per $\theta_p$.}\label{fig:significance_pertheta}
\end{figure}

Table~\ref{tab:spearman} quantifies this with the Spearman correlation between each pair of statistics. The global $\rho_s$'s are computed over all $(\theta,\mathrm{SR})$ test pairs jointly while the per-$\theta$ $\bar\rho_s$'s are computed separately for each $\theta_p$ with the mean and standard deviation reported. Both $|\rho_s(\Lambda,Z)|$ and $|\rho_s(H,Z)|$ are large for RACNN-ClassiFlow, with RACNN-based models consistently outperforming CNN-based ones. The correlations $\rho_s(\Lambda,H)$ for ClassiFlow models are strongly negative across all architectures. Since both heads approximate marginals of the same joint posterior, logit and entropy encode the same underlying signal information and move in opposite directions together, consistent with Eq.~\ref{eq:two_heads}. The distributions of correlations are shown in Figure~\ref{fig:significance_pertheta}. The relationship is data-driven yet aligns with physics intuition: regions identified as informative by the network tend to have higher significance. 

\begin{table}[H]
\centering
\small
\resizebox{\textwidth}{!}{%
\begin{tabular}{l rr rr rr}
\toprule
& \multicolumn{2}{c}{$\rho_s(\Lambda,Z)$} & \multicolumn{2}{c}{$\rho_s(H,Z)$} & \multicolumn{2}{c}{$\rho_s(\Lambda,H)$} \\
\cmidrule(lr){2-3} \cmidrule(lr){4-5} \cmidrule(lr){6-7}
Model & global & per $\theta_p$ & global & per $\theta_p$ & global & per $\theta_p$ \\
\midrule
RACNN-ClassiFlow ens. & $0.858$ & $0.850 \pm 0.125$ & $-0.832$ & $-0.781 \pm 0.081$ & $-0.893$ & $-0.883 \pm 0.047$ \\
RACNN-ClassiFlow & $0.782$ & $0.699 \pm 0.131$ & $-0.791$ & $-0.713 \pm 0.128$ & $-0.888$ & $-0.789 \pm 0.170$ \\
RACNN-Flow ens. & --- & --- & $-0.722$ & $-0.648 \pm 0.172$ & --- & --- \\
RACNN-Flow & --- & --- & $-0.758$ & $-0.689 \pm 0.157$ & --- & --- \\
RACNN-Classifier ens. & $0.821$ & $0.761 \pm 0.112$ & --- & --- & --- & --- \\
RACNN-Classifier & $0.741$ & $0.621 \pm 0.113$ & --- & --- & --- & --- \\
\midrule
CNN-ClassiFlow ens. & $0.647$ & $0.598 \pm 0.120$ & $-0.475$ & $-0.438 \pm 0.221$ & $-0.907$ & $-0.911 \pm 0.045$ \\
CNN-ClassiFlow & $0.639$ & $0.600 \pm 0.117$ & $-0.489$ & $-0.437 \pm 0.210$ & $-0.903$ & $-0.906 \pm 0.042$ \\
CNN-Flow ens. & --- & --- & $-0.511$ & $-0.474 \pm 0.209$ & --- & --- \\
CNN-Flow & --- & --- & $-0.492$ & $-0.436 \pm 0.212$ & --- & --- \\
CNN-Classifier ens. & $0.673$ & $0.611 \pm 0.146$ & --- & --- & --- & --- \\
CNN-Classifier & $0.649$ & $0.574 \pm 0.167$ & --- & --- & --- & --- \\
\bottomrule
\end{tabular}}
\caption{Spearman correlations between classifier logit $\Lambda$, entropy $H$, and significance $Z$ in the bump-hunt study. \textit{global}: $\rho_s$ computed over all $(\theta,\mathrm{SR})$ test pairs. \textit{per $\theta_p$}: mean $\pm$ std of $\rho_s$ computed separately for each $\theta_p$. ``---'': model lacks the corresponding head. ``ens.'': ensemble.}\label{tab:spearman}
\end{table}

\subsection{Fine-tuning}\label{subsec:bump_ft}
Once a SR is fixed, the model can be specialized by freezing the shared backbone and fine-tuning only the posterior head on data generated for that specific region. We demonstrate this for two windows, $c=[0,10]$ and $c=[20,30]$, using a single RACNN-ClassiFlow model as the starting point. The fine-tuning training set consists of 1, 3, 5, and 10 simulated $\mathcal{D}_c$ per $\theta$ across 477 $\theta$ configurations. The test set covers 1071 randomly sampled $\theta$ values with one SR each.

\begin{figure}[H]
    \centering
    \includegraphics[width=\textwidth]{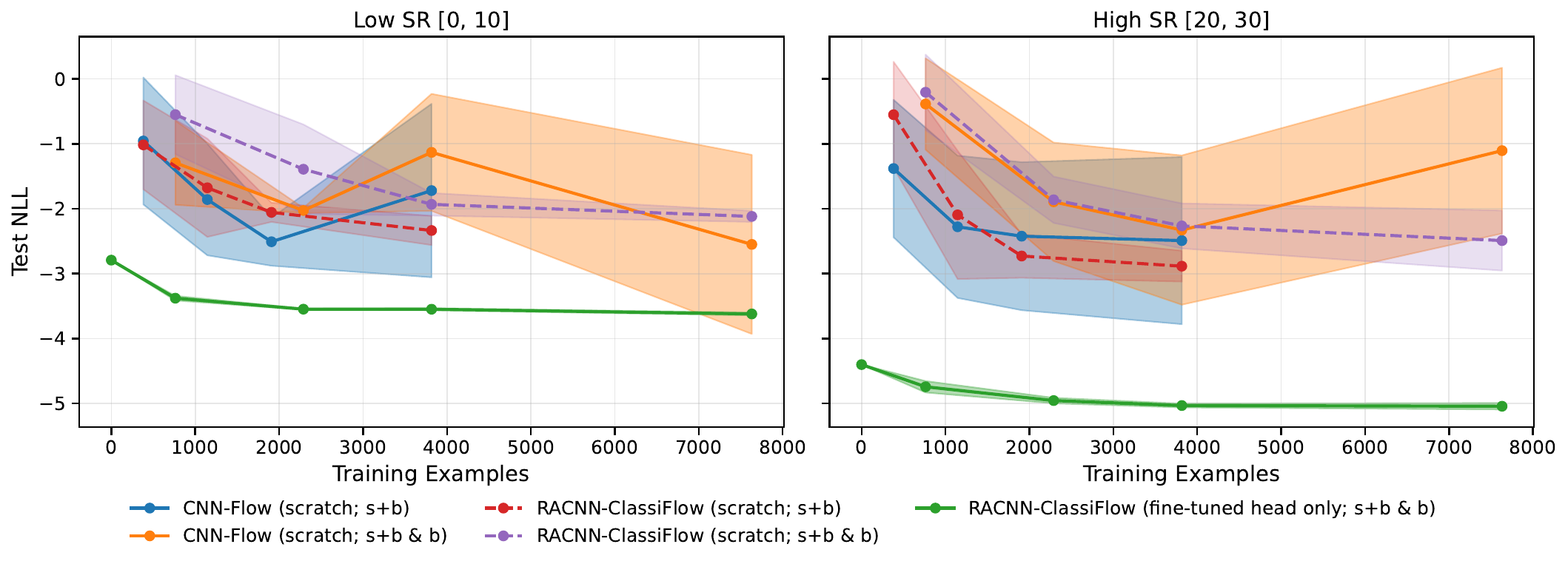}
    \caption{Test NLL against fine-tuning data size. Fine-tuned RACNN-ClassiFlow (green) against models trained from scratch. Shaded bands show the standard deviation across runs. The models are trained either on $s+b$ ensembles only or on both $s+b$ and $b$ ensembles.}\label{fig:ft}
\end{figure}

Figure~\ref{fig:ft} compares the fine-tuned RACNN-ClassiFlow with CNN-Flow and RACNN-ClassiFlow trained from scratch. Each scratch model is trained either on signal-plus-background ensembles only ($s+b$) or on both classes ($s+b$ and $b$). The first learns the signal-conditioned posterior $p(\theta\mid\mathcal{D}_c,c,s{+}b)$, the second the marginal posterior of Eq.~\ref{eq:posterior_decomp_simplified}. Data size counts training examples, so $s+b$ and $b$ models see twice as many examples per $\theta$.

The test set contains $s+b$ ensembles only and thus favors models trained on $s+b$ alone, since the marginal posterior keeps weight on the prior through $p(b\mid\mathcal{D}_c,c)$. The fine-tuned model, trained on $s+b$ and  $b$, still reaches a lower test NLL than every scratch model at every data budget, already at zero fine-tuning data ($-2.8$ and $-4.4$ in the two windows). It improves steadily as data is added, with a small spread across runs. In the Low SR window, both CNN-Flow variants degrade at about 3800 examples, and the $s+b$ and $b$ variant recovers at the largest budget. In the High SR window, the $s+b$ and $b$ variant degrades at the largest budget. Both cases come with a large spread across runs. \footnote{The Low SR CNN-Flow curves resemble sample-wise double descent, or its first rise, but too few data points are available to establish it.}

%% file: dm.tex
\section{Mono-Jet DM: Realistic Scenario }\label{sec:monoj}
A realistic collider analysis introduces several complications at once. We therefore consider a \emph{simplified mono-jet DM scenario} as a stress test of the framework with the following properties:
\begin{enumerate}
    \item a non-resonant signal that modifies tail shapes;
    \item more observables leading to more SR definitions per $\theta$;
    \item trigger-like hard cuts that alter distributions across all observables simultaneously;
    \item a limited simulation budget of ${\sim}100$ parameter configurations;
    \item pre-selection signal yields spanning five orders of magnitude.
\end{enumerate}
 
\subsection{Setup and Data Generation}\label{subsec:dm_setup}
We consider a scalar DM candidate coupled to Standard Model (SM) quarks through a vector mediator generically denoted by $Z'$, assuming a simplified model used at the LHC in DM  interpretations \cite{abdallah2015simplifieddm,abercrombie2020dmwg,atlas2021monojet}. The Lagrangian and corresponding phenomenological studies can be found in \cite{abdallah2015simplifieddm,abercrombie2020dmwg,backovic2015dmsimp}.\footnote{This scenario serves as a representative non-resonant example. It is not intended as a phenomenological study of this particular model.} The parameter space is two-dimensional: the DM mass $m_\mathrm{DM}\in[100,1000]~\mathrm{GeV}$ and the DM-mediator coupling $g_\chi\in[0.1,\sqrt{4\pi}]$ are varied, while the quark coupling is fixed to $g_q=0.25$ (universal across flavors) and the mediator mass to $M_{Z'}=1~\mathrm{TeV}$.

\begin{figure}[H]
    \centering
    \includegraphics[width=\linewidth, trim={0 1.5cm 0 1.5cm}, clip]{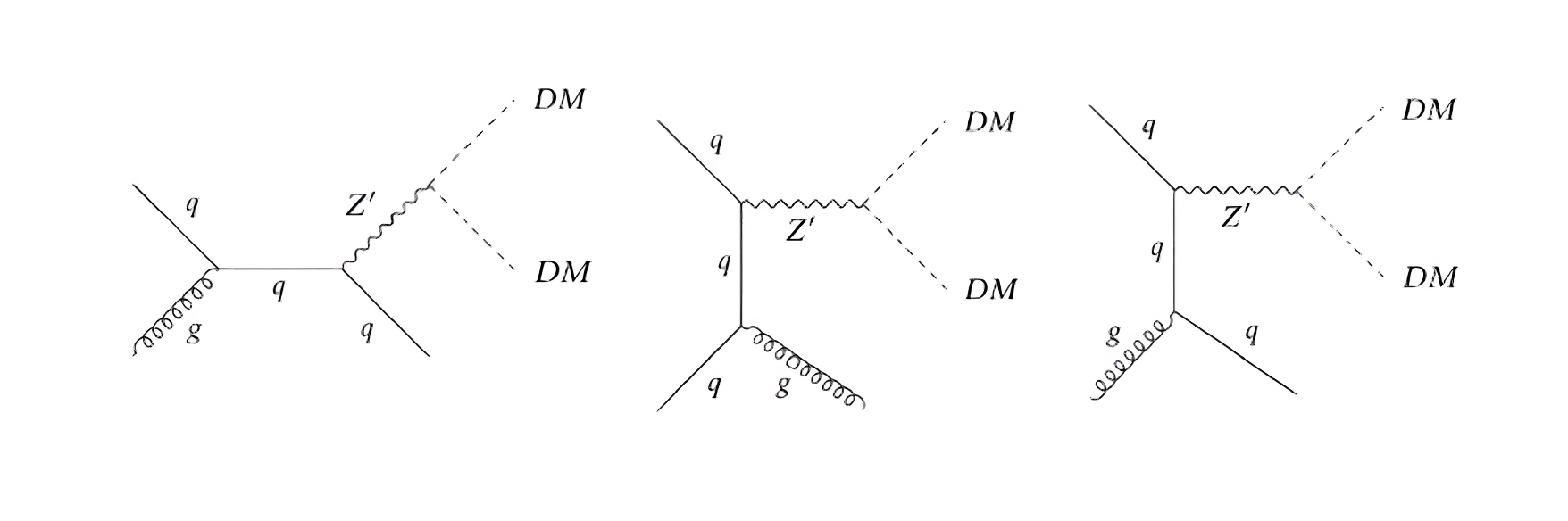}
    \caption{Representative Feynman diagrams for the simplified mono-jet DM benchmark.}
    \label{fig:monojet_feynman}
\end{figure}

We will look at the monojet signature where the invisible DM  pair escapes the detector as missing transverse momentum, recoiling against initial-state radiation that produces a visible jet (see Figure~\ref{fig:monojet_feynman}). The signal is non-resonant: i.e. it modifies tail shapes rather than producing a localized excess, making it inherently harder to isolate from background. The analysis is built around three observables: leading-jet transverse momentum $p_T(j_1)$, missing transverse energy $E\!\!\!\!/_T$, and jet pseudorapidity $\eta(j_1)$. The background is the SM $Z(\to\nu\nu)$+jets process. The datasets are generated through the \textsc{MadGraph5\_aMC@NLO}-\textsc{Pythia8}-\textsc{Delphes}-\textsc{MadAnalysis5} \cite{alwall2014mg5,sjostrand2015pythia,defavereau2014delphes,conte2013madanalysis} pipeline described in Appendix~\ref{app:dm}. 

\paragraph{SR Construction.}
The mono-jet SR definition involves two distinct types of selection. First, \emph{hard cuts} impose trigger-like thresholds on $p_T$ and $E\!\!\!\!/_T$ (applied jointly) and on $|\eta|$. These modify the accepted event distributions across all three observables simultaneously, introducing a qualitatively different type of region variation that might be difficult to learn as a smooth function of $c$. Second, \emph{windows} define upper and lower bounds on each observable's histogram range without altering event selection of other observables. The full SR specification is therefore $c=(p_T^\mathrm{cut},\eta^\mathrm{cut}, p_T^\mathrm{lo}, p_T^\mathrm{up}, E\!\!\!\!/_T^{\,\mathrm{lo}}, E\!\!\!\!/_T^{\,\mathrm{up}}, \eta^\mathrm{lo}, \eta^\mathrm{up})$. As in the bump hunt, the post-selection event count $N_c$ for each observable are included as part of the summary statistic $T_c$ (Eq.~\ref{eq:hist_summary}). To control the complexity of the search space, we limit the number of signal region configurations and used fixed signal regions for both training and test. The combinatorics of 6 $p_T$-cut levels, 6 $\eta$-cut levels, 22 $(p_T^\mathrm{lo},p_T^\mathrm{up})$ window pairs, 22 $(E\!\!\!\!/_T^{\,\mathrm{lo}},E\!\!\!\!/_T^{\,\mathrm{up}})$ window pairs, and 6 $(\eta^\mathrm{lo},\eta^\mathrm{up})$ window pairs yield $\mathcal{O}(10^4)$ unique SR definitions per parameter configuration. All histograms used a fixed binning of 30 bins. Further details on data generation are given in Appendix~\ref{app:dm}.

\begin{figure}[h!]
    \centering
    \includegraphics[width=.75\textwidth]{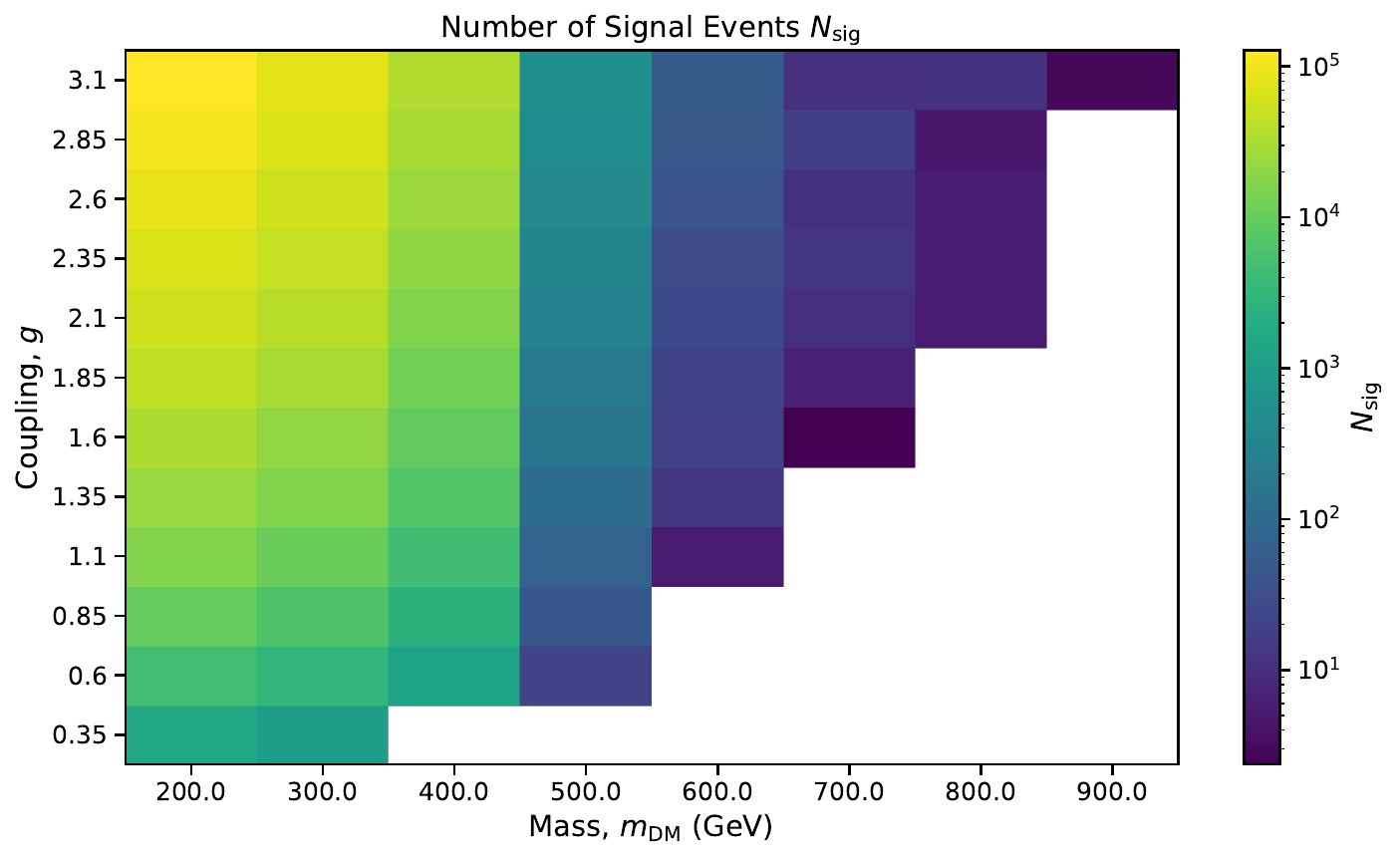}
    \caption{Pre-selection signal yield $\mu_s(\theta)$ across the $(m_\mathrm{DM}, g_\chi)$ parameter plane. The yield varies over five orders of magnitude and empty cells correspond to configurations with less than one signal event at 13 TeV with 139 fb$^{-1}$}
    \label{fig:mx_support}
\end{figure}

\paragraph{Simulation Budget and Event Rates.}
The training set contains only $101$ distinct parameter configurations making the simulation budget more restrictive. Furthermore, the pre-selection signal yield $\mu_s(\theta)$ varies over five orders of magnitude across the parameter plane, from $\mathcal{O}(1)$ at high $m_\mathrm{DM}$ and low $g_\chi$ to $\mathcal{O}(10^5)$ at low mass and strong coupling (Figure~\ref{fig:mx_support}). Empty cells correspond to configurations with less than one signal event at 13 TeV with 139 fb$^{-1}$.

\paragraph{Sparse Support and Gaussian Smoothing.}
With only ${\sim}10^2$ distinct parameter configurations, each paired with $\mathcal{O}(10^4)$ candidate SRs, the flow's target distribution in parameter space is close to a finite set of delta functions. To stabilize training, we replace each exact label $\theta$ by a Gaussian-smoothed target,
\begin{equation}
\tilde{\theta}\sim \mathcal{N}(\theta,\Sigma_{\mathrm{smooth}}),
\label{eq:smoothing}
\end{equation}
where the diagonal widths in $\Sigma_{\mathrm{smooth}}$ are set from the spacing of available training points: approximately $57.9~\mathrm{GeV}$ in $m_{\mathrm{DM}}$ and $0.212$ in $g_\chi$. The smoothing width is a tunable hyperparameter. Reducing it would recover a sharper target, but risks reverting to overconfidence unless more distinct $\theta$ configurations are available to compensate. This encourages local interpolation and suppresses pathological overconfidence. As such, posterior widths, entropy values, and coverage in this benchmark therefore reflect both the underlying physics information and smoothing-induced epistemic uncertainty. This is tolerable for two reasons. First, it leads to conservative rather than overconfident results. Second, smoothing essentially lets pretraining target a coarser, cheaper accuracy and defer sharpening to fine-tuning once a region is chosen. All models are evaluated against the exact test labels rather than the smoothed ones. 

For background-only events, sampling is performed from the prior distribution, which is not of a simple rectangle shape due to the production at LHC requirement. We first compute the convex hull of the training signal $\theta$ points in the (mass, coupling) plane and expand it outward by 10\% from its centroid, giving a region modestly larger than the observed training support. For every background event in a batch, a $\theta$ value is drawn uniformly at random from within this expanded hull. The background term of Eq.\ref{eq:posterior_decomp_simplified} therefore reverts to this hull distribution, which can be seen as the intended prior if training data were infinite. As the expanded hull approximates the prior support, the background-only entropies can slightly exceed $H[\pi(\theta)]$. The changes in the parameter space distributions can be found in Appendix~\ref{app:dm}.

\paragraph{Model Evaluation.}
In addition to the model checkpoint selected by best validation loss (denoted $L$), we also track a second checkpoint selected by best entropy-loss agreement, $\Delta\coloneqq\mathrm{mean}(H-\mathrm{NLL})$ (denoted $\Delta$). The $\Delta$ checkpoint occasionally yields better ranking behavior at the cost of slightly worse posterior quality. Here, we also only report ensembled results, considering single-model results are qualitatively similar but quantitatively slightly worse. 
 
\subsection{Example Inference}\label{subsec:dm_example}
\begin{figure}[h!]
    \centering
    \includegraphics[width=.85\linewidth]{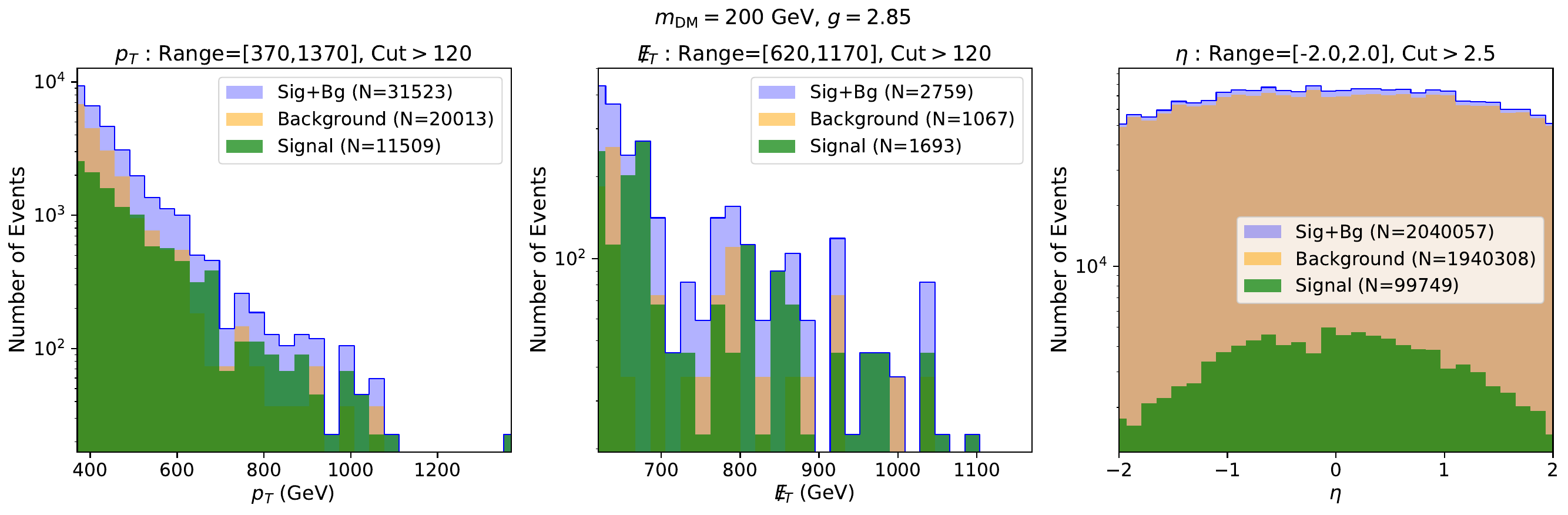}
    \includegraphics[width=.85\linewidth]{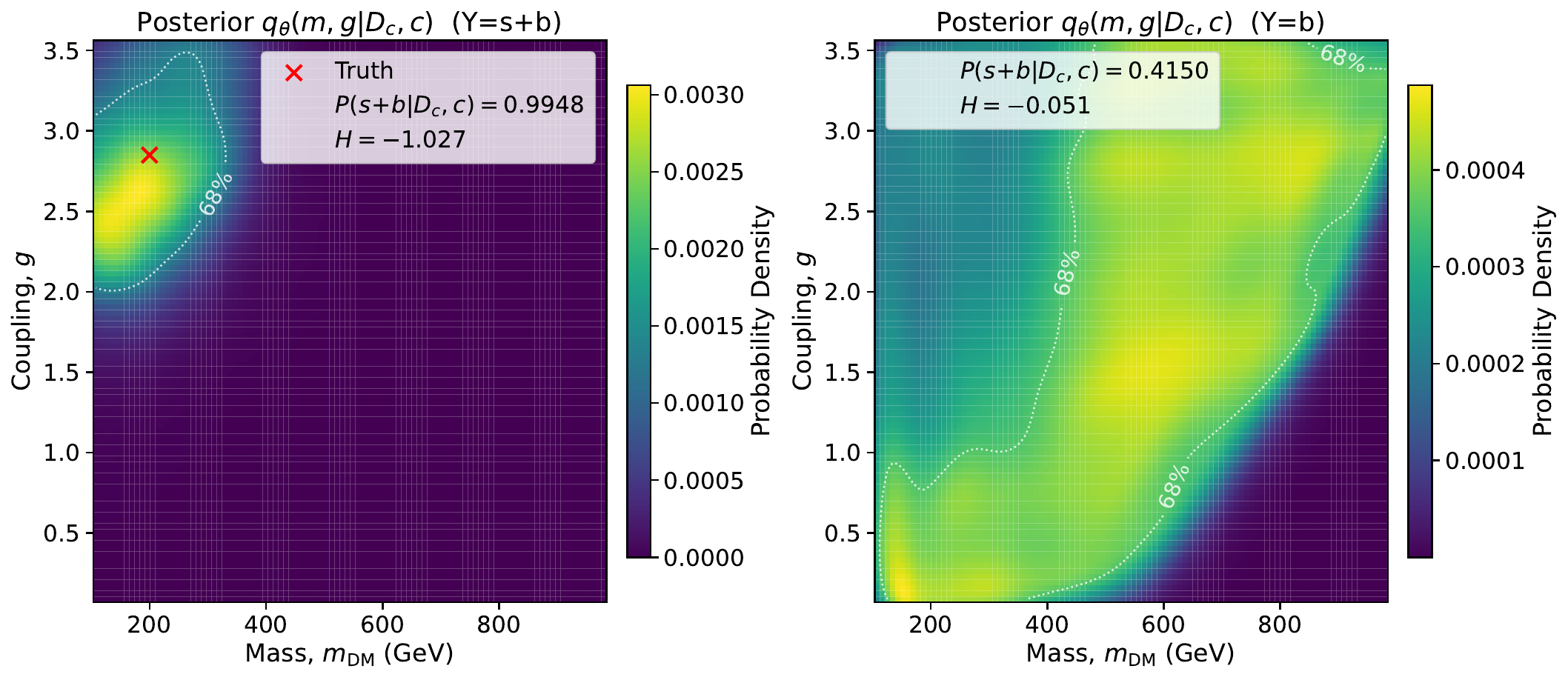}  \caption{HYR example: $m_\mathrm{DM}=200~\mathrm{GeV}$, $g_\chi=2.85$. Top: input histograms for $p_T$, $E\!\!\!\!/_T$, and $\eta$ in the selected SR, showing signal (green), background (orange), and their sum (blue). Bottom: learned posterior $q_\phi(m_\mathrm{DM},g_\chi\mid\mathcal{D}_c,c)$ on a signal-plus-background ensemble (left) and a background-only ensemble (right), with 68\% credible contours. Insets report the classifier output $P(s{+}b\mid\mathcal{D}_c,c)$ and differential entropy $H$.}
    \label{fig:dm_inference_good}
\end{figure}

Figure~\ref{fig:dm_inference_good} shows the RACNN-ClassiFlow inference for a high-yield parameter point ($m_\mathrm{DM}=200~\mathrm{GeV}$, $g_\chi=2.85$, $\mu_s\approx1.1\times10^5$). Signal is clearly visible across all three observables, and the posterior on the signal-plus-background ensemble concentrates near the truth ($P(s{+}b)=0.99$, $H=-1.02$). The background-only posterior is broad with $P(s{+}b)=0.42$ and $H\approx-0.05$. Similar to the bump hunt study, strong signal content produces an informative, low-entropy posterior, while absence of signal yields a broad one with low classifier confidence.

\begin{figure}[h!]
    \centering
    \includegraphics[width=.85\linewidth]{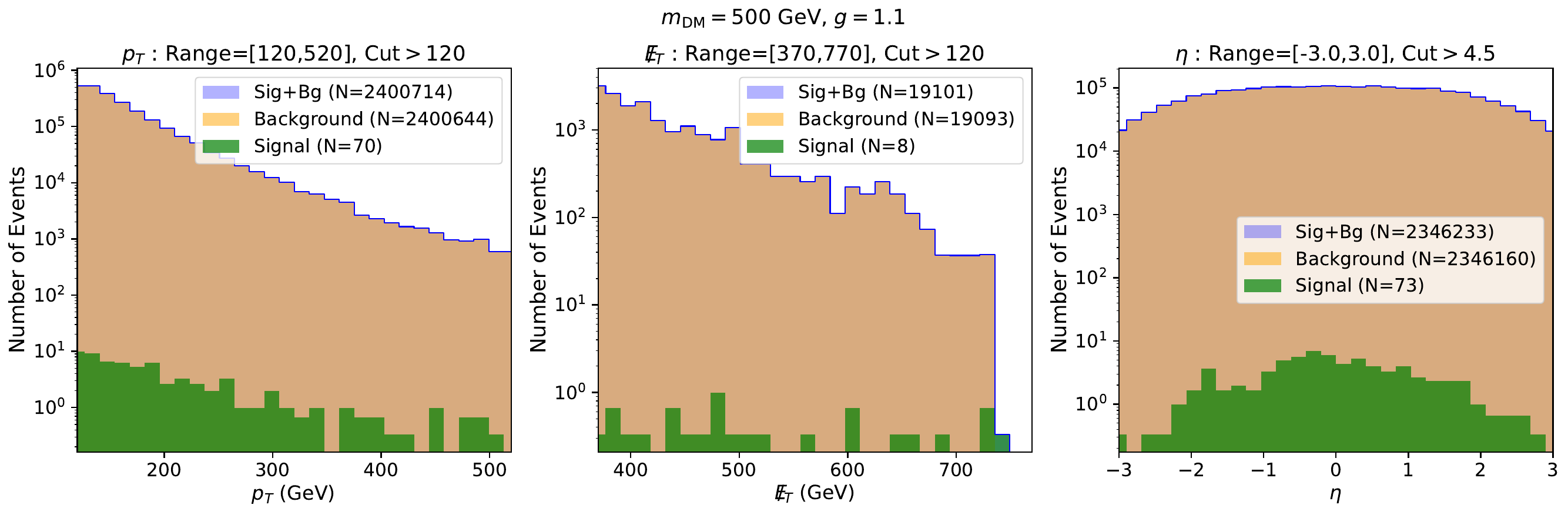}
    \includegraphics[width=.85\linewidth]{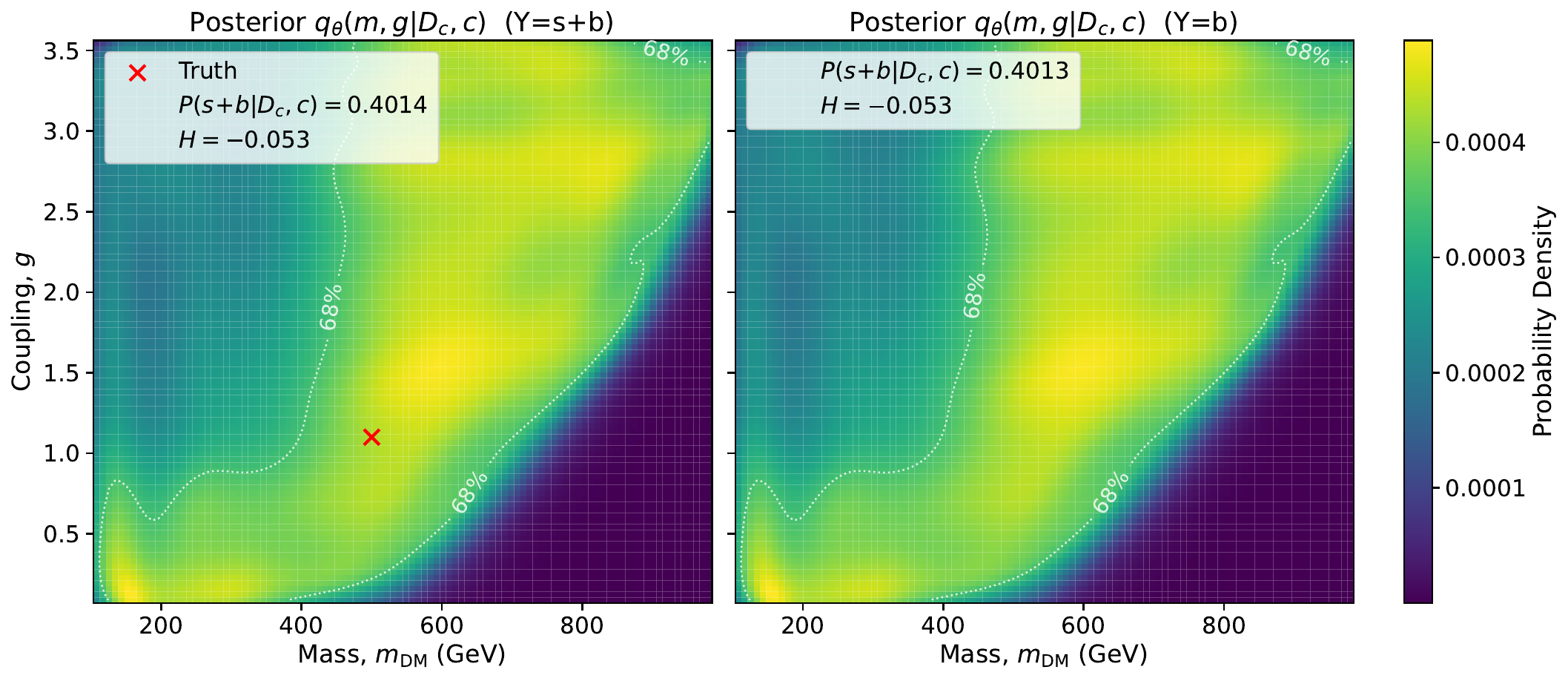}
    \caption{LYR example: $m_\mathrm{DM}=500~\mathrm{GeV}$, $g_\chi=1.1$. Layout as in Figure~\ref{fig:dm_inference_good}. Signal is negligible ($\mathcal{O}(10)$ events against $\mathcal{O}(10^6)$ background); the signal-plus-background and background-only posteriors are virtually identical, and the model has extracted no useful information.}
    \label{fig:dm_inference_mid}
\end{figure}

Figure~\ref{fig:dm_inference_mid} shows a contrasting low-yield case ($m_\mathrm{DM}=500~\mathrm{GeV}$, $g_\chi=1.1$, $\mu_s\approx 1\times10^2$). After selection, less that $100$ signal events survive against $\mathcal{O}(10^6)$  of background and the signal is effectively invisible to the CNN. This is directly reflected in the inference where the signal-plus-background and background-only posteriors are virtually indistinguishable ($P(s{+}b)\approx0.40$, $H\approx-0.05$ for both). 

Both background-only posteriors show notable structured, non-uniform density, concentrating toward regions of parameter space with low preselection yield. In this region, the data is indistinguishable from background, as such the model learns to associate background-like data with these low-yield ensembles. A more informative summary, such as an unbinned approach, would likely shrink this region.

These two examples motivate a regime split for the remainder of this section. We define the \emph{High-Yield Regime} (HYR) as the set of parameter points where the pre-selection signal yield satisfies $\mu_s(\theta)\gtrsim3000$, and the \emph{Low-Yield Regime} (LYR) for the remainder. This is a property of $\theta$, not of $c$. Post-selection yields within HYR can still be small for restrictive cuts. 

\subsection{Posterior Estimation}\label{subsec:dm_nll}

\begin{table}[h!]
\centering
\resizebox{\textwidth}{!}{%
\begin{tabular}{l|cccc|cc}
\toprule
& \multicolumn{4}{c|}{Mean NLL} & \multicolumn{2}{c}{Mean NLL by regime} \\
\cmidrule(lr){2-5} \cmidrule(lr){6-7}
Model & All & $H\le{-0.5}$ & $H\le{-1}$ & $H{=}H^{\theta}_{\min}$ & HYR & LYR \\
\midrule
RACNN-ClassiFlow-$\mathcal{L}$ ens.   & \textbf{-0.870} & \textbf{-1.801} & \textbf{-1.889} & -0.531 & \textbf{-1.525} & \textbf{-0.277} \\
RACNN-ClassiFlow-$\Delta$ ens.        & -0.624          & -1.689          & -1.795          & \textbf{-0.719} & -1.051          & -0.237 \\
RACNN-Flow-$\mathcal{L}$ ens.         & -0.094          & ---             & ---             & -0.095          & -0.077          & -0.109 \\
RACNN-Flow-$\Delta$ ens.              & -0.088          & ---             & ---             & -0.087          & -0.081          & -0.095 \\
\midrule
CNN-ClassiFlow-$\mathcal{L}$ ens.     & -0.695          & -1.705          & -1.834          & -0.203          & -1.224          & -0.216 \\
CNN-ClassiFlow-$\Delta$ ens.          & -0.442          & -1.543          & -1.782          & -0.416          & -0.712          & -0.198 \\
CNN-Flow-$\mathcal{L}$ ens.           & -0.103          & ---             & ---             & -0.101          & -0.096          & -0.109 \\
CNN-Flow-$\Delta$ ens.                & -0.074          & ---             & ---             & -0.073          & -0.053          & -0.092 \\
\bottomrule
\end{tabular}}
\caption{Mean test NLL in the mono-jet study. Column definitions follow Table~\ref{tab:NLL table}. HYR/LYR splits are over $\theta$ with $\mu_s\gtrsim3000$ and the remainder, respectively. }\label{tab:dm_nll}
\end{table}
Table~\ref{tab:dm_nll} compares mean test NLL across model variants, similar to Table~\ref{tab:NLL table} but extended with HYR and LYR splits. Here, we note that the flow-only models (RACNN-Flow, CNN-Flow) effectively fail. Their NLL values are close to zero across all cases with no test examples passing the $H\le-0.5$ entropy threshold (indicated by ``---''). Without the classifier head the posterior head likely faces a harder task to learn the marginal posterior considering the detection probabilities are in it (Eq.~\ref{eq:posterior_decomp_simplified}). As such, the classifier likely acts as a regularizer on the learning of the marginalized posterior. By forcing the shared backbone to learn signal-relevant features for detection, it shapes the latent representation that benefits the posterior head's learning, an effect absent in the bump hunt.\footnote{However, a flow-only model given the event counts but not the region definition does learn (Appendix~\ref{app:necnn}), so the classifier helps but is not strictly required.} ClassiFlow models still produce meaningfully negative NLL and improve under entropy filtering with RACNN-ClassiFlow-$\mathcal{L}$ achieving the best NLL ($-0.87$) and leads under entropy cuts ($-1.89$ at $H\le-1$). Table~\ref{tab:dm_pearson} confirms that the NLL-entropy correlation remains strong for ClassiFlow models ($\rho_p=0.93$ for RACNN-ClassiFlow-$\Delta$). 

The HYR/LYR split reveals the difference in performance. In HYR, RACNN-ClassiFlow-$\mathcal{L}$ reaches $-1.53$, comparable to the entropy-filtered values and confirming that the model learns well where signal is abundant. In LYR, all models produce NLL closer to zero with $\rho_p\approx0$ (Table~\ref{tab:dm_pearson}). Coverage diagnostics are given in Appendix~\ref{app:dm}.

\begin{table}[H]
\centering
\begin{tabular}{lccc}
\toprule
Model & All & HYR & LYR \\
\midrule
RACNN-ClassiFlow-$\mathcal{L}$ ens.   & 0.910  & 0.807 & $-0.059$ \\
RACNN-ClassiFlow-$\Delta$ ens.        & \textbf{0.929}  & \textbf{0.896} & 0.003 \\
RACNN-Flow-$\mathcal{L}$ ens.         & 0.000  & 0.001 & $-0.001$ \\
RACNN-Flow-$\Delta$ ens.              & $-0.001$ & $-0.003$ & $0.000$ \\
\midrule
CNN-ClassiFlow-$\mathcal{L}$ ens.     & 0.893  & 0.830 & $-0.030$ \\
CNN-ClassiFlow-$\Delta$ ens.          & 0.873  & 0.852 & \textbf{0.124} \\
CNN-Flow-$\mathcal{L}$ ens.           & $-0.001$ & 0.000 & $-0.001$ \\
CNN-Flow-$\Delta$ ens.                & 0.001  & 0.001 & $0.002$ \\
\bottomrule
\end{tabular}
\caption{Pearson correlation $\rho_p(\mathrm{NLL},H)$ in the mono-jet study, split by regime. ClassiFlow models maintain strong NLL-entropy correlation overall and in HYR; all models show $\rho_p\approx0$ in LYR.}\label{tab:dm_pearson}
\end{table}

\begin{figure}[H]
    \centering
    \includegraphics[width=\linewidth]{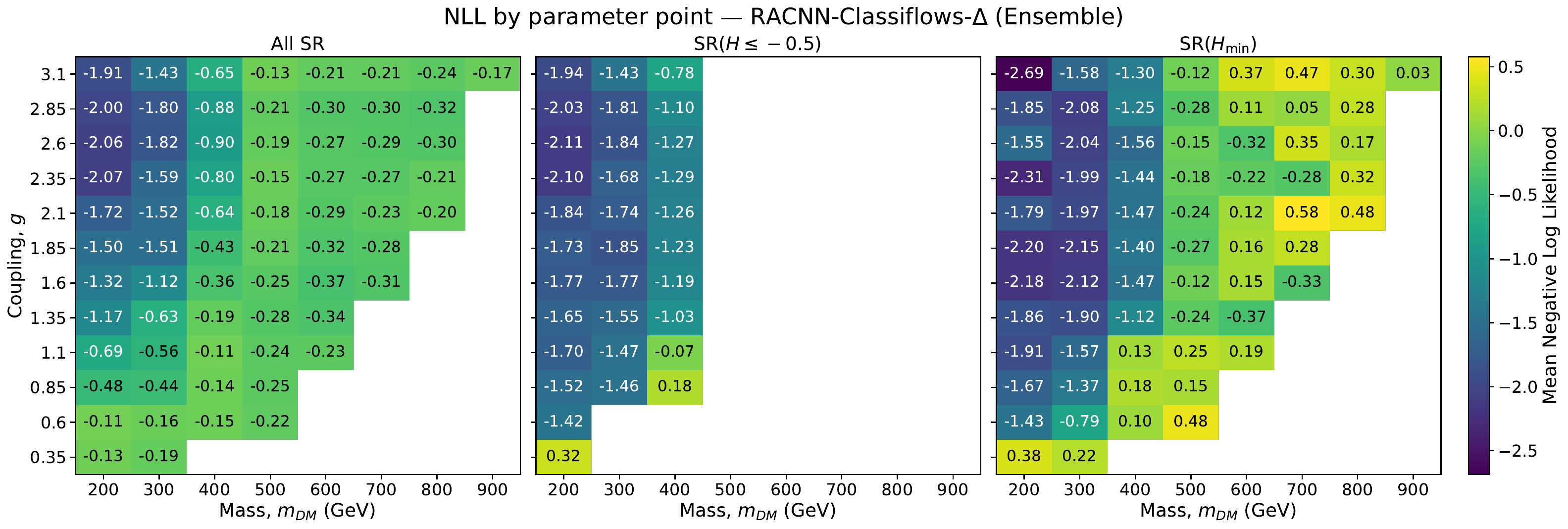}
    \caption{Per-$\theta$ mean NLL for RACNN-ClassiFlow-$\Delta$ ensemble across the $(m_\mathrm{DM},g_\chi)$ parameter plane. Left: all SRs. Middle: SRs with $H\le-0.5$. Right: SR with lowest $H$ per $\theta$. The NLL gradient mirrors the signal-yield landscape of Figure~\ref{fig:mx_support} }
    \label{fig:dm_nll_heatmap}
\end{figure}

Figure~\ref{fig:dm_nll_heatmap} shows the per-$\theta$ NLL across the parameter plane for RACNN-ClassiFlow-$\Delta$ ensemble. Over all SRs, NLL follows the preselection yield of Figure~\ref{fig:mx_support}. Low-mass, high-coupling points (mainly in the HYR) achieve low NLL, while the high-mass, low-coupling corner (mainly in the LYR) are closer to zero. Applying an entropy filter ($H\le-0.5$) removes most LYR $\theta$.  Taking the lowest-$H$ SR per $\theta$ improves HYR points, but several LYR $\theta$ reach positive NLL. Selecting by lowest $H$ can therefore pick overconfident posteriors where the signal is weak. This indicates that entropy may help to identify uninformative SRs, but the model cannot extract useful information from data where signal is too weak.

\subsection{Signal Detection}\label{subsec:dm_detection}
Table~\ref{tab:dm_auc} reports the ROC AUC for signal detection, using either the classifier output ($AUC_C$) or the posterior entropy ($AUC_H$) as the test statistic.

Flow-only models again fail to learn, with $AUC_H\approx0.50$. Region conditioning improves signal detection performances compared to the CNN-counterparts, with part of the gain coming from the event counts alone (see Appendix~\ref{app:necnn}). Among models with classifier head, RACNN-Classifier achieves the highest $AUC_C$ ($0.807$), outperforming the RACNN-ClassiFlow's classifier head ($0.746$). The shared flow objective of ClassiFlow seems to limit the classifier performance. One possible reason is that a standalone region-aware classifier specializes in detection, while a backbone shared with the flow head is pulled toward the information posterior estimation needs. Alternatively, the classifier may exploit artifacts of the training data that the Gaussian smoothing of the flow targets washes out. As detected signals are of limited use if they cannot be used for inference, so we consider this cost small. 

For ClassiFlow models, entropy-based detection is still relatively good but falls short of the classifier's performance. As the entropy is only as informative as the posterior it derives from, the approximation gap diminishes its effectiveness as a detection proxy. The $\mathcal{L}$-checkpoint consistently outperforms the $\Delta$-checkpoint for both statistics. Entropy and classifier output histograms, as well as ROC curves, are given in Appendix~\ref{app:dm}.

\begin{table}[h!]
\centering
\begin{tabular}{lcc | lcc}
\toprule
Model & $AUC_C$ & $AUC_H$ & Model & $AUC_C$ & $AUC_H$ \\
\midrule
RACNN-Classifier ens.              & \textbf{0.807} & ---            & CNN-Classifier ens.              & 0.722 & ---   \\
RACNN-ClassiFlow-$\mathcal{L}$ ens. & 0.746         & \textbf{0.703} & CNN-ClassiFlow-$\mathcal{L}$ ens. & 0.731 & 0.672 \\
RACNN-ClassiFlow-$\Delta$ ens.      & 0.722         & 0.650          & CNN-ClassiFlow-$\Delta$ ens.      & 0.693 & 0.607 \\
RACNN-Flow-$\mathcal{L}$ ens.       & ---           & 0.500          & CNN-Flow-$\mathcal{L}$ ens.       & ---   & 0.500 \\
RACNN-Flow-$\Delta$ ens.            & ---           & 0.500          & CNN-Flow-$\Delta$ ens.            & ---   & 0.500 \\
\bottomrule
\end{tabular}
\caption{ROC AUC for signal detection in the mono-jet study. $AUC_C$: classifier output. $AUC_H$: entropy as test statistic. ``---'': model lacks the corresponding head. ``ens.'': ensemble.}\label{tab:dm_auc}
\end{table}

\subsection{Signal Region Evaluation}\label{subsec:dm_sr_eval}
For simplicity, here, $Z$ is the mean over the significance of the three observables. Results with the significance per observable can be found in Appendix~\ref{app:dm}. Flow-only models are excluded from this comparison as they learn no signal-dependent structure. Given the strong regime dependence observed, we report correlations for the full test set and for the HYR and LYR splits separately.
\begin{table}[h!]
    \centering
    \textbf{Classifier logit $\Lambda$ vs. significance $Z$}\\[2pt]
    \begin{tabular}{l|lll}
    \toprule
    Model                              & $ \rho_s(\Lambda,Z) $ & $ \rho_s(\Lambda,Z)_\text{HYR} $ & $ \rho_s(\Lambda,Z)_\text{LYR} $ \\
    \midrule
    RACNN-ClassiFlow-$\mathcal{L}$ ens. & \textbf{0.799} & 0.720          & 0.066          \\
    RACNN-ClassiFlow-$\Delta$ ens.      & 0.732          & \textbf{0.757} & -0.113         \\
    RACNN-Classifier ens.               & 0.792          & 0.408          & \textbf{0.344} \\
    \midrule
    CNN-ClassiFlow-$\mathcal{L}$ ens.   & 0.757          & 0.680          & -0.006         \\
    CNN-ClassiFlow-$\Delta$ ens.        & 0.662          & 0.751          & -0.067         \\
    CNN-Classifier ens.                 & 0.732          & 0.657          & -0.002         \\
    \bottomrule
    \end{tabular}

    \vspace{8pt}
    \textbf{Posterior entropy $H$ vs. significance $Z$}\\[2pt]
    \begin{tabular}{l|lll}
    \toprule
    Model                              & $ \rho_s(H,Z) $     & $ \rho_s(H,Z)_\text{HYR} $ & $ \rho_s(H,Z)_\text{LYR} $ \\
    \midrule
    RACNN-ClassiFlow-$\mathcal{L}$ ens. & \textbf{-0.775} & \textbf{-0.833} & \textbf{-0.080} \\
    RACNN-ClassiFlow-$\Delta$ ens.      & -0.634          & -0.811          & -0.014          \\
    \midrule
    CNN-ClassiFlow-$\mathcal{L}$ ens.   & -0.687          & -0.732          & -0.050          \\
    CNN-ClassiFlow-$\Delta$ ens.        & -0.485          & -0.639          & -0.003          \\
    \bottomrule
    \end{tabular}
    \caption{Global Spearman correlations between the ranking criteria and significance in the mono-jet study, computed over all $(\theta,\mathrm{SR})$ test pairs and split by regime. ``ens.'': ensemble.}
    \label{tab:dm_spearman_global}
\end{table}

Table~\ref{tab:dm_spearman_global} reports the global Spearman correlations, pooled over all $(\theta,\mathrm{SR})$ test pairs. Both criteria track significance, and region-aware models outperform their CNN counterparts. Correlations are higher in HYR than in LYR, with LYR correlations closer to zero. When the model extracts no information, its criteria are noise, reinforcing the regime dependence established above. The RACNN-Classifier is an exception with its correlations dropping to $0.408$ in HYR and $0.344$ in LYR. The model likely learns to distinguish between signal and background, but not the size of the yield, consistent with its high $AUC_C$ (see Section~\ref{subsec:dm_detection}).

Table~\ref{tab:dm_lambda_h} shows the correlation between the two criteria themselves. Here, $\rho_s(\Lambda,H)$ is strongly negative for ClassiFlow models, reaching $-0.899$ in HYR for RACNN-ClassiFlow-$\mathcal{L}$. Both heads share a backbone which approximate marginals of the same joint posterior and thus encode the same signal information (Eq.~\ref{eq:two_heads}). In LYR, this internal consistency also disappears. 

\begin{table}[h!]
    \centering
 \begin{tabular}{l|lll }
\toprule
 Model                       &$ \rho_s(\Lambda,H) $&$ \rho_s(\Lambda,H)_\text{HYR} $&$ \rho_s(\Lambda,H)_\text{LYR} $  \\
\midrule
 RACNN-ClassiFlow-$\mathcal{L}$ ens.  & \textbf{-0.805}  & \textbf{-0.899 }       & \textbf{-0.109}      \\
 RACNN-ClassiFlow-$\Delta$ ens.       & -0.626  & -0.888        & 0.120       \\
\midrule
 CNN-ClassiFlow-$\mathcal{L}$ ens.    & -0.702  & -0.889        & 0.071       \\
 CNN-ClassiFlow-$\Delta$ ens.         & -0.449  & -0.800        & 0.209       \\
\bottomrule
\end{tabular}
    \caption{Spearman correlation between the two ranking criteria, split by regime. The strong negative correlation in HYR reflects the shared backbone (Eq.~\ref{eq:two_heads}) whereas in LYR the internal consistency disappears along with the signal information.}
    \label{tab:dm_lambda_h}
\end{table}

\begin{figure}[h!]
    \centering 
    \includegraphics[width=\linewidth]{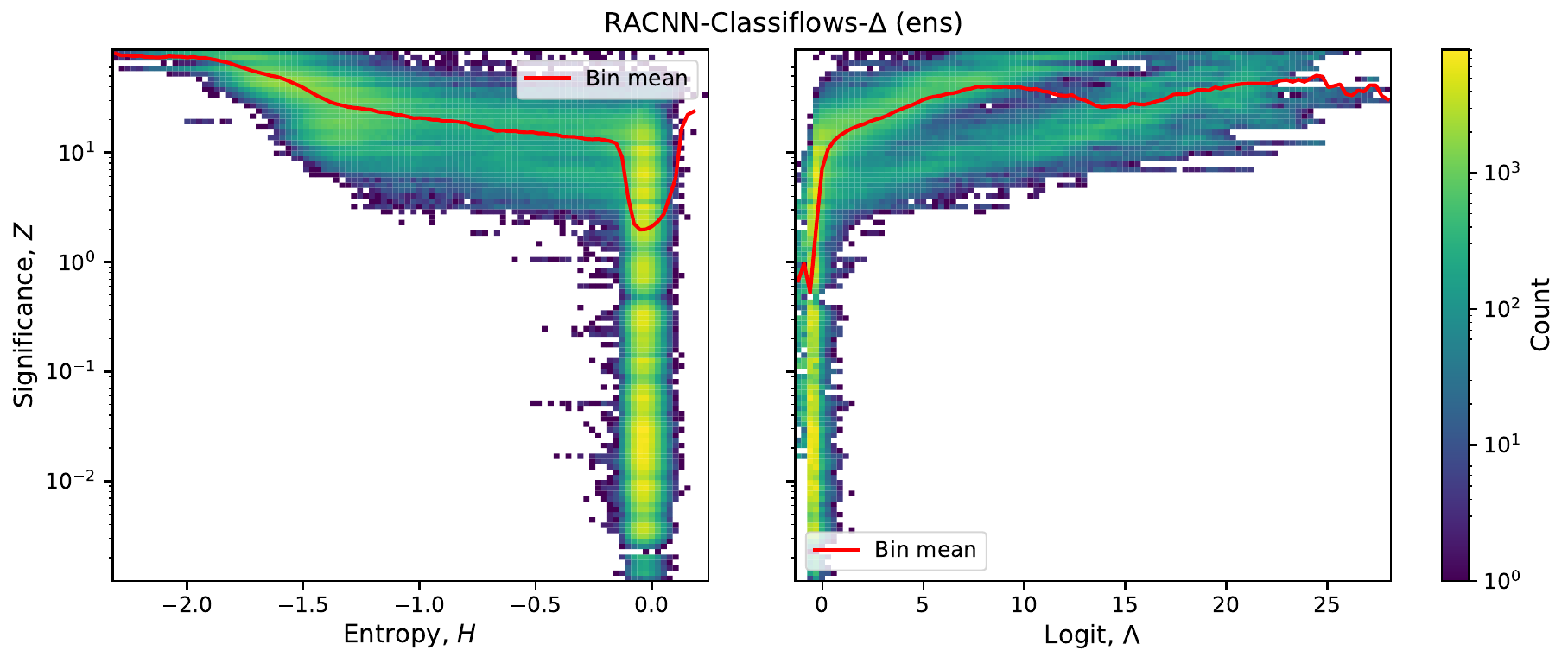}
    \caption{Significance $Z$ against entropy $H$ (left) and classifier logit $\Lambda$ (right) over all test $(\theta,\mathrm{SR})$ pairs, for the RACNN-ClassiFlow-$\Delta$ ensemble. Red: bin mean of $Z$.}
    \label{fig:dm_signif_global}
\end{figure}

Figure~\ref{fig:dm_signif_global} shows the distribution of $Z$ against $H$ and $\Lambda$ for the RACNN-ClassiFlow-$\Delta$ ensemble. As in the bump hunt, $Z$ rises with decreasing $H$ and increasing $\Lambda$, with two differences. First, a large population sits at $H\approx0$ across the full range of $Z$. The model cannot distinguish these regions from background, even when a sizable excess is present, possibly because the histograms are a poor summary statistic. Second, the $\Lambda$--$Z$ distribution separates into two bands at large $\Lambda$. This likely reflects the classifier switching between yield-driven at higher yield ensembles and shape-driven evidence at lower yield ensembles. Further breakdowns are given in Appendix~\ref{app:dm}. 

\paragraph{Targeted Region Ranking}\label{subsubsec:dm_pertheta}
Region optimization for a hypothesized signal requires the targeted, per-$\theta_p$ $\rho_s(\Lambda,Z)$ and $\rho_s(H,Z)$. Table~\ref{tab:dm_spearman_pertheta} reports the mean and standard deviation of the HYR Spearman correlations across SRs, computed at fixed $\theta_p$ or at fixed ($\theta_p$, hard cut). Corresponding tables for all $\theta_p$ and LYR are in Appendix~\ref{app:dm}. At fixed $\theta_p$, the means are close to zero for every model, and for RACNN-ClassiFlow-$\mathcal{L}$, the $\Lambda$--$Z$ correlation even carries the wrong sign ($-0.16\pm0.10$). Fixing the hard cut shows the ranking behavior when only the windows vary. The correlations recover the expected sign on average ($0.28\pm0.37$ and $-0.22\pm0.29$ for RACNN-ClassiFlow-$\Delta$).

\begin{table}[h!]
    \centering
\resizebox{\textwidth}{!}{%
\begin{tabular}{l|ll|ll}
\toprule
                                         & per-$\theta_p$                      &                             & per-($\theta_p$, cut)                      &  \\ 
\midrule
 Model                                   &$ \rho_s(\Lambda,Z) $                      & $ \rho_s(H,Z) $                     &$ \rho_s(\Lambda,Z) $                      & $ \rho_s(H,Z) $                     \\ 
\midrule
 RACNN-ClassiFlow-$\mathcal{L}$ ens.  & -0.160 $\pm$ 0.104 & 0.002 $\pm$ 0.174  & 0.201 $\pm$ 0.330 & -0.124 $\pm$ 0.305  \\
 RACNN-ClassiFlow-$\Delta$ ens.       & \textbf{0.023} $\pm$ 0.176  & \textbf{-0.105} $\pm$ 0.158 & \textbf{0.283} $\pm$ 0.372 & \textbf{-0.220} $\pm$ 0.287  \\
 RACNN-Classifier ens.                & 0.031 $\pm$ 0.163  & ---            & 0.223 $\pm$ 0.339 & ---             \\
\midrule
 CNN-ClassiFlow-$\mathcal{L}$ ens.    & -0.025 $\pm$ 0.115 & -0.088 $\pm$ 0.112 & 0.140 $\pm$ 0.397 & -0.185 $\pm$ 0.326  \\
 CNN-ClassiFlow-$\Delta$ ens.         & 0.127 $\pm$ 0.155  & -0.049 $\pm$ 0.082 & 0.133 $\pm$ 0.401 & -0.091 $\pm$ 0.269  \\
 CNN-Classifier ens.                  & 0.018 $\pm$ 0.167  & ---            & 0.150 $\pm$ 0.361 & ---             \\
\bottomrule
\end{tabular}}
    \caption{HYR Spearman correlations computed per $\theta_p$ (left) and per $(\theta_p,\text{hard cut})$ group (right), reported as mean $\pm$ std. Corresponding tables for all $\theta$ and for LYR are in Appendix~\ref{app:dm}.}
    \label{tab:dm_spearman_pertheta}
\end{table}

\begin{figure}[h!]
    \centering
    \includegraphics[width=0.78\linewidth]{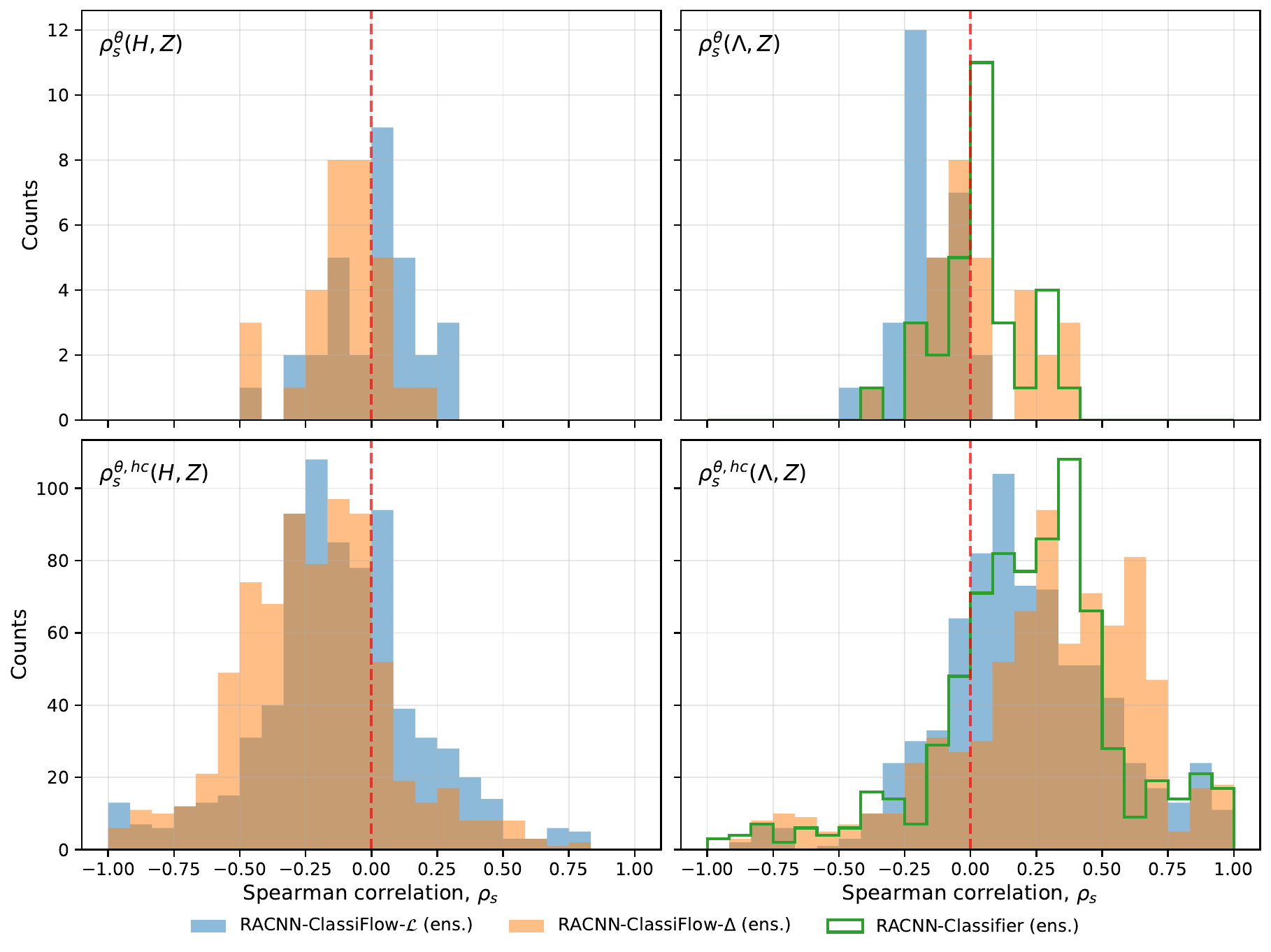}
    \caption{Distributions of per-$\theta_p$ (top) and per-$(\theta_p,\text{hard cut})$ (bottom) Spearman correlations between each ranking criterion and significance, $\rho_s(H,Z)$ (left) and $\rho_s(\Lambda,Z)$ (right), in HYR, for RACNN-based models. The red dashed line marks $\rho_s=0$.}
    \label{fig:dm_spearman_hist_racnn}
\end{figure}

Figure~\ref{fig:dm_spearman_hist_racnn} shows the distributions behind these means for the RACNN-based models. The per-$\theta_p$ distributions ($\rho_s^{\theta}$, top rows) are narrow and centered near zero. The per-($\theta_p$,cut) distributions ($\rho_s^{\theta, hc}$, bottom rows) are broader and shifted toward the expected sign, but a substantial minority has the opposite sign.

The pooled correlations therefore come from $\theta$-dependence of $Z$, but not from the $c$-dependence that signal region optimization needs. The model has learned the window dependence to some degree, but not the hard-cut dependence. Once the hard cuts are fixed, the rankings get more reliable, but not enough to be trusted for all hypothesis.

These findings plausibly traced back to the implementation (Section~\ref{subsec:dm_setup}). While we have increased utilization $\mathcal{D}$ by separating them into $\mathcal{D}_c$ via SRs, we have chosen a small predefined set of hard cuts and windows to limit the combinatorial explosion of SRs (${\sim}10^4$ SRs per $\theta$). The hard cuts take only 6 ($p_T$) and 6 ($\eta$) discrete levels, compared to 22 window pairs per observable. Thus, the training data offers little support for interpolating across cuts. As such, the model likely treats them as discrete modes rather than a continuous variable. Instead of using predefined cuts, one can package the data into SRs on-the-fly, with hard cuts and windows sampled at every instance during training akin to the data-augmentation approach. It is also worth noting that hard cuts modify the accepted distributions of all three observables simultaneously, a qualitatively harder dependence than the resolution-like effect of a window. 

A better summary network that compress the four vectors into one learned variable\cite{simpson2022neos} would allow us to avoid the combinatorial explosion of SR definitions. An attention-based network would also likely improve the model's ability to learn this hard-cut dependence.

Both ranking criteria are also evaluated on a single simulated ensemble per $(\theta,c)$ rather than averaged over many, which adds MC variance on top of the approximation error, see Appendix~\ref{app:ranking}.  The logit also targets the prior-averaged signal, so it penalizes regions where $\theta_p$ is atypical of that average, even for a calibrated classifier.

\subsection{Fine-tuning}\label{subsec:dm_ft}
\begin{figure}[H]
    \centering
    \includegraphics[width=\linewidth]{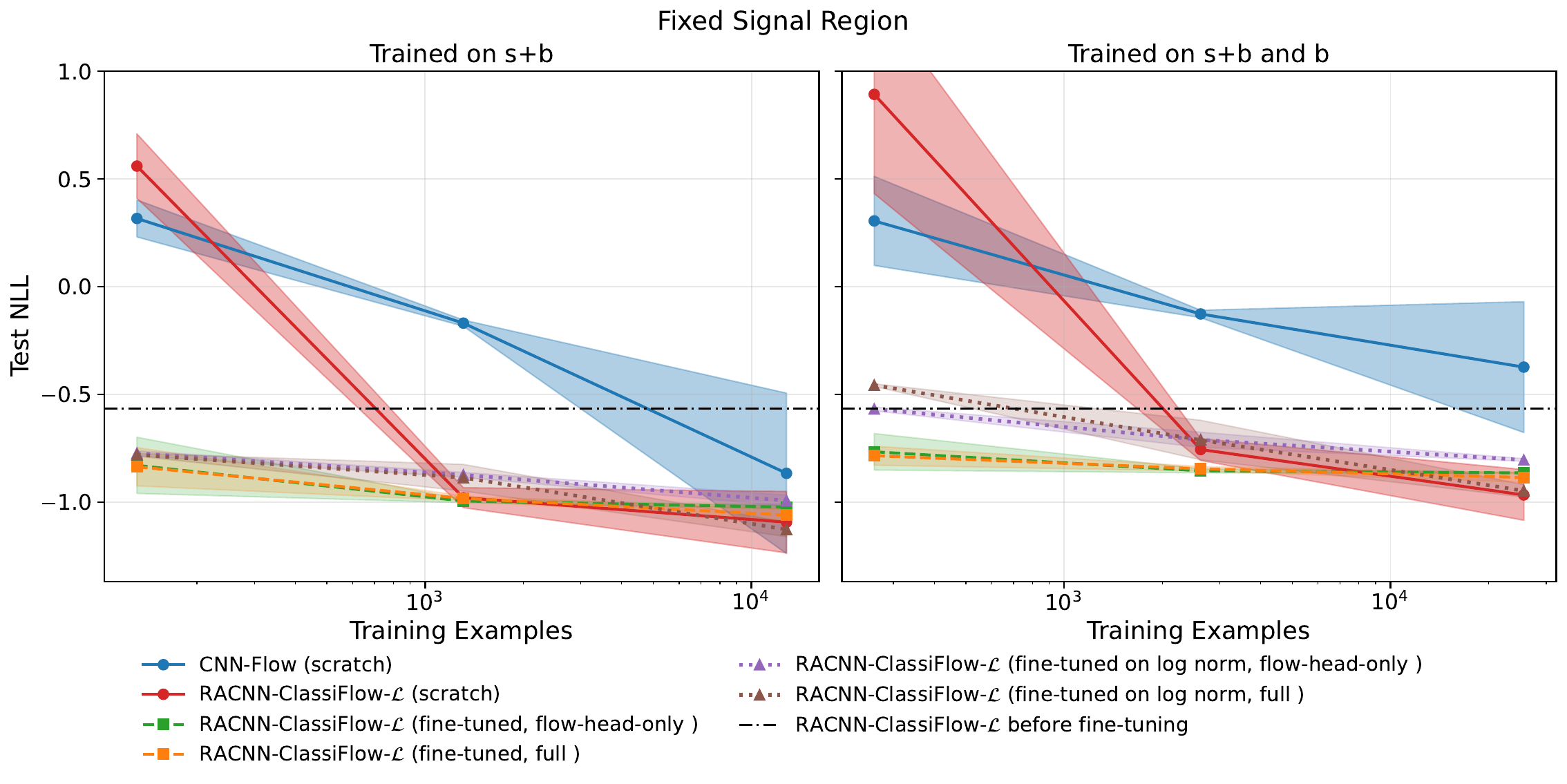}
\caption{Test NLL against fine-tuning data size for the fixed signal region, for models trained on s+b ensembles (left) and on s+b and b ensembles (right). Dash-dotted line: pretrained model before fine-tuning. }
    \label{fig:dm_ft}
\end{figure}

Once a signal region is fixed for the mono-jet benchmark, the amortized model can be specialized on data generated for that specific region. We demonstrate this for a fixed signal region defined by $p_T^{\rm cut} = 120$ GeV and $\eta^{\rm cut} = 4.5$, with histogram windows $p_T, E_T^{\rm miss} \in [120, 1500]$ GeV and $\eta \in [-4.5, 4.5]$. Each of these values sits at the boundary of the range spanned during region-conditioned pretraining, so the fixed region chosen here is the most inclusive one.

The fine-tuning training set consists of 1, 10, and 100 $\mathcal{D}_c$ per $\theta$ across the available parameter configurations.. This sparse sampling mimics the practical scenario where additional targeted simulation may be affordable for a chosen region but remains limited.

In this specific signal region, log-scale histogram normalization is better suited than the linear scale used in the pretrained model, and it is used for the from-scratch models.\footnote{Preliminary tests show that none of the from-scratch models were able to learn effectively with linear scale normalization, with all NLL values close to or above zero.} We start from a single pretrained RACNN-ClassiFlow-$\mathcal{L}$ model and fine-tune it in two ways. Head-only fine-tuning trains only the flow head. Full fine-tuning trains the whole model. Both are done with linear and with log normalization. As baselines, we train RACNN-ClassiFlow-$\mathcal{L}$ and CNN-Flow from scratch. Training on s+b data only learns the signal posterior, and training on both s+b and b data learns the marginal posterior. Both are tested on s+b ensembles.

Figure~\ref{fig:dm_ft} shows the test NLL against the number of fine-tuning training examples, averaged over 5 independent runs. At 1 $\mathcal{D}_c$ per $\theta$, every fine-tuned model outperforms the from-scratch models. With linear normalization, fine-tuning works although no from-scratch model learns with linear inputs, but its gains flatten beyond 10 $\mathcal{D}_c$ per $\theta$, for both head-only and full fine-tuning. With log normalization, full fine-tuning keeps improving and matches the from-scratch RACNN-ClassiFlow-$\mathcal{L}$ at larger budgets within the spread across runs. Pretraining thus helps most where targeted simulation is scarce. More systematic exploration of fine-tuning hyperparameter choices, particularly for fixed-region model selection, is possible but beyond the scope of this paper.

%% file: appendix_ranking.tex
\section{Ranking Criteria: Statistical Interpretation}\label{app:ranking}
We follow the notation of Section~\ref{sec:theory}. A region $c$ selects the accepted ensemble $\mathcal{D}_c$ from the simulated events. The benchmark parameter $\theta_p$ is the hypothesized signal for which regions are ranked. Ensembles simulated at $\theta_p$ follow the signal-plus-background likelihood $p(\mathcal{D}_c\mid\theta_p,s{+}b,c)$.

From the classifier head, the logit $\Lambda(\mathcal{D}_c,c)$ (Eq.~\ref{eq:logit_decomp}) evaluated on a single $\theta_p$ simulated dataset $\mathcal{D}_c\sim p(\mathcal{D}_c\mid\theta_p,s+b,c)$ gives a per-$\theta_p$ detection score. Its expectation over $p(\mathcal{D}_c\mid\theta_p,s+b,c)$ defines the targeted detection criterion,
\begin{equation}
    \ell(c\mid\theta_p)
    = \mathbb{E}_{\mathcal{D}_c\sim p(\mathcal{D}_c\mid \theta_p,s+b,c)}
      \!\left[\Lambda(\mathcal{D}_c,c)\right]
    = \KL\!\left(p_{\theta_p}\,\|\,p_b\right)
    - \KL\!\left(p_{\theta_p}\,\|\,p_{s+b}\right),
    \label{eq:expected_logit}
\end{equation}
where $p_{\theta_p}=p(\mathcal{D}_c\mid\theta_p,s+b,c)$, $p_b=p(\mathcal{D}_c\mid b,c)$, $p_{s+b}=p(\mathcal{D}_c\mid s{+}b,c)$, and the second equality follows from Eq.~\ref{eq:logit_decomp} for a calibrated classifier. It is large when data generated at $\theta_p$ deviates strongly from the background hypothesis while remaining consistent with the prior-averaged signal+background class.

Averaging over $\theta_p\sim\pi(\theta)$ yields the prior-averaged detection criterion,
\begin{equation}
    \ell_\pi(c) \coloneqq  \mathbb{E}_{\theta_p\sim\pi}\!\left[\ell(c\mid\theta_p)\right]
    = \KL\!\left(p_{s+b}\,\|\,p_b\right),
    \label{eq:ell_avg}
\end{equation}
the KL divergence between the prior-averaged signal likelihood $p(\mathcal{D}_c\mid s{+}b,c)$ and the background likelihood $p(\mathcal{D}_c\mid b,c)$, measuring separability across the full prior without fixing a signal hypothesis.

From the posterior head, the entropy $H[q_\phi(\theta\mid\mathcal{D}_c,c)]$ (Eq.~\ref{eq:nll_decomp}) evaluated on a single $\theta_p$ simulated dataset $\mathcal{D}_c\sim p(\mathcal{D}_c\mid\theta_p,s+b,c)$ gives a per-$\theta_p$
constraint score.\footnote{Estimated as $\widehat{H}[q_\phi]\approx-\frac{1}{M}\sum_{j}\log q_\phi(\theta^{(j)}\mid\mathcal{D}_c,c)$ with $\theta^{(j)}\sim q_\phi(\theta\mid\mathcal{D}_c,c)$.} Its expectation over $p(\mathcal{D}_c\mid\theta_p,s+b,c)$ defines the targeted inference criterion,
\begin{equation}
    \bar{H}(c\mid\theta_p)
    \coloneqq \mathbb{E}_{\mathcal{D}_c\sim p(\mathcal{D}_c\mid\theta_p,s+b,c)}\!\left[H[q_\phi(\theta\mid\mathcal{D}_c,c)]\right].
    \label{eq:hbar_targeted}
\end{equation}
It is small when accepted data at $\theta_p$ tightly constrains $\theta$, and near $H[\pi(\theta)]$ when the region is background-like.
Its prior-averaged form is
\begin{equation}
    \bar{H}_\pi(c)
    \coloneqq \mathbb{E}_{\theta_p\sim\pi}\!\left[\bar{H}(c\mid\theta_p)\right]
    = H[\pi(\theta)] - I(\theta;\mathcal{D}_c\mid s+b,c),
    \label{eq:hbar_avg}
\end{equation}
with expected information gain $\mathcal{I}(c\mid\theta_p) = H[\pi(\theta)] - \bar{H}(c\mid\theta_p)$, whose prior average is the mutual information $I(\theta;\mathcal{D}_c\mid s+b, c)$ of Eq.~\ref{eq:hbar_avg}. As seen in Eq.~\ref{eq:posterior_decomp_simplified} in background-like regimes, $\bar{H}$ stays near $H[\pi(\theta)]$ and drops where signal is informative, so it is large in regions where the hypothesized signal is absent or undetectable without presupposing its presence.

Changing $c$ feeds through the yield and shape changes of Eqs.~\ref{eq:selected_densities}--\ref{eq:postselection_yields} into the irreducible entropy floor of Eq.~\ref{eq:nll_entropy_limit}, which the learned entropy approaches as the KL term of Eq.~\ref{eq:nll_decomp} vanishes. Since $H[\pi(\theta)]$ is $c$-independent, ranking regions by lower $\bar{H}(c\mid\theta_p)$ is equivalent to ranking by higher $\mathcal{I}(c\mid\theta_p)$.

$\ell$ measures how separable the accepted signal data is from background, while $\bar{H}$ measures how poorly the region constrains $\theta$ (the detection and inference sides respectively). Each induces an ordering of candidate regions, and the orderings need not coincide. A region can be well suited to discovery but poorly suited to measurement, or vice-versa. 

In this work, prior-averaged rankings are estimated by averaging the targeted criteria over a MC sample $\{\theta_p^{(k)}\}\sim\pi(\theta)$. For both criteria, single simulated datasets are used ($K=1$), reusing the fixed simulation pool without additional dataset generation. This introduces MC variance in the rankings but avoids regenerating datasets per candidate region. At $K=1$, $\ell(c\mid\theta_p)$ and $\bar{H}(c\mid\theta_p)$ reduce to $\Lambda(\mathcal{D}_c,c)$ and $H[q_\phi(\theta\mid\mathcal{D}_c,c)]$, respectively, evaluated on that single dataset.

The identities in Eqs.~\ref{eq:expected_logit}--\ref{eq:hbar_avg} hold exactly in the calibrated, well-trained limit, and otherwise up to the classifier calibration error and the approximation error of $q_\phi$. The identity holds for the signal-conditioned posterior. The learned marginal posterior reaches it when $p(s{+}b\mid\mathcal{D}_c,c)\to1$. These gaps are largest in difficult regimes (low signal fraction, weak separability), so one can only treat these criteria as ranking tools for shortlisting regions rather than as replacements for dedicated optimization of the selection in these regimes. 

%% file: appendix_bh.tex
\section{Bump Hunt: Supplementary Material}\label{app:bump}
\subsection{Model Details}\label{app:bump_model}
\begin{table}[h]
\centering
{\setlength{\aboverulesep}{0pt}\setlength{\belowrulesep}{0pt}
\renewcommand{\arraystretch}{1.2}
\begin{tabular}{lccc|ccc}
\toprule
 & \multicolumn{3}{c|}{RACNN} & \multicolumn{3}{c}{CNN} \\
\cmidrule(lr){2-4}\cmidrule(lr){5-7}
 & ClassiFlow & Flow & Classifier & ClassiFlow & Flow & Classifier \\
\midrule
Inputs         & \multicolumn{3}{c|}{$\mathbf{h}_c$, $c$, $N_c$} & \multicolumn{3}{c}{$\mathbf{h}_c$} \\
CNN layers     & \multicolumn{3}{c|}{3 conv.\ + 2 dense layers} & \multicolumn{3}{c}{3 conv.\ + 2 dense layers} \\
Dense layers   & \multicolumn{3}{c|}{3 dense layers}            & \multicolumn{3}{c}{---} \\
Backbone       & \multicolumn{3}{c|}{3 dense layers, 25 units}  & \multicolumn{3}{c}{3 dense layers, 25 units} \\
Output heads   & flow + class. & flow & class. & flow + class. & flow & class. \\
Flow           & \multicolumn{3}{c|}{3 Gaussianization + 1 affine} & \multicolumn{3}{c}{3 Gaussianization + 1 affine} \\
Activation     & \multicolumn{3}{c|}{ReLU} & \multicolumn{3}{c}{ReLU} \\
Parameters     & 31,060 & 29,059 & 6,834 & 30,194 & 28,193 & 5,968 \\
\bottomrule
\end{tabular}}
\caption{Architecture and parameter count of the bump-hunt models. Rows follow the components of Table~\ref{tab:models}.}
\label{tab:bh_arch}
\end{table}
Table~\ref{tab:bh_arch} lists the architecture of the bump-hunt models. The histogram enters the CNN layers while the region $c=(x_\mathrm{lo},x_\mathrm{hi})$ and the event count $N_c$ enter the dense layers. Their outputs are concatenated in the shared backbone, which feeds the flow and classifier heads. The dense layers add 866 parameters, under 3\% of the ClassiFlow model, so the gap between RACNN and CNN models does not come from the model size. All models are trained with the Adam optimizer at a learning rate of $10^{-3}$ and batch size 512, for at most 500 epochs with an early-stopping patience of 30 epochs. For ClassiFlow models, the first 10 epochs train the classifier loss only.
 
\subsection{Data Generation and Training Details}\label{app:bump_data}

The parameter space $\theta$ was sampled randomly, yielding 477 unique configurations. For each fixed $\theta$, corresponding SRs based on cuts $c$ were chosen and signal and background events were generated independently before being binned into histograms according to the SR definitions below.

Two families of SRs were used. Predefined SRs were constructed by varying the window size in steps of 2.5, from 2.5 up to 30, and varying the lower edge of the window in steps of 2.5, which yields 78 distinct windows. Randomly sampled SRs were generated in equal number to the predefined set, subject only to a minimum bin width of 2.5, for 156 windows per $\theta$ in total. All histograms used a fixed binning of 100 bins. The resulting training dataset comprised $477\times156\times2=148{,}824$ examples, split 80/20 into training and validation sets via $\theta$. A filter was applied to reclassify SRs with no signal events as background-only data. While the signal-plus-background to background-only ratio is $1:1$ before reclassification, it becomes approximately $0.43:0.57$ after it. Reclassification slightly departs from the definition of $Y$ in Section~\ref{subsec:setup} where $\lambda_s\lesssim\mathcal{O}(1)$ and makes the class balance depend on $c$, leading to a non-zero $\log[\pi(s{+}b\mid c)/\pi(b\mid c)]$ to the logit of Eq.~\ref{eq:logit_decomp} and possibly shifting the ranking of regions by $\Lambda$.

The test parameter space $\theta$ was instead evaluated on a fixed grid, with $\theta_m \in \{2.5, 3.0, \dots, 27.5\}$ and $\theta_s \in \{1.5, 2.0, \dots, 4.5\}$. SR construction, histogramming, and all other steps followed the training-data procedure. The resulting test dataset comprised $111{,}384$ examples with a ratio of approximately $0.44:0.56$.
 
\subsection{ROC Curves}\label{app:bump_roc}
\begin{figure}[H]
    \centering
    \includegraphics[width=\textwidth]{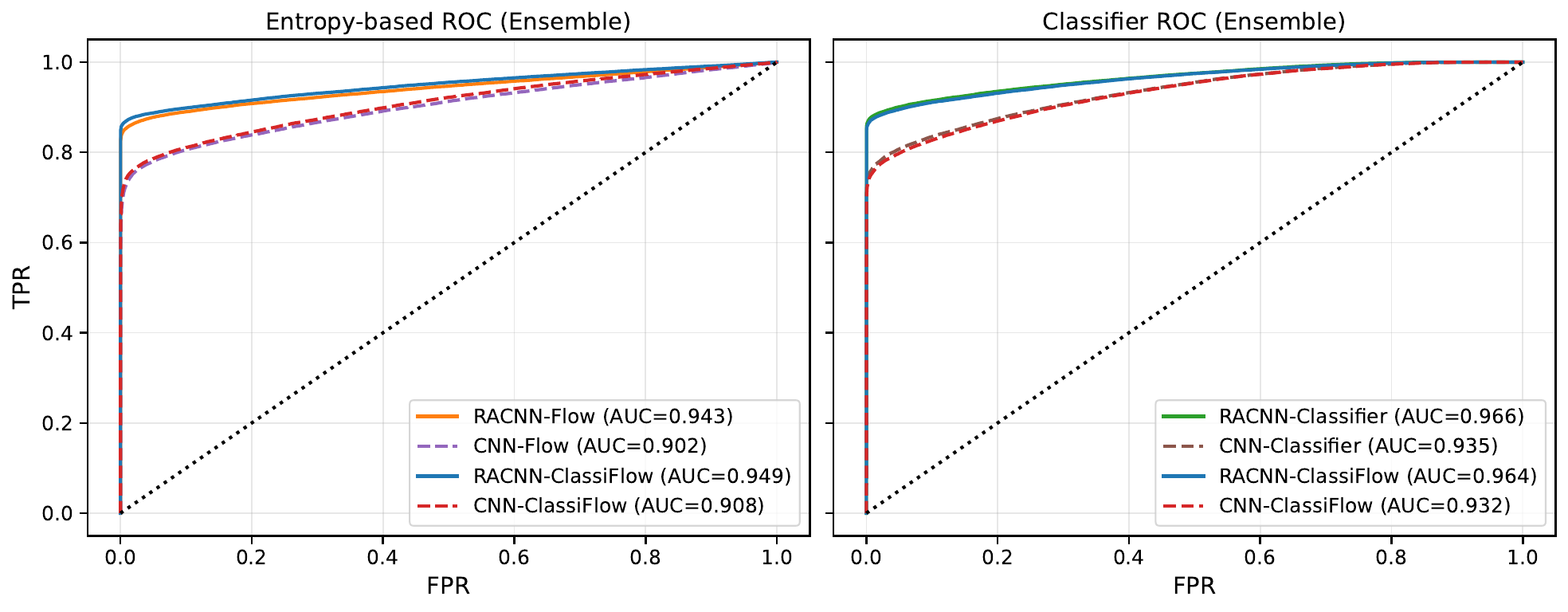}
    \caption{ROC curves for the bump-hunt study. Left: ROC curves for the entropy-based classification. Right: ROC curves for logit-based classification.} 
    \label{fig:RoC}
\end{figure}

Figure~\ref{fig:RoC} gives the full ROC curves behind the AUC values of Table~\ref{tab:auc_table}. The separation between region-aware and region-agnostic models is visible across the entire operating range.

\subsection{Posterior Coverage}\label{app:bump_coverage}
\begin{figure}[H]
    \centering
    \includegraphics[width=.5\textwidth]{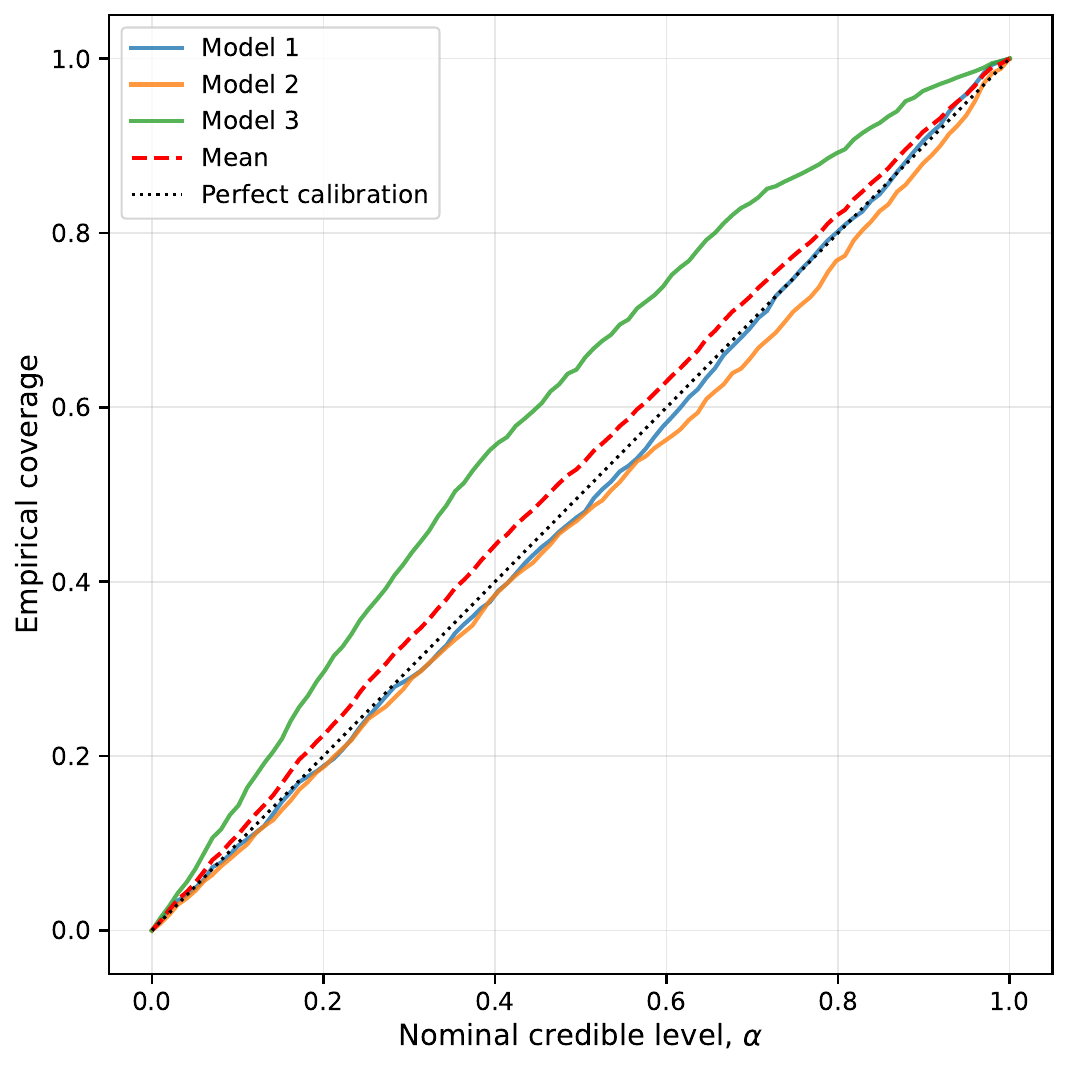}
    \caption{Expected coverage of posterior credible intervals for the RACNN-ClassiFlows in the bump-hunt study.} 
    \label{fig:coverage_bh}
\end{figure}
 
Figure~\ref{fig:coverage_bh} shows the expected coverage of the three RACNN-ClassiFlow models and their mean. Model 1 is close to calibrated and Model 2 slightly under-covers. Model 3 over-covers, so their mean is slightly conservative.

%% file: appendix_dm.tex
\section{Mono-Jet DM: Supplementary Material}\label{app:dm}

\subsection{Model Details}\label{app:dm_model}
\begin{table}[h]
\centering
{\setlength{\aboverulesep}{0pt}\setlength{\belowrulesep}{0pt}
\renewcommand{\arraystretch}{1.2}
\begin{tabular}{lccc|ccc}
\toprule
 & \multicolumn{3}{c|}{RACNN} & \multicolumn{3}{c}{CNN} \\
\cmidrule(lr){2-4}\cmidrule(lr){5-7}
 & ClassiFlow & Flow & Classifier & ClassiFlow & Flow & Classifier \\
\midrule
Inputs         & \multicolumn{3}{c|}{$\mathbf{h}_c$, $c$, $N_c$} & \multicolumn{3}{c}{$\mathbf{h}_c$} \\
CNN layers     & \multicolumn{3}{c|}{3 conv.\ + 2 dense layers} & \multicolumn{3}{c}{3 conv.\ + 2 dense layers} \\
Dense layers   & \multicolumn{3}{c|}{3 dense layers}            & \multicolumn{3}{c}{---} \\
Backbone       & \multicolumn{3}{c|}{3 dense layers, 100 units}  & \multicolumn{3}{c}{3 dense layers, 100 units} \\
Output heads   & flow + class. & flow & class. & flow + class. & flow & class. \\
Flow           & \multicolumn{3}{c|}{3 Gaussianization + 1 affine} & \multicolumn{3}{c}{3 Gaussianization + 1 affine} \\
Activation     & \multicolumn{3}{c|}{ReLU} & \multicolumn{3}{c}{ReLU} \\
Parameters     & 129,334 & 98,833 & 64,783 & 122,414 & 91,913 & 57,863 \\
\bottomrule
\end{tabular}}
\caption{Architecture and parameter count of the mono-jet DM models. Rows follow the components of Table~\ref{tab:models}.}
\label{tab:dm_arch}
\end{table}
Table~\ref{tab:dm_arch} lists the architecture of the mono-jet DM models. The three histograms enter the CNN layers, and the region $c$ and the event counts $N_c$ enter the dense layers. The backbone is wider than in the bump hunt, with 100 units per layer. The dense layers add 6,920 parameters, about 5\% of the ClassiFlow model. Training follows Appendix~\ref{app:bump_model}, except for at most 50 epochs, an early-stopping patience of 10 epochs, and a classifier-only warm-up of 3 epochs for ClassiFlow models.

\subsection{Data Generation and Training Details}\label{app:dm_data}
 
\paragraph{Simulator and Parameters.}
Signal events for the vector-portal DM  model are generated with \textsc{MadGraph5\_aMC@NLO} at $\sqrt{s}=13$~TeV, showered with \textsc{Pythia8},  passed through \textsc{Delphes}
and histograms are generated with \textsc{MadAnalysis5} \cite{alwall2014mg5,sjostrand2015pythia,defavereau2014delphes,conte2013madanalysis}. All yields are normalized to $\mathcal{L}=139\,\mathrm{fb}^{-1}$. 

Training uses $101$ values of $\theta$ drawn at random from the prior, with a disjoint set of $30$ held out for validation. Testing uses a regular grid in $(m_\chi,g)$, shown in Figure~\ref{fig:mx_support}.For each $\theta$, the simulated event budget targets three times the expected yield, capped at $10^5$ events, with fixed floors of $10^4$ and $10^3$ events for $\theta$ expecting fewer than $100$ and $10$ events respectively. $\theta$ expecting fewer than one event are discarded outright, which prunes the high-mass and low-coupling corner of the test grid. The training points comprise $4{,}909{,}899$ generated signal events, ranging from $10^2$ to the $10^5$ cap per point. Histograms are filled with weighted events normalized to 139 fb$^{-1}$. Bin-to-bin fluctuations therefore reflect the MC statistics of each slice.

\begin{figure}[htbp]
    \centering
    \includegraphics[width=0.49\linewidth]{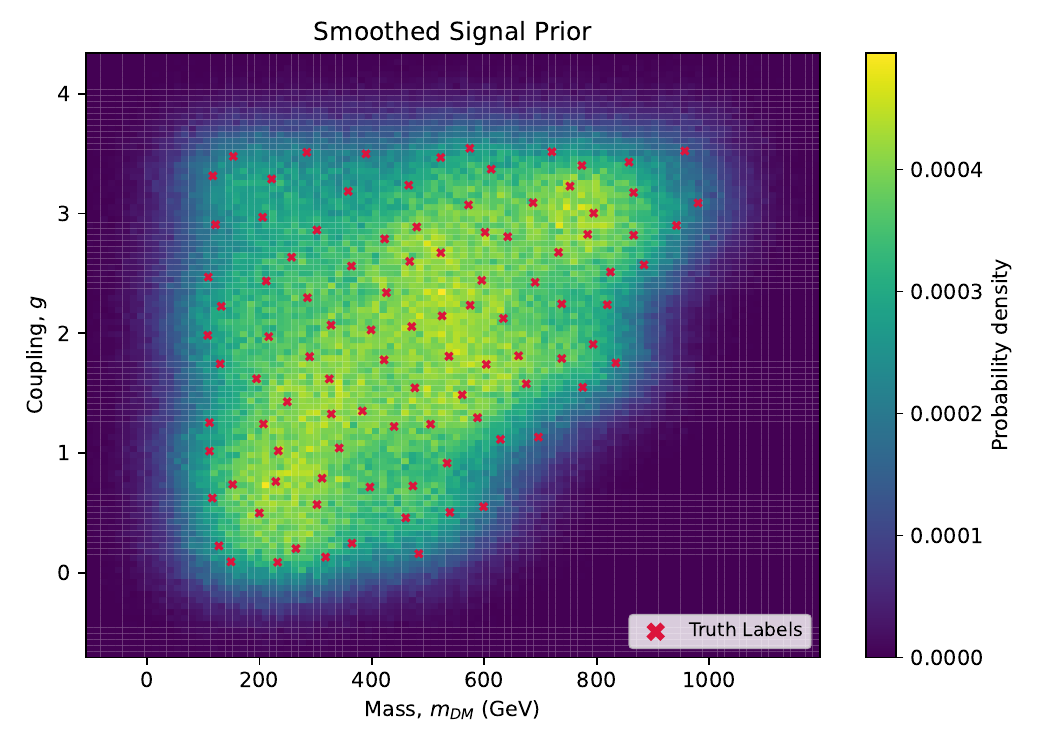}
    \includegraphics[width=0.49\linewidth]{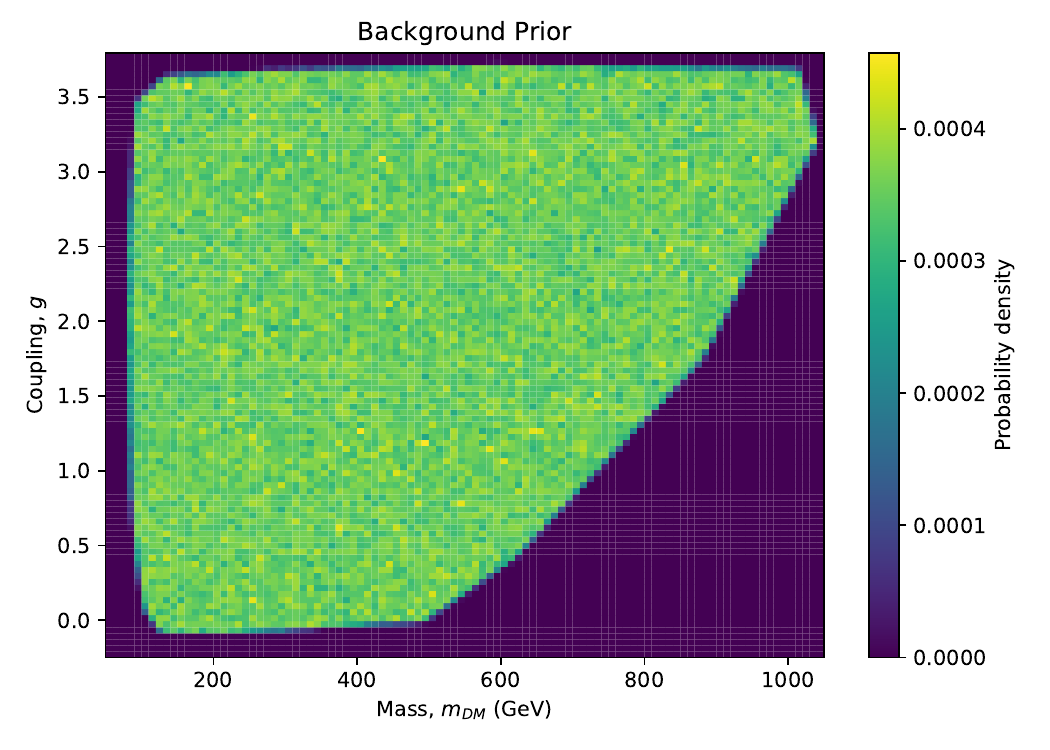}
    \caption{Parameter-space distributions used as flow targets in the mono-jet study. Left: the signal prior after the Gaussian smoothing of Eq.~\ref{eq:smoothing}, with the true label marked as red crosses. Right: the synthetic distribution assigned to background-only examples, drawn uniformly over the $10\%$-expanded convex hull of those same points.}
    \label{fig:priors_dm}
\end{figure}

\begin{figure}[htbp]
    \centering
    \includegraphics[width=0.5\linewidth]{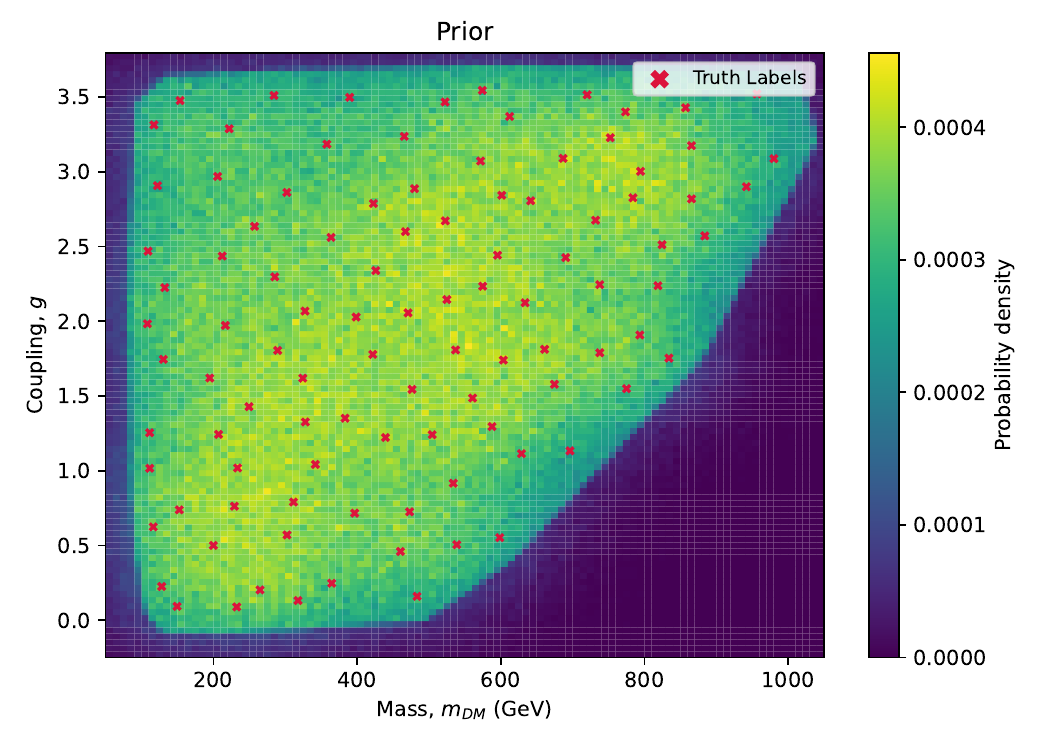}
    \caption{The combined signal and background target distribution.}
    \label{fig:prior_merged}
\end{figure}

\paragraph{Parameter Priors and the Effect of Smoothing.}
Figure~\ref{fig:priors_dm} shows the parameter-space distributions the flow is trained against. The left panel is the smoothed signal prior. The $101$ training configurations (red crosses) convolved with the Gaussian kernel of Eq.~\ref{eq:smoothing}. The right panel is the approximate distribution assigned to background-only examples, uniform over the $10\%$-expanded convex hull of those points. Figure~\ref{fig:prior_merged} shows the two combined, which is the effective prior of the marginal posterior of Eq.~\ref{eq:posterior_decomp_simplified}.

\paragraph{Region family.}
A region $c$ is a selection together with the binning used to summarise it, specified for the leading-jet $p_T$, $\slashed{E}_T$, and $|\eta|$ under a common $N_j=1$ monojet requirement. For $p_T$ and $\slashed{E}_T$ over $[120,1500]$~GeV, thresholds are stepped in strides of $250$~GeV and each is paired with histogram ranges of $250$ to $1450$~GeV in steps of $150$~GeV; for $|\eta|$, cuts run from $2.0$ to $4.5$ in steps of $0.5$, each paired with a symmetric range no wider than the cut. All histograms used a fixed binning of 30 bins in which combinations are kept only where the range spans at least $10$~GeV per bin across its $30$ bins. The region family is the Cartesian product of the retained per-observable combinations, with the $p_T$ and $\slashed{E}_T$ thresholds tied together by construction, since in a single-jet final state the jet recoils against the invisible system and the two observables are equal up to detector effects. This gives $13{,}671$ regions, applied identically to every $\theta$ with \textsc{MadAnalysis5}. Signal and background histograms are stored separately for each $(\theta,c)$, so every pair yields both a background-only (Y=b) and a signal-plus-background (Y=s+b) ensemble: $2{,}761{,}102$ training examples of the form $(\theta, Y, \mathbf{h}_c, N_c, c)$. As in Appendix~\ref{app:bump_data}, signal-plus-background ensembles with no signal events are relabelled as background-only, with $\theta$ resampled from the prior.

\paragraph{Background and its Statistical Limits.}
Background ($Z(\to\nu\nu)$+jets) is generated once, independently of $\theta$, in eleven generator-level $\slashed{E}_T$ slices from $80$ to $580$~GeV, totaling $8.1\times10^{6}$ events. Each region draws from the slice nearest below two-thirds of its own $\slashed{E}_T$ threshold, far enough below that the sample is not truncated near the selection boundary. Within a slice the
events come from several independent generator runs, and from each run a number of subsamples are retained, each holding a random $80\%$ of that run's events. An example is built by taking one subsample per run and merging them, so different examples draw on different subsets of the same events. This varies the background realization seen during training and prevents the model from memorising a single one, while the independent statistics available remain set by the number of generator runs rather than the number of subsamples. 
  
\subsection{Posterior Coverage}\label{app:dm_coverage}
\begin{figure}[htbp]
    \centering
    \includegraphics[width=.49\linewidth]{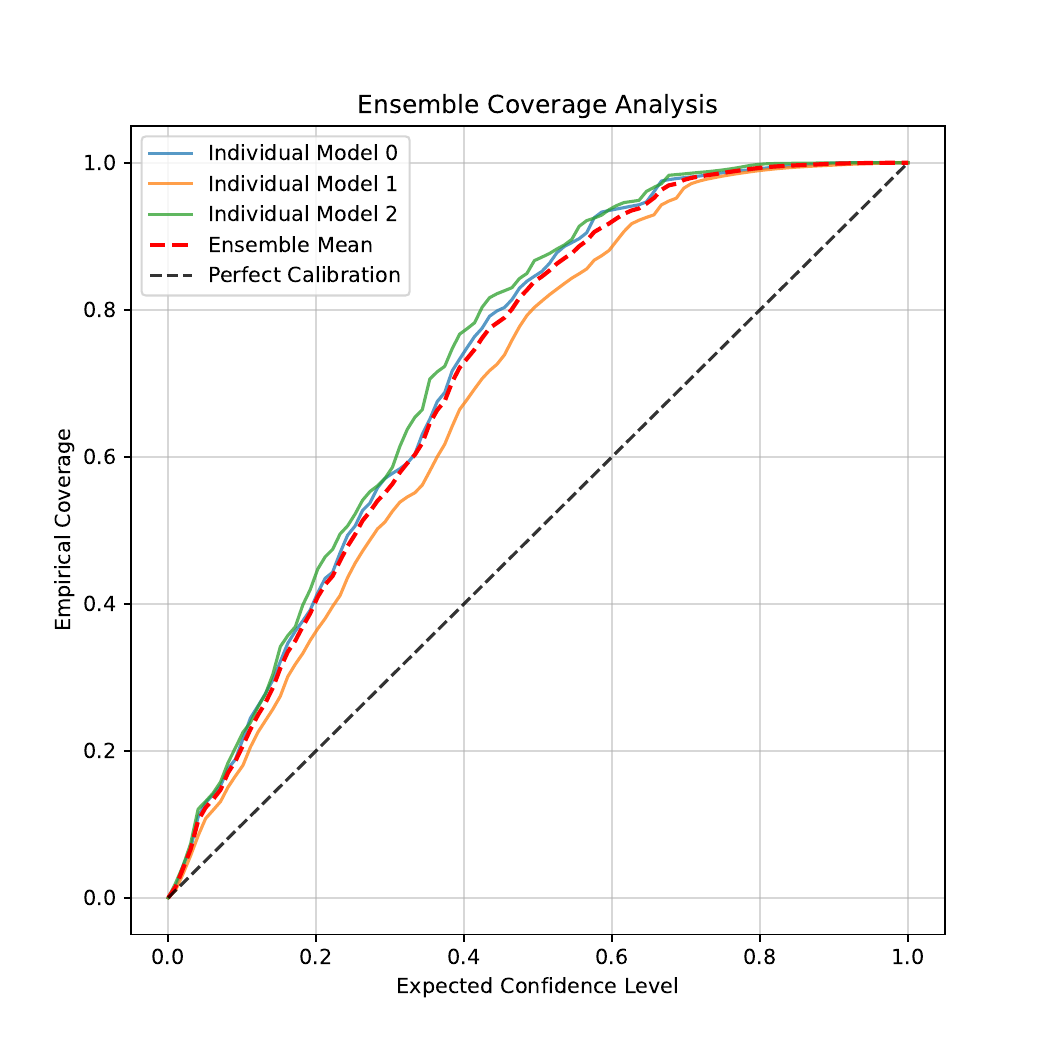}
    \caption{Expected coverage of posterior credible intervals for the RACNN-ClassiFlow ensemble in the mono-jet study, evaluated against the exact (unsmoothed) test labels. Thin lines are the three lowest-loss individual models, the red dashed line their ensemble mean.}
    \label{fig:coverage_rcf_ens_inmargin}
\end{figure}

Figure~\ref{fig:coverage_rcf_ens_inmargin} shows the posterior coverage where the mono-jet posteriors over-cover at every level, and by a wide margin. The three individual models agree closely, so this is systematic rather than a property of one run. Gaussian smoothing inflates the target width directly, and the marginalisation of Eq.~\ref{eq:posterior_decomp} pulls the posterior towards the prior on the large fraction of this benchmark where the signal is undetectable.  
\clearpage

\subsection{Class Distributions and ROC Curves}\label{app:dm_detection}
\begin{figure}[H]
    \centering
    \includegraphics[width=\linewidth]{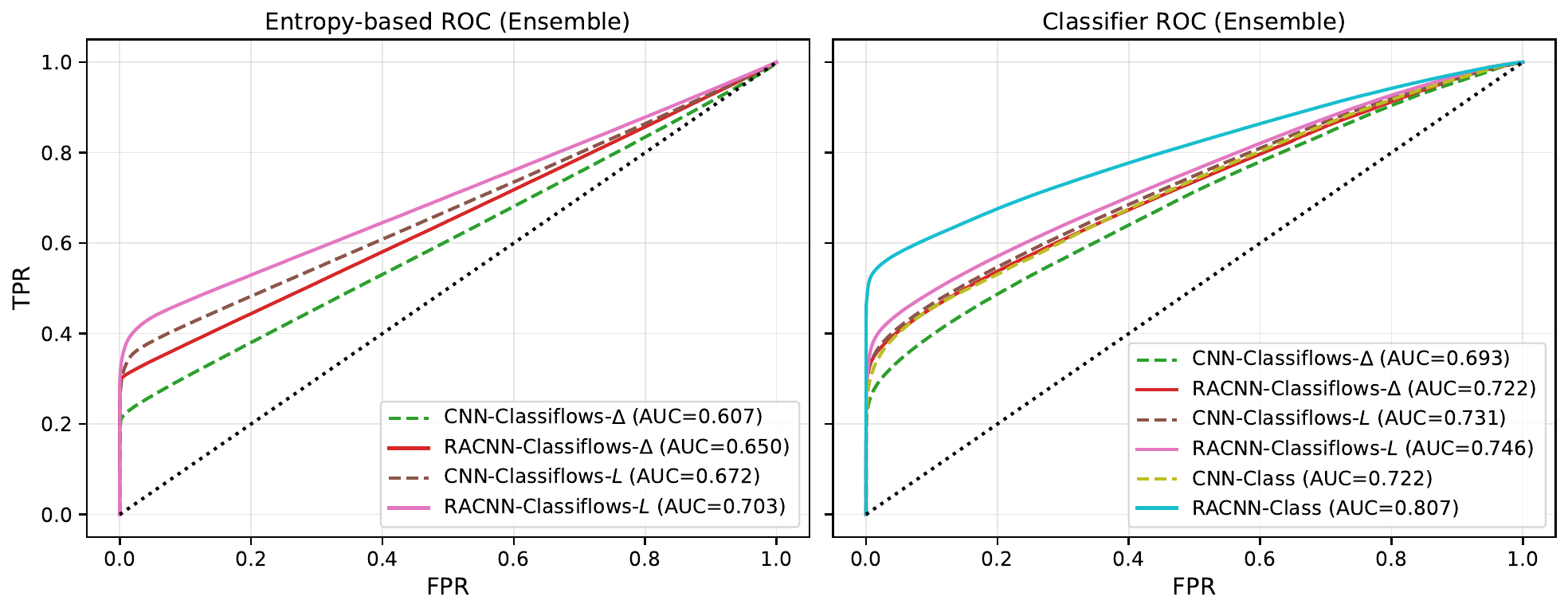}
    \caption{ROC curves for signal detection in the mono-jet study for the ensembles of Table~\ref{tab:dm_auc}. Left: the posterior entropy $H$ used as the test statistic. Right: the classifier output used as the test statistic.}
    \label{fig:roc_curves_mx}
\end{figure}

\begin{figure}[H]
    \centering
    \includegraphics[width=0.49\linewidth]{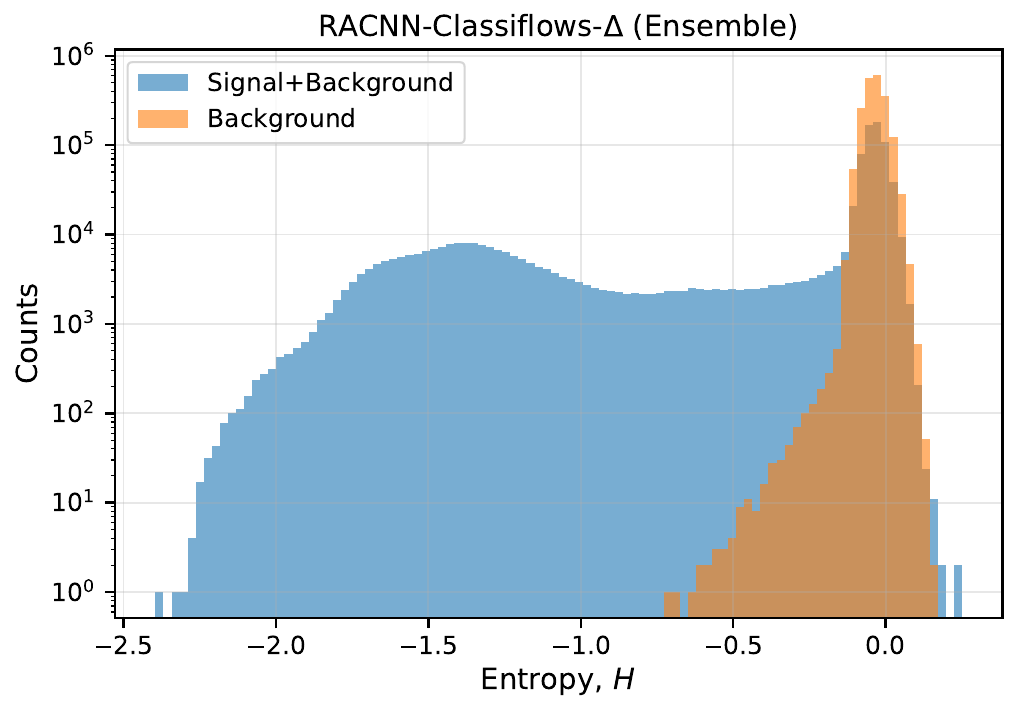}
    \includegraphics[width=0.49\linewidth]{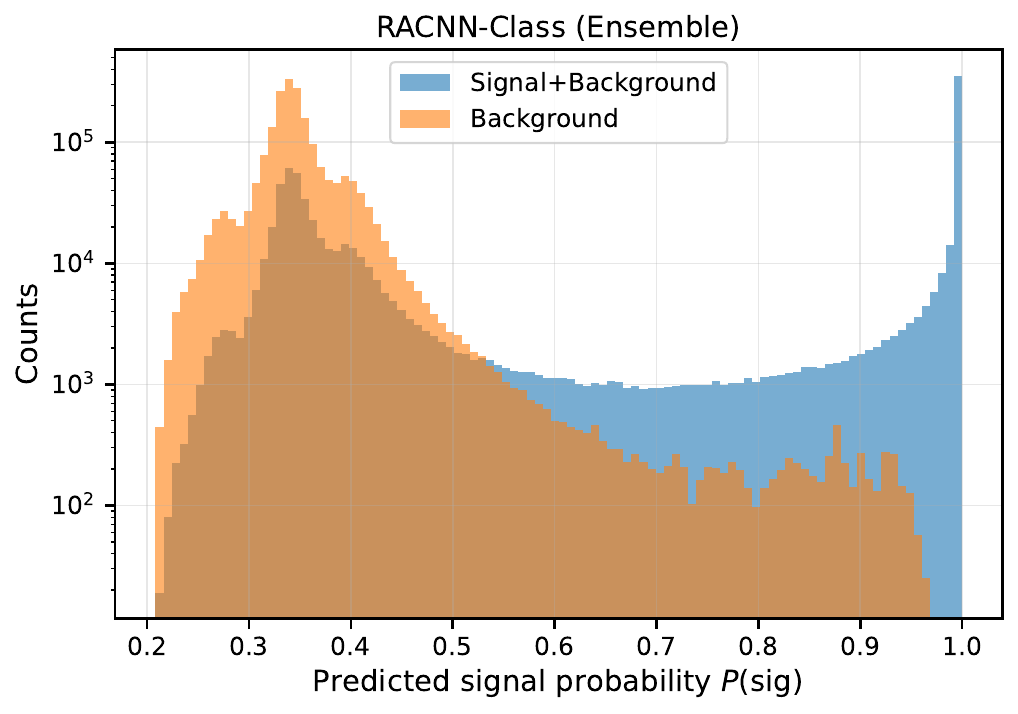}
    \caption{Distributions of the two detection statistics over all test $(\theta,\mathrm{SR})$ pairs. Left: posterior entropy $H$ for the RACNN-ClassiFlow-$\Delta$ ensemble. Right: predicted signal probability for the RACNN-Classifier ensemble.}
    \label{fig:class_histogram_combined}
\end{figure}

Figures~\ref{fig:roc_curves_mx} and~\ref{fig:class_histogram_combined} give the ROC curves and score distributions behind Table~\ref{tab:dm_auc}. The entropy-based detectors reach at best $AUC_H=0.703$, with the region-aware better than region-agnostic and the $\mathcal{L}$-checkpoint better than the $\Delta$-checkpoint. The reason is visible in the score distribution, shown for the $\Delta$-checkpoint, where the classes overlap heavily inside the narrow background spike at $ H\approx0$, the same population seen across the full range of $Z$ in Figure~\ref{fig:dm_signif_global}. The {RACNN-Classifier} instead stands clearly apart at $0.807$.

\clearpage
\subsection{Significance against Entropy by Signal Yield}\label{app:dm_screening_2d}

\begin{figure}[htbp]
    \centering 
    \includegraphics[width=\linewidth]{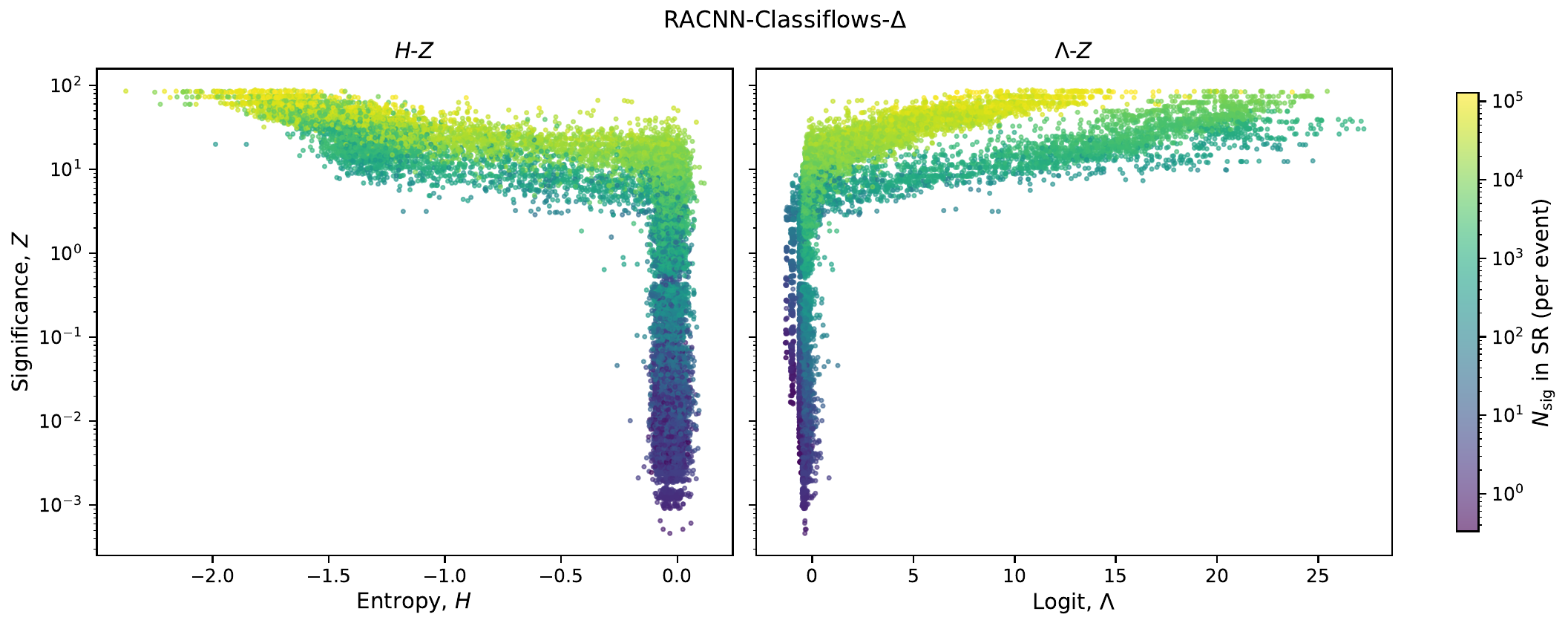}
    \caption{Significance $Z$ against entropy $\hat H$ (left) and classifier logit $\Lambda$ (right) for the RACNN-ClassiFlow-$\Delta$ ensemble, with points colored by post-selection signal yield. The band structure of Figure~\ref{fig:dm_signif_global} resolves into distinct yield regimes.}
    \label{fig:dm_scatter_bynsig}
\end{figure}
 
Figure~\ref{fig:dm_scatter_bynsig} resolves the band structure noted at large $\Lambda$ in Figure~\ref{fig:dm_signif_global} by coloring the cases according to their post-selection signal yield. At high yield the classifier is likely relying on the excess in the event count alone, while at low yield it works with the shape of the distributions, and the two produce different mappings from $\Lambda$ to $Z$.  

\subsection{Per-Observable Significance Correlations}\label{app:dm_}

The significance $Z$ used in Section~\ref{sec:monoj} is an average over the three observables. Table~\ref{tab:dm_perobs} instead correlates each ranking criterion against the significance computed from each observable separately, restricted to HYR. For both criteria, region-aware models are ahead of region-agnostic for every observable, except for the RACNN-Classifier and for RACNN-ClassiFlow-$\Delta$ in $\slashed{E}_T$. $H$ tracks $Z$ better than $\Lambda$ for the ClassiFlow models, except CNN-ClassiFlow-$\Delta$. The $\eta$ column is consistently the strongest for both criteria, and $p_T$ and $\slashed{E}_T$ track each other closely, as expected.

\begin{table}[htbp]
\centering
    
\begin{tabular}{lccc ccc}
    \toprule
    \multirow{2}{*}{Model}                   &    \multicolumn{3}{c}{$\rho_s$($\Lambda$,Z)} &   \multicolumn{3}{c}{$\rho_s$(H,Z)} \\
    \cmidrule(lr){2-4} \cmidrule(lr){5-7}    &  PT & MET & ETA                    & PT & MET & ETA \\     \midrule  
\midrule
RACNN-ClassiFlow-$\mathcal{L}$ ens. & 0.671         & 0.644         & 0.754            & \textbf{-0.788}   & \textbf{-0.766}          & \textbf{-0.848}                      \\
RACNN-ClassiFlow-$\Delta$ ens       & \textbf{0.721}& 0.699         & \textbf{0.770}   & -0.776   & -0.754          & -0.813                      \\
RACNN-Classifier ens.               & 0.396         & 0.384         & 0.403            & ---      & ---             & ---                      \\
CNN-ClassiFlow-$\mathcal{L}$ ens.   & 0.641         & 0.620         & 0.702            & -0.701   & -0.684             & -0.735                      \\
CNN-ClassiFlow-$\Delta$ ens.        & 0.715         & \textbf{0.709}& 0.754            & -0.609   & -0.603             & -0.639                          \\   
CNN-Classifier ens.                 & 0.625         & 0.604         & 0.673            & ---      & ---             & ---                          \\  
\bottomrule  
\end{tabular}
    \caption{Spearman correlations between each ranking criterion and the significance computed from each observable separately, in HYR. Bold marks the best per column. ``---'': model lacks the corresponding head. ``ens.'': ensemble.}
    \label{tab:dm_perobs}
\end{table}

\subsection{Signal Region Evaluation Performance in Other Regimes}\label{app:dm_screening_tables}

\begin{figure}
    \centering 
    \includegraphics[width=0.75\linewidth]{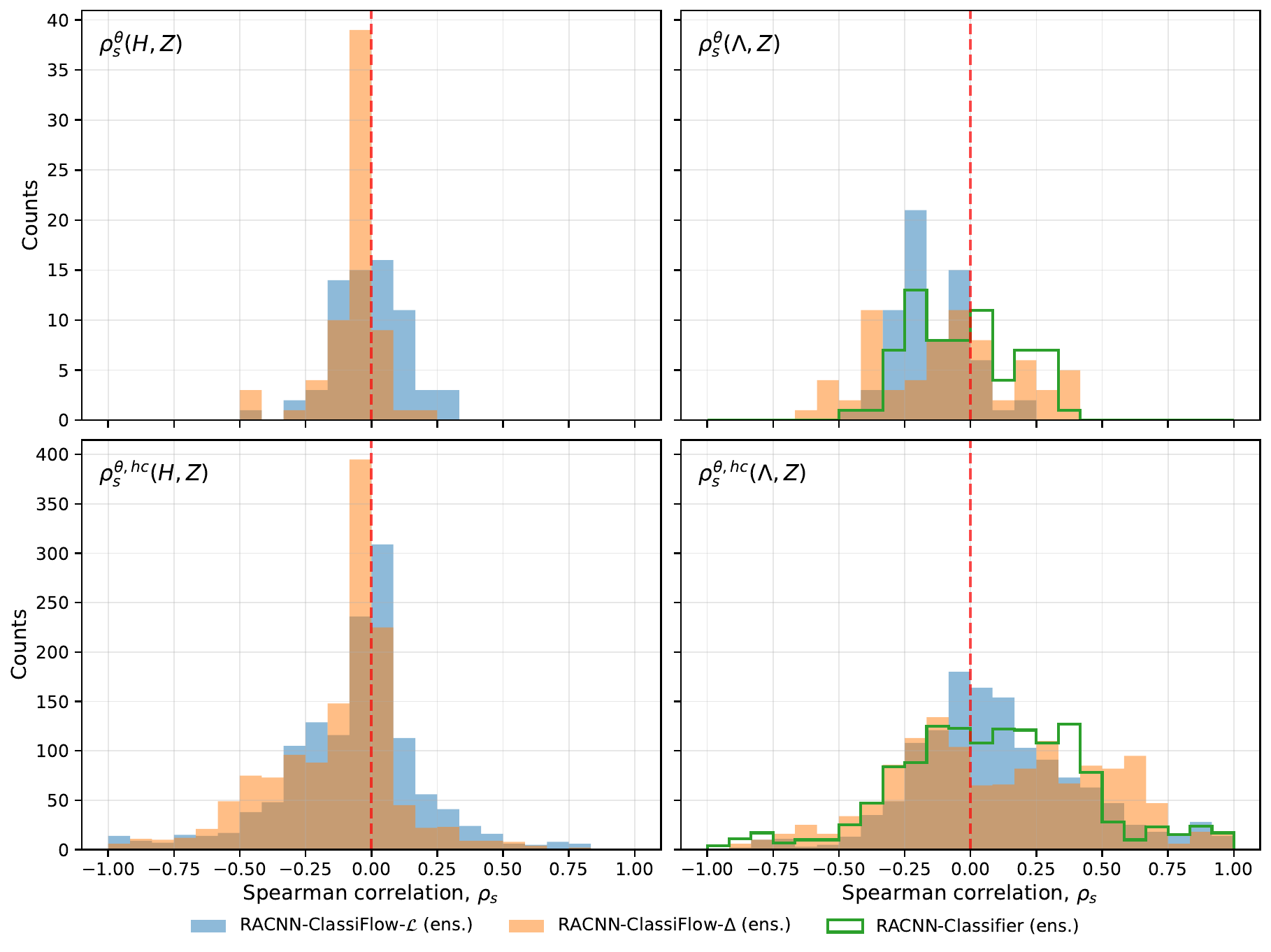}
    \caption{Distributions of per-$\theta_p$ (top) and per-$(\theta_p,\text{hard cut})$ (bottom) Spearman correlations between each ranking criterion and significance, $\rho_s(H,Z)$ (left) and $\rho_s(\Lambda,Z)$ (right), for RACNN-based models over all $\theta$.}\label{fig:dm_spearman_hist_all}
\end{figure}

\begin{figure}
    \centering
    \includegraphics[width=0.75\linewidth]{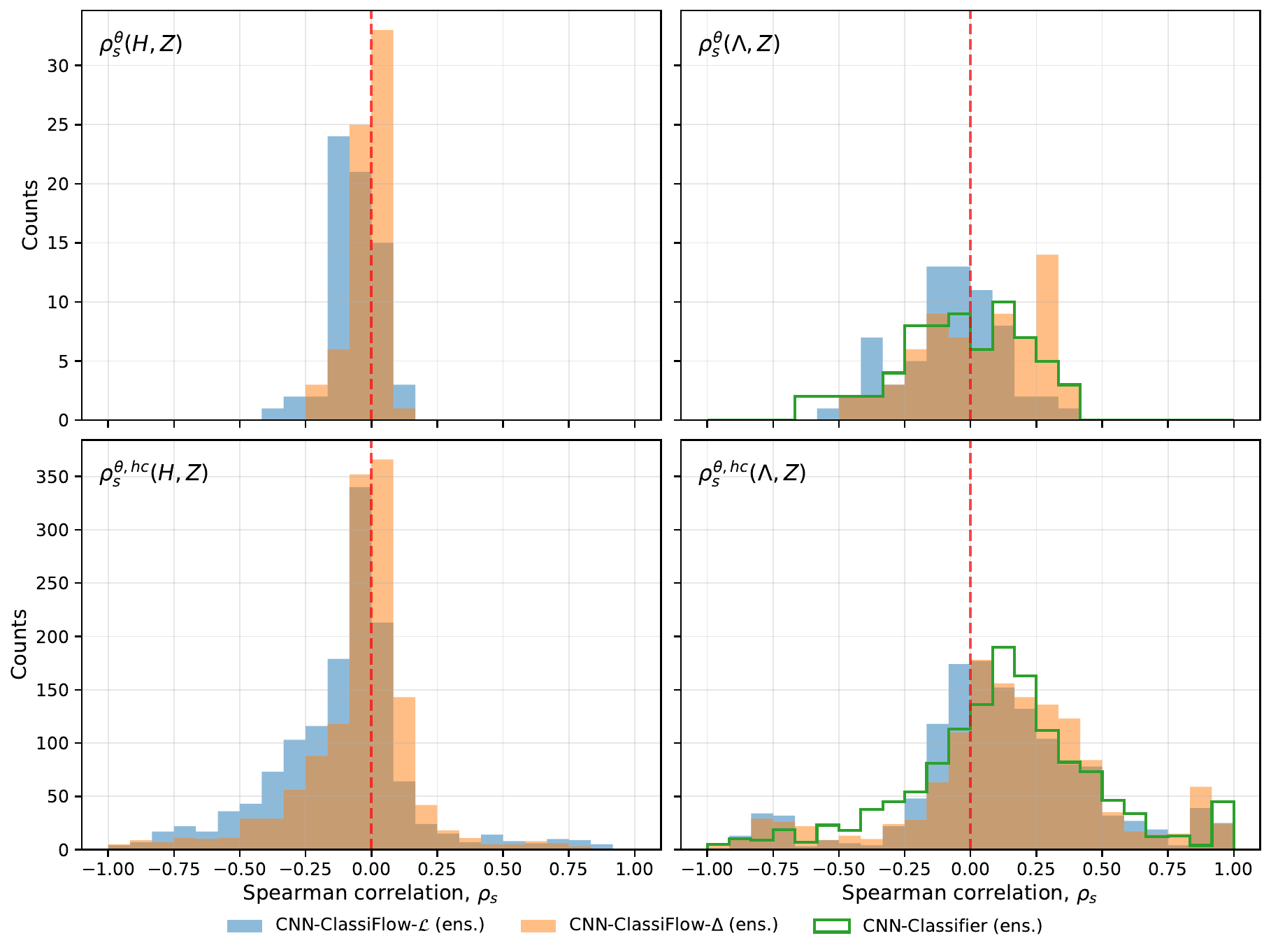}
    \caption{Distributions of per-$\theta_p$ (top) and per-$(\theta_p,\text{hard cut})$ (bottom) Spearman correlations between each ranking criterion and significance, $\rho_s(H,Z)$ (left) and $\rho_s(\Lambda,Z)$ (right), for CNN-based models over all $\theta$. } \label{fig:dm_spearman_hist_cnn}
\end{figure}

Tables~\ref{tab:dm_pertheta_all} and~\ref{tab:lyr} repeat Table~\ref{tab:dm_spearman_pertheta} over all $\theta$ and in LYR. Figures~\ref{fig:dm_spearman_hist_all} and~\ref{fig:dm_spearman_hist_cnn} show the distributions over all $\theta$ for the RACNN- and CNN-based models.. Here, we note that the partial recovery in Section~\ref{subsubsec:dm_pertheta} is confined only to HYR.

\begin{table}[htbp]
\centering
\resizebox{\textwidth}{!}{%
\begin{tabular}{lcccc}
\toprule
& \multicolumn{2}{c}{per-$\theta$} & \multicolumn{2}{c}{per-$(\theta,\text{cut})$} \\
\cmidrule(lr){2-3} \cmidrule(lr){4-5}
Model & $\rho_s(\Lambda,Z)$ & $\rho_s(H,Z)$ & $\rho_s(\Lambda,Z)$ & $\rho_s(H,Z)$ \\
\midrule
RACNN-ClassiFlow-$\mathcal{L}$ ens. & $-0.141 \pm 0.135$ & $-0.008 \pm 0.138$ & $0.100 \pm 0.319$ & $-0.067 \pm 0.265$ \\
RACNN-ClassiFlow-$\Delta$ ens.      & $-0.093 \pm 0.262$ & $-0.069 \pm 0.114$ & $0.109 \pm 0.392$ & $-0.129 \pm 0.245$ \\
RACNN-Classifier ens.               & $-0.029 \pm 0.196$ & -- & $0.083 \pm 0.353$ & -- \\
CNN-ClassiFlow-$\mathcal{L}$ ens.   & $-0.080 \pm 0.190$ & $-0.065 \pm 0.092$ & $0.111 \pm 0.360$ & $-0.110 \pm 0.266$ \\
CNN-ClassiFlow-$\Delta$ ens.        & $0.040 \pm 0.218$ & $-0.017 \pm 0.066$ & $0.149 \pm 0.375$ & $-0.043 \pm 0.220$ \\
CNN-Classifier ens.                 & $-0.035 \pm 0.241$ & -- & $0.119 \pm 0.353$ & -- \\
\bottomrule
\end{tabular}}
\caption{As Table~\ref{tab:dm_spearman_pertheta}, but over all $\theta$: Spearman correlations computed per $\theta_p$ (left) and per $(\theta_p,\text{hard cut})$ group (right), reported as mean $\pm$ std across groups. }
\label{tab:dm_pertheta_all}
\end{table}

\begin{table}[htbp]
\centering
\resizebox{\textwidth}{!}{%
\begin{tabular}{lcccc}
\toprule
& \multicolumn{2}{c}{per-$\theta$} & \multicolumn{2}{c}{per-$(\theta,\text{cut})$} \\
\cmidrule(lr){2-3} \cmidrule(lr){4-5}
Model & $\rho_s(\Lambda,Z)$ & $\rho_s(H,Z)$ & $\rho_s(\Lambda,Z)$ & $\rho_s(H,Z)$ \\
\midrule
RACNN-ClassiFlow-$\mathcal{L}$ ens. & $-0.126 \pm 0.155$ & $-0.016 \pm 0.097$ & $-0.028 \pm 0.252$ & $0.005 \pm 0.178$ \\
RACNN-ClassiFlow-$\Delta$ ens.      & $-0.190 \pm 0.281$ & $-0.039 \pm 0.031$ & $-0.111 \pm 0.294$ & $-0.013 \pm 0.090$ \\
RACNN-Classifier ens.               & $-0.079 \pm 0.207$ & -- & $-0.093 \pm 0.285$ & -- \\
CNN-ClassiFlow-$\mathcal{L}$ ens.   & $-0.127 \pm 0.225$ & $-0.046 \pm 0.064$ & $0.076 \pm 0.304$ & $-0.015 \pm 0.100$ \\
CNN-ClassiFlow-$\Delta$ ens.        & $-0.034 \pm 0.235$ & $0.010 \pm 0.030$ & $0.171 \pm 0.339$ & $0.017 \pm 0.108$ \\
CNN-Classifier ens.                 & $-0.079 \pm 0.281$ & -- & $0.081 \pm 0.340$ & -- \\
\bottomrule
\end{tabular}}
\caption{As Table~\ref{tab:dm_pertheta_all}, restricted to LYR: Spearman correlations computed per $\theta_p$ (left) and per $(\theta_p,\text{hard cut})$ group (right), reported as mean $\pm$ std across groups. }\label{tab:lyr}
\end{table}

%% file: appendix_necnn.tex
\section{NECNN Results}\label{app:necnn}
NECNN \textit{(Number of Events \& CNN)} models share the RACNN architecture, but their dense layers receive only the event counts $N_c$, not the region definition $c$. They separate the effect of the region from that of the event count, which the CNN baselines also lack (Section~\ref{sec:implemenation}). 

\begin{table}[h!]
\centering
\caption{Bump hunt: comparison of RACNN, NECNN and CNN ensembles.}
\label{tab:necnn_bh}
\begin{tabular}{lcccccc}
\toprule
Model & NLL & $\mathrm{AUC}_C$ & $\mathrm{AUC}_H$ & $\rho_p(\mathrm{NLL},H)$ & $\rho_s(\Lambda,Z)$ & $\rho_s(H,Z)$ \\
\midrule
RACNN-ClassiFlow & ${-4.602}$ & ${0.964}$ & ${0.949}$ & ${0.975}$ & ${0.858}$ & ${-0.832}$ \\
NECNN-ClassiFlow & $-2.903$ & $0.916$ & $0.898$ & $0.945$ & $0.712$ & $-0.596$ \\
CNN-ClassiFlow   & $-2.996$ & $0.932$ & $0.908$ & $0.960$ & $0.647$ & $-0.475$ \\
\midrule
RACNN-Flow       & ${-4.490}$ & -- & ${0.943}$ & ${0.971}$ & -- & ${-0.722}$ \\
NECNN-Flow       & $-2.555$ & -- & $0.890$ & $0.920$ & -- & $-0.622$ \\
CNN-Flow                   & $-2.986$ & -- & $0.902$ & $0.954$ & -- & $-0.511$ \\
\midrule
RACNN-Classifier & -- & ${0.966}$ & -- & -- & ${0.821}$ & -- \\
NECNN-Classifier & -- & $0.915$ & -- & -- & $0.761$ & -- \\
CNN-Classifier   & -- & $0.935$ & -- & -- & $0.673$ & -- \\
\bottomrule
\end{tabular}
\end{table}
In the bump hunt, NECNN models perform slightly below the CNN baselines except in the Spearman correlations (Table~\ref{tab:necnn_bh}), so the advantage of RACNN comes from the region definition. In the mono-jet benchmark, NECNN models generally lie between CNN and RACNN in NLL and detection (Table~\ref{tab:necnn_mx_nll_auc}), so both the event counts and the region definition contribute. Two further observations stand out. First, NECNN-Flow learns a meaningful posterior, unlike RACNN-Flow and CNN-Flow, so a classifier head is not strictly required for posterior learning in this benchmark. Why adding $c$ prevents RACNN-Flow from learning remains open. Second, in HYR, NECNN-ClassiFlow models track $Z$ globally as well as RACNN-ClassiFlow (Table~\ref{tab:necnn_mx_rho}). Without access to $c$, they can only exploit the $\theta$-dependence of $Z$ through the yield, consistent with Section~\ref{subsubsec:dm_pertheta}.
\begin{table}[h!]
\centering
\caption{Mono-jet: test NLL and AUCs of RACNN, NECNN and CNN ensembles.}
\label{tab:necnn_mx_nll_auc}
\begin{tabular}{l ccc cc}
\toprule
 & \multicolumn{3}{c}{NLL} & & \\
\cmidrule(lr){2-4}
Model & All & HYR & LYR & $\mathrm{AUC}_C$ & $\mathrm{AUC}_H$ \\
\midrule
RACNN-ClassiFlow-L & $-0.870$ & $-1.525$ & $-0.277$ & $0.746$ & $0.703$ \\
NECNN-ClassiFlow-L & $-0.762$ & $-1.342$ & $-0.238$ & $0.730$ & $0.692$ \\
CNN-ClassiFlow-L   & $-0.695$ & $-1.224$ & $-0.216$ & $0.731$ & $0.672$ \\
\midrule
RACNN-ClassiFlow-$\Delta$ & $-0.624$ & $-1.051$ & $-0.237$ & $0.722$ & $0.650$ \\
NECNN-ClassiFlow-$\Delta$ & $-0.521$ & $-0.877$ & $-0.198$ & $0.693$ & $0.634$ \\
CNN-ClassiFlow-$\Delta$   & $-0.442$ & $-0.712$ & $-0.198$ & $0.693$ & $0.607$ \\
\midrule
RACNN-Flow-L           & $-0.094$ & $-0.077$ & $-0.109$ & -- & $0.500$ \\
NECNN-Flow-L & $-0.487$ & $-0.835$ & $-0.171$ & -- & $0.647$ \\
CNN-Flow-L             & $-0.103$ & $-0.096$ & $-0.109$ & -- & $0.500$ \\
\midrule
RACNN-Flow-$\Delta$         & $-0.088$ & $-0.081$ & $-0.095$ & -- & $0.500$ \\
NECNN-Flow-$\Delta$ & $-0.239$ & $-0.362$ & $-0.127$ & -- & $0.557$ \\
CNN-Flow-$\Delta$           & $-0.074$ & $-0.053$ & $-0.092$ & -- & $0.500$ \\
\midrule
RACNN-Classifier & -- & -- & -- & $0.807$ & -- \\
NECNN-Classifier & -- & -- & -- & $0.766$ & -- \\
CNN-Classifier   & -- & -- & -- & $0.722$ & -- \\
\bottomrule
\end{tabular}
\end{table}

\begin{table}[h!]
\centering
\caption{Mono-jet: correlations for RACNN, NECNN and CNN ensembles.}
\label{tab:necnn_mx_rho}
\resizebox{\columnwidth}{!}{%
\begin{tabular}{l c ccc ccc}
\toprule
 & & \multicolumn{3}{c}{$\rho_s(\Lambda,Z)$} & \multicolumn{3}{c}{$\rho_s(H,Z)$} \\
\cmidrule(lr){3-5}\cmidrule(lr){6-8}
Model & $\rho_p(\mathrm{NLL},H)$ & All & HYR & LYR & All & HYR & LYR \\
\midrule
RACNN-ClassiFlow-L & $0.910$ & $0.799$ & $0.720$ & $0.066$  & $-0.775$ & $-0.833$ & $-0.080$ \\
NECNN-ClassiFlow-L & $0.911$ & $0.775$ & $0.811$ & $0.010$  & $-0.740$ & $-0.866$ & $-0.024$ \\
CNN-ClassiFlow-L   & $0.893$ & $0.757$ & $0.680$ & $-0.006$ & $-0.687$ & $-0.732$ & $-0.050$ \\
\midrule
RACNN-ClassiFlow-$\Delta$ & $0.929$ & $0.732$ & $0.757$ & $-0.113$ & $-0.634$ & $-0.811$ & $-0.014$ \\
NECNN-ClassiFlow-$\Delta$ & $0.908$ & $0.694$ & $0.806$ & $-0.007$ & $-0.578$ & $-0.748$ & $-0.005$ \\
CNN-ClassiFlow-$\Delta$   & $0.873$ & $0.662$ & $0.751$ & $-0.067$ & $-0.485$ & $-0.639$ & $-0.003$ \\
\midrule
RACNN-Flow-L           & $0.000$  & -- & -- & -- & $0.001$  & $0.002$  & $-0.002$ \\
NECNN-Flow-L  & $0.822$  & -- & -- & -- & $-0.563$ & $-0.593$ & $0.012$  \\
CNN-Flow-L             & $-0.001$ & -- & -- & -- & $-0.001$ & $-0.002$ & $0.003$  \\
\midrule
RACNN-Flow-$\Delta$         & $-0.001$ & -- & -- & -- & $-0.001$ & $-0.002$ & $-0.001$ \\
NECNN-Flow-$\Delta$ & $0.600$  & -- & -- & -- & $-0.254$ & $-0.285$ & $-0.012$ \\
CNN-Flow-$\Delta$           & $0.001$  & -- & -- & -- & $0.001$  & $0.003$  & $0.004$  \\
\midrule
RACNN-Classifier & -- & $0.792$ & $0.408$ & $0.344$  & -- & -- & -- \\
NECNN-Classifier & -- & $0.753$ & $0.309$ & $0.128$  & -- & -- & -- \\
CNN-Classifier   & -- & $0.732$ & $0.657$ & $-0.002$ & -- & -- & -- \\
\bottomrule
\end{tabular}}
\end{table}